\documentclass{article}
\usepackage{arxiv}

\usepackage[utf8]{inputenc} 
\usepackage[T1]{fontenc}    
\usepackage[hidelinks]{hyperref}     
\usepackage{url}            
\usepackage{booktabs}       
\usepackage{amsfonts}       
\usepackage{nicefrac}       
\usepackage{microtype}      
\usepackage{multirow}
\usepackage{adjustbox}
\usepackage{lipsum}
\usepackage{bm}
\usepackage{graphicx}
\usepackage{subcaption}
\usepackage{amsmath}
\usepackage{placeins}
\graphicspath{ {./images/} }

\newcommand{\smsecref}[1]{Section~\ref{#1} of the Supplemental Materials}

\title{Elastodynamic Homogenization of Particulate Composites: Computation, Theory and Spectral Analysis}

\author{
  Ning Ding \\ 
  Shanghai Institute of Applied Mathematics \\and Mechanics
  ,Shanghai University\\
  Shanghai, 200044 \\
  \texttt{24723988@shu.edu.cn}
\And
  Gal Shmuel \\ 
  Faculty of Mechanical Engineering, \\ 
  Technion—Israel Institute of Technology, \\ Haifa, Israel \\
  \texttt{meshmuel@technion.ac.il}
\And 
  Huiming Yin  \\
  Department of Civil Engineering and \\Engineering Mechanics,
  Columbia University\\
  New York, NY, 10027 \\
  \texttt{yin@civil.columbia.edu} \\
\And
  Chunlin Wu \thanks{Corresponding author.} \\
  Shanghai Institute of Applied Mathematics \\and Mechanics
  ,Shanghai University\\
  Shanghai, 200044 \\
  \texttt{chunlinwu@shu.edu.cn} \\
}

\begin{document}
\maketitle
\begin{abstract}
    This paper develops an elastodynamic homogenization framework for particulate composites subjected to time-harmonic excitation, which enables the extraction of unique effective constitutive properties without introducing residual fields. The dual-reciprocity inclusion-based boundary element method (DR-iBEM) based on the full-space elastostatic Green's function is used to determine the local fields, in which the material mismatches in mass density and stiffness are simulated with eigen-body-force and eigenstrain, respectively. Through separation of the excitation frequency, the DR-iBEM enables matrix reuse across frequencies and formulates the Bloch eigenfrequency problem as a linear generalized eigenvalue problem. The theoretical equivalence between the present framework and the conventional residual-source-driven approach is proved through two independent routes: a particular-solution construction and a Fourier formulation. A spectral analysis of the effective constitutive components is developed to differentiate the constitutive pole frequencies from Bloch eigenfrequencies. According to residue-based analysis, the selective manifestation of singularities in different effective constitutive components is quantitatively explained. Numerical results demonstrate the spatiotemporally nonlocal nature of effective kernels. The proposed framework provides a general platform for evaluating and interpreting dynamic effective kernels and is applicable to multiphysical problems. 
\end{abstract}

\keywords{Willis' Elastodynamic Homogenization \and Dual-reciprocity Inclusion-based Boundary Element Method \and Unique Effective Constitutive Relations \and Spectral analysis \and Green's function}

\section{Introduction}\label{sec:1 intro} 
Elastodynamic metamaterials have attracted attention for manipulating wave propagation, with applications including vibration attenuation, impact mitigation, and wave filtering \cite{He2023, Trainiti2019,Li2025,Cheng2025}. These tailored functionalities are often associated with local resonance and spatial nonlocality, which are governed by the elastodynamic response of the microstructure and can be characterized by effective constitutive relations connecting microscopic fields and macroscopic responses. 

Researchers have proposed several homogenization approaches to characterize the effective performance of elastodynamic metamaterials. Effective medium theories describe negative effective properties near resonances \cite{Wu2007, Zhou2009}, and asymptotic expansion methods with higher-order terms handle the finite-wavelength effects, wave attenuation, dispersive relations, and micro-inertia effects\cite{Boutin1993, Rohan2009, Hui2014}. Subsequent developments integrate spatiotemporal nonlocal formulae \cite{Hu2018, Hu2019} or enrich the macroscopic continuum with additional variables and local microscale modes to determine dominant microscale resonances \cite{Sridhar2018, Liu2021}. Overall, describing the effective performance of composites requires frequency dependence, spatial nonlocality, and additional enriched variables beyond conventional local constitutive models. 
    
Willis \cite{Willis1981, Willis1985, Willis1997, Willis2011} pioneered homogenization theory that applies even when the wavelength is comparable to the scale of the microstructure. His formulation showed that, even in composites made of classical elastic constituents, velocity can contribute to the effective stress, and strain to the effective momentum density. The kernels describing these interactions are generally nonlocal in space and time. These cross-coupling terms, now known as Willis couplings\footnote{The local limit is known as the Milton--Briane--Willis form \cite{milton06cloaking,Milton2007njp,Milton2020II}.} \cite{Shuvalov2011prsa}, provide additional means of controlling wave propagation \cite{quan2018prl, Liu2019prx} and play an important role in satisfying physical constraints such as reciprocity \cite{Muhlestein20160Prsa2, PernasSalomon2020a}. Willis's homogenization theory has also been extended beyond elastodynamics to describe electromomentum coupling in piezoelectric composites \cite{PernasSalomon2020, Lee2023}, thermal bianisotropy in heat conduction \cite{GSJR2025PRL, Gal2025a, Wu2026_rspa, Wu2026_tw}, and generalized cross-couplings in thermoelastic composites \cite{GS2027JMPS,GS2027prl}.

Although Willis's homogenization theory provides a general framework for linking microstructural effects to macroscopic responses, its applications to actual 2D and 3D composites remain limited due to the spatiotemporal variation of the local fields. Willis \cite{Willis2009} developed an exact homogenization method based on the microstructure-specific Green's function and demonstrated how to generate cross-coupling terms by breaking microstructural symmetry with a concentrated mass. Two subsequent works \cite{alu2011prb, Willis2011} discussed the non-uniqueness in extracting effective kernels because the averaged strain and velocity are kinematically constrained in the Bloch-form setting. Residual fields were introduced to resolve this non-uniqueness, such as inelastic strain or a fictitious body force. Willis \cite{Willis2012_MOM} later extended the exact homogenization method to a 1D laminate with dissipative elastic modulus. This exact effective homogenization method paves the way for subsequent development in multiphysics, such as our recent investigation of harmonic heat transfer \cite{Wu2026_rspa}. Nevertheless, the microstructure-specific Green's functions are challenging to construct for 2D or 3D micorstructures. 

Willis \cite{Willis1997} further applied the polarization method \cite{Willis1980, Willis1980a} to homogenize the composite by introducing a homogeneous comparison medium and two polarization fields. The choice of comparison medium does not affect the homogenization results if the polarization fields, such as eigenstress and eigenmomentum \cite{Willis1980} or eigenstrain and eigen-body-force \cite{Fu1983}, are determined through the corresponding consistent conditions. Unlike the exact homogenization that requires the microstructure-specific Green's function \cite{Willis2009}, the polarization-based homogenization scheme uses the Green's function of the comparison medium. However, the Green's function must satisfy the prescribed boundary conditions, and constructing such Green's functions for higher-dimensional configurations is challenging, which becomes the major obstacle to evaluating effective composite kernels. These challenges motivate the development of an alternative computational framework that can handle heterogeneous composites while avoiding the construction of microstructure-specific or boundary-dependent Green's functions. 

Extending the homogenization scheme in elastostatics \cite{NematNasser1993}, Nemat-Nasser and colleagues \cite{NematNasser2011, Srivastava2011} developed a Fourier-series-based homogenization method for periodic composites, which decomposes the local fields into de-phased averages and periodic fluctuations. The Fourier-series formulation extracts the effective constitutive properties without constructing microstructure-specific Green's functions. Recently, we extended the Fourier-series-based homogenization method to harmonic heat transfer \cite{Wu2026_tw} and proved opposite-wavenumber reciprocity relations and additional parity relations related to the microstructure's reflection symmetry.

Beyond the extraction of effective constitutive properties, another fundamental issue is their singular behavior and its relationship with the Bloch spectrum. Norris et al. \cite{Norris2012} previously discussed similar phenomena using a plane-wave expansion-based homogenization framework, but their numerical illustration focuses on a one-dimensional periodic medium approaching the constant-density limit at zero Bloch wavenumber. Subsequently, Meng and Guzina \cite{Meng2018} discussed the visibility of Bloch eigenmodes and the corresponding effective properties, using the eigenfunction expansion method for scalar wave problems. Building upon these pioneering works, a component-wise characterization of constitutive singularities is of particular interest for multidimensional elastodynamic composites, because it can explain why each constitutive component exhibits different singular behaviors near the same constitutive pole.  

This paper proposes the homogenization framework for elastodynamic problems and develops a spectral characterization of the effective constitutive tensors. It has three primary contributions as follows: 
(i) The proposed computational method only employs the full-space elastostatic Green's function, which handles boundary effects and disturbances of eigen-fields through boundary integrals and static Eshelby's tensors, respectively. The explicit separation of excitation frequency enables the reuse of coefficient matrices across frequencies and formulates the Bloch eigenvalue problem as a linear generalized eigenvalue problem.
(ii) The effective kernels are obtained without introducing any auxiliary residual fields, saving computational effort and overcoming the difficulties of conventional source-driven extraction at resonance. The theoretical equivalence to conventional source-driven homogenization is proved through two independent routes: comparison-medium particular solution and Fourier formulation.
(iii) The spectral analysis distinguishes Bloch eigenfrequencies from constitutive poles. A residue-based decomposition separates the regular and pole contributions of each constitutive component near a simple pole. The rank-one structure of the residue matrix provides a component-wise criterion for removable singularities and quantitatively explains the selective manifestations of singularities in each component.

The remainder of this paper is organized as follows: Section \ref{sec:state} defines the eigen-fields that simulate material mismatches, and clarifies the need for de-phased averaging. Section \ref{sec:ibem} develops the DR-iBEM formulation for elastodynamic composites and implements it to evaluate resonant frequencies under prescribed boundary conditions and wavenumbers. Section \ref{sec:homo} proposes a homogenization scheme to extract effective kernels avoiding the need to introduce auxiliary residual fields; it further develops a spectral analysis to distinguish between Bloch eigenfrequencies and constitutive pole frequencies, which helps to characterize the singular behavior of the effective constitutive tensors through residue-based decomposition. Section \ref{sec:proof} provides the theoretical equivalence between the proposed homogenization framework and the conventional residual-source-driven approach. Section \ref{sec:examples} cross-validates the proposed homogenization framework against the Fourier-series-based homogenization method for 2D particulate composites. Particular emphasis is placed on the spectral structure of the effective constitutive operator, including the distinction between Bloch eigenfrequencies and constitutive pole frequencies, and the decomposition of pole and regular contributions, as they selectively manifest singularities. Finally, some conclusive remarks are provided in Section \ref{sec:conclusion}.

\section{Willis-type effective constitutive relation for particulate composites}
\label{sec:state}

\subsection{Boundary value problem for elastodynamic composites}
\label{sec:bvp}
Consider a composite specimen $\mathcal{D}$ containing $N_I$ subdomains $\Omega^I$ ($I = 1, 2, 3, \ldots, N_I$) subjected to prescribed displacements $u^{BC}$ and surface tractions $t^{BC}$, and $\Omega^0 = \mathcal{D} - \sum_{I=1}^{N_I} \Omega^I$ refers to the matrix domain. Each domain is perfectly bonded with the matrix, so that the displacements and tractions are continuous across their interfaces $\partial \Omega^I$. Using the characteristic function in \cite{Michelitsch2003, Wu2025-ijss}, the elastodynamic properties of the composite specimen can be defined as,

\begin{equation}
    C_{ijkl}(\textbf{x}) = C_{ijkl}^c + \sum_{I=0}^{N_I} (C_{ijkl}^I - C_{ijkl}^c) \Theta^I(\textbf{x}), \qquad \rho_{ij}(\textbf{x}) = \rho_{ij}^c + \sum_{I=0}^{N_I} (\rho_{ij}^I - \rho_{ij}^c) \Theta^I(\textbf{x}) 
    \label{eq:properties}
\end{equation}
where $C_{ijkl}^c$ and $\rho_{ij}^c$ are the stiffness and mass density tensors of the comparison medium; when the superscript $I = 0$, it refers to properties belonging to the matrix phase. $\Theta^I(\textbf{x})$ represents the characteristic function of the $\text{I}^\text{th}$ subdomain, and $\Theta^0(\textbf{x}) = 1 - \sum_{I=1}^{N_I} \Theta^I(\textbf{x})$. Note that the material properties of the actual composites may be anisotropic; however, this paper adopts an isotropic comparison medium because of the well established Green's function and its associated Eshelby tensors. For isotropic comparison medium, $C_{ijkl}^c = \lambda^c \delta_{ij} \delta_{kl} + \mu^c (\delta_{ik} \delta_{jl} + \delta_{il} \delta_{jk})$ with $\lambda^c, \mu^c$ being two Lam\`e constants, and $\rho_{ij}^c = \rho^c \delta_{ij}$ with $\rho^c$ comparison density. 

Circular and rectangular inhomogeneities are considered with the characteristic functions, respectively, defined as:

\begin{equation}
\Theta^{I}(\mathbf{x}) = \begin{cases} 1 & |\textbf{x} - \textbf{x}^{IC}| \leq a^{I}\\
0 & \text{otherwise}
\end{cases}
\label{eq:character_1}
\end{equation}
where $\textbf{x}^{IC}$ and $a^I$ denote the subdomain center and radius, respectively; and for a rectangular subdomain, 

\begin{equation}
\Theta^{I}(\mathbf{x}) = \begin{cases}
1 & |x_{1} - x_{1}^{IC}| \leq \dfrac{b_{1}^{I}}{2} \;\; \text{and} \;\; |x_{2} - x_{2}^{IC}| \leq \dfrac{b_{2}^{I}}{2}\\
0 & \text{otherwise}
\end{cases}
\label{eq:character_2}
\end{equation}
where $b_{1}^I$ and $b_{2}^I$ denotes its dimension along the $x_{1}$ and $x_{2}$ directions, respectively. In the following, the numerical implementation is presented for circular inhomogeneities, and the rectangular case can be handled analogously by modifying the geometrical discretization. Rectangular inhomogeneities are particularly relevant to the Fast Fourier Transform (FFT) related methods \cite{zhou2015numerical}. Although sharp corners may give rise to local stress singularities \cite{Wu2024Stress, Yang2026}, such singular fields remain integrable and do not preclude the evaluation of domain-averaged quantities.

The elastodynamic equation of motion with spatially varying properties can be expressed as, 

\begin{equation}
    \frac{\partial \left[ C_{ijkl}(\textbf{x}) \check{\varepsilon}_{kl}(\textbf{x}, t) \right]}{\partial x_{j}} + \check{f}_{i}(\textbf{x}, t) = \rho_{ij}(\textbf{x})\frac{\partial^2 \check{u}_{j}(\textbf{x}, t) }{\partial t^2}
    \label{eq:motion_transient}
\end{equation}
where the symbol $\check{\bm{u}}$ refers to the displacement field; $\check{\bm{f}}$ is the distributed body force; and the strain field satisfies the kinematic relation, $2 \check{\bm{\varepsilon}} = \nabla \check{\bm{u}} + \check{\bm{u}} \nabla$. Under time-harmonic excitation, the elastodynamic quantities can be decomposed into the sinusoidal time- and space-varying parts. For instance, the displacement is written as:

\begin{equation}
    \check{u}_{i}(\textbf{x}, t) = Re\left[ u_{i}(\textbf{x}) \exp(- i \omega t)\right]
    \label{eq:harmonic_def}
\end{equation}
where $\omega$ represents the excitation frequency of the composite system; $\text{Re}[.]$ selects the real part of the quantity; and $u_{i}(\textbf{x})$ is the spatial varying part of the displacement field. The same form applies to other elastodynamic quantities. Therefore, the governing equation in Eq. (\ref{eq:motion_transient}) can be written in the frequency domain as, 

\begin{equation}
    \frac{\partial \left[ C_{ijkl}(\textbf{x}) \varepsilon_{kl}(\textbf{x}) \right]}{\partial x_j} = -\omega^2 \rho_{ij}(\textbf{x}) u_{j}(\textbf{x}) - f_i(\textbf{x})
    \label{eq:motion_harmonic}
\end{equation}
in which the local (microscopic) constitutive relations can be expressed as, 

\begin{equation}
    \sigma_{ij}(\textbf{x}) = C_{ijkl}(\textbf{x}) \varepsilon_{kl}(\textbf{x}), \qquad p_i(\textbf{x}) = \rho_{ij}(\textbf{x}) v_{j}(\textbf{x}) = -i \omega \rho_{ij}(\textbf{x}) u_{j}(\textbf{x})
    \label{eq:local_cons}
\end{equation}
where $\sigma_{ij}(\textbf{x})$, $v_{i}(\textbf{x}) = -i \omega u_{i}(\textbf{x})$, and $p_i(\textbf{x})$ refer to stress, velocity, and momentum, respectively.  

\subsection{De-phased averaging and Willis effective constitutive relation}
To characterize the elastodynamic response of composites, the Willis-type constitutive framework is adopted, whose constitutive behavior generally departs from the classical elasticity relation defined in Eq. (\ref{eq:local_cons}). Given a wavenumber vector $\bm{\zeta}$, the de-phased average is obtained by averaging the microscopic quantities over the entire specimen after removing the imposed spatial phase. Specifically, the de-phased displacement is defined as, 

\begin{equation}
    \langle u_{i} \rangle = \frac{1}{A_{\mathcal{D}}} \int_{\mathcal{D}} \exp[-i \bm{\zeta} \cdot \textbf{x}] \thinspace u_{i}(\textbf{x}) \thinspace d\textbf{x}
    \label{eq:def_avg}
\end{equation}
where $A_{\mathcal{D}}$ is the area of the 2D composite sample; and $\exp[-i \bm{\zeta} \cdot \textbf{x}]$ removes the imposed spatial phase. When $\bm{\zeta} = \textbf{0}$, the de-phased average recovers the conventional spatial average. Although the de-phased averaging procedure was introduced by Srivastava and Nemat-Nasser \cite{Srivastava2011}, the implications of neglecting the phase correction have not been explicitly addressed. Our recent studies \cite{Wu2026_rspa, Wu2026_tw} show that conventional spatial averaging may cause inconsistent macroscopic descriptions at finite (nonzero) wavenumbers, which affects the identification of effective Willis constitutive properties, such as violations of reciprocity relations. 

Using the de-phased averaging procedure, the effective elastodynamic constitutive relations can be constructed by relating the macroscopic stress and momentum to the strain and velocity \cite{Willis1997}, 

\begin{equation}
    \begin{bmatrix} \langle \bm{\sigma} \rangle \\ \langle \bm{p} \rangle \end{bmatrix}
    = \begin{bmatrix} \textbf{C}^\text{eff} & \textbf{S}^\text{eff} \\ \tilde{\textbf{S}}^\text{eff} & \bm{\rho}^\text{eff} \end{bmatrix} \begin{bmatrix} \langle \bm{\varepsilon} \rangle \\ \langle \bm{v} \rangle \end{bmatrix}
    \label{eq:cons_law}
\end{equation}
where $\textbf{C}^\text{eff}$ and $\bm{\rho}^\text{eff}$ denote the effective stiffness and mass density tensors of fourth and second order, respectively;  $\textbf{S}^\text{eff}$ and $\tilde{\textbf{S}}^\text{eff}$ are third-order Willis cross-coupling tensors correlating stress and velocity, and momentum and strain, respectively. These four tensors are generally anisotropic and depend on both the excitation frequency and the prescribed wavenumber vector. Note that previous studies \cite{Srivastava2011, PernasSalomon2020a} have shown the reciprocity and losslessness relations between the two cross-coupling tensors,  as $\textbf{S}^\text{eff}(\omega, \bm{\zeta}) = \left( \tilde{\textbf{S}}^\text{eff}(\omega, -\bm{\zeta})\right)^T$ and $\textbf{S}^\text{eff}(\omega, \bm{\zeta}) = -\left( \tilde{\textbf{S}}^\text{eff}(\omega, \bm{\zeta})\right)^\dagger$, respectively, where the symbols $(.)^T$ and $(.)^\dagger$ refer to the transpose and Hermitian transpose operation, respectively.  

\section{Formulation and implementation of the DR-iBEM algorithm for local field solutions}
\label{sec:ibem}

The concept of DR-iBEM was first proposed in our recent work \cite{Wu2025_EABE_thermal} on transient heat transfer, and this paper extends it to elastodynamics with an emphasis on Willis-type homogenization. The algorithm integrates the dual-reciprocity boundary element method with Eshelby's equivalent inclusion method, which simulates the inhomogeneities with the comparison medium and two eigen-fields. The dynamic equation is then reformulated into an equivalent elastostatic problem containing distributed sources. By employing the dual-reciprocity technique in conjunction with integration by parts, the domain integrals of the elastostatic full-space Green's function can be converted into boundary integrals and classical Eshelby's tensors, without constructing microstructure-specific Green's functions. 

The proposed DR-iBEM algorithm using the elastostatic Green's function offers three computational advantages over those methods that directly use dynamic kernels: 

\noindent(1) Unlike elastodynamic Eshelby's tensors, for which closed-form formulae are generally available for special cases \cite{Michelitsch2003}, static classical Eshelby's tensors have well-established analytical expressions for ellipsoidal/elliptical inclusions \cite{Mura1987} and polyhedral/polygonal inclusions \cite{Wu2021_polyhedral, Wu2021_jam_polygonal}. Hence, the DR-iBEM avoids evaluating frequency-dependent Eshelby tensors.

\noindent(2) The explicit treatment of the inertial effect introduces the excitation frequency through the external factor $\omega^2$. The present global matrix is constructed from two frequency-independent coefficient matrices, which are evaluated only once and can be reused across different frequencies.

\noindent(3) For a prescribed boundary condition, including the Bloch-form case, the resonant frequencies can be determined by solving a linear generalized eigenvalue problem, which avoids solving the nonlinear eigenvalue problem.

\subsection{Formulation of the DR-iBEM}
Following the concept of the equivalent homogeneous medium, the entire composite is represented by a homogeneous comparison medium and two eigen-fields. Different polarization (eigen) fields have been utilized to simulate the material mismatches, including eigenstrain and eigen-body-force \cite{Fu1983}, eigenstress and eigen-velocity \cite{NematNasser2011, NematNasser2013}, and eigenstrain and eigen-momentum \cite{NematNasser2013}. The formulae are mathematically equivalent and recover the identical physical fields, provided the consistent or equivalent conditions are satisfied. In the present DR-iBEM formulation, eigenstrain and ``eigen-body-force'' are introduced to simulate material mismatch in stiffness and mass density, respectively. Note that the eigen-body-force defined herein differs from that introduced by Fu and Mura \cite{Fu1983}, which allows the excitation frequency $\omega$ to be explicitly separated from the equivalent conditions, as explained in Eq. (\ref{eq:consist_cond}).

The local fields and resulting effective kernels are independent of the comparison medium, provided the equivalent conditions are satisfied \cite{Wu2026_rspa, Wu2026_mecmat}. When the comparison medium is identical to the material phase, the eigen-fields in the matrix vanish, and the polarization method reduces to Eshelby's equivalent inclusion method (EIM). Consequently, the equivalent conditions are only required to be constructed within inhomogeneities, which substantially reduces computational burdens. In the present implementation, the matrix phase is assumed to be isotropic and is selected as the comparison medium. The two eigen-fields, eigenstrain ($\bm{\varepsilon}^*$) and eigen-body-force ($\bm{f}^*$), can be written in terms of characteristic functions, 

\begin{equation}
    \varepsilon_{ij}^*(\textbf{x}) = \sum_{I=1}^{N_I} \varepsilon_{ij}^{I*}(\textbf{x}) \thinspace \Theta^I(\textbf{x}), \qquad f_i^*(\textbf{x}) = \sum_{I=1}^{N_I} f_{i}^{I*}(\textbf{x})\thinspace \Theta^I(\textbf{x})
    \label{eq:eigen_field}
\end{equation}
where $\varepsilon_{ij}^{I*}$ and $f_i^{I*}$ are eigenstrain and eigen-body-force distributed within the $\text{I}^\text{th}$ subdomain, respectively. Their corresponding equivalent conditions can be formulated as,

\begin{equation}
\begin{aligned}
    & C_{ijkl}^C \left[ \varepsilon_{kl}(\textbf{x}) - \varepsilon_{kl}^*(\textbf{x}) \right] = C_{ijkl}(\textbf{x}) \varepsilon_{kl}(\textbf{x}) \\
    & \rho^C_{ij} u_{j}(\textbf{x}) - f_i^* = \rho_{ij}(\textbf{x}) u_{j}(\textbf{x}) \quad 
\end{aligned}
    \label{eq:consist_cond}
\end{equation}

The second equivalent condition differs from that defined by Fu and Mura \cite{Fu1983}, $-\omega^2 \rho_{ij}^C u_{j}(\textbf{x}) - f_{i}^* = -\omega^2 \rho_{ij}(\textbf{x}) u_{j}(\textbf{x})$. In contrast, the eigen-body-force defined herein does not explicitly involve the excitation frequency, as $-\omega^2$ is retained as an external factor in the governing equation, as shown in Eq. (\ref{eq:motion_equiv}). 

With two equivalent conditions in Eq. (\ref{eq:consist_cond}), the local constitutive relations in Eq. (\ref{eq:local_cons}) can be substituted into Eq. (\ref{eq:motion_harmonic}) in the absence of the body force as follows: 

\begin{equation}
    C^C_{ijkl} \left[ \varepsilon_{kl,j}(\textbf{x}) - \varepsilon_{kl,j}^{*}(\textbf{x}) \right] = -\omega^2 \left[ \rho_{im}^C(\textbf{x}) u_{m}(\textbf{x}) - f_i^* \right]
    \label{eq:motion_equiv}
\end{equation}
Instead of solving Eq. (\ref{eq:motion_equiv}) as a dynamic case, the DR-iBEM algorithm treats it as an equivalent elastostatic one: 

\begin{equation}
    C^C_{ijkl} \varepsilon_{kl, j}(\textbf{x}) = \underbrace{C_{ijkl}^C \varepsilon_{kl,j}^*(\textbf{x}) - \omega^2 \left[ \rho_{im}^C(\textbf{x}) u_{m}(\textbf{x}) - f_i^* \right]}_{\text{Equivalent Body Force}}
    \label{eq:motion_static}
\end{equation}
where the right-hand side can be considered similarly as the source of an equivalent body force in the Navier equation. For an infinite homogeneous medium, the elastostatic Green's function $G_{ij}(\textbf{x}, \textbf{x}')$ satisfies the following governing equation, 

\begin{equation}
    C_{ijkl}^C G_{km,jl}(\textbf{x}, \textbf{x}') + \delta_{im} \delta(\textbf{x} - \textbf{x}') = 0 \quad \text{or equivalently} \quad \mathcal{L}_{ik} G_{km}(\textbf{x}, \textbf{x}') = -\delta_{im} \delta(\textbf{x} - \textbf{x}')
    \label{eq:gov_green}
\end{equation}
where $\textbf{x}$ and $\textbf{x}'$ refer to the field and source points, respectively; $\mathcal{L}_{ik} = C^C_{ijkl} \partial_j \partial_l$ is the linear operator for the elastostatic Green's function. The explicit 2D elastostatic Green's function is: 

\begin{equation}
    G_{ij}(\textbf{x}, \textbf{x}') = \frac{1}{4 \pi \mu^C} \left[ \delta_{ij} \phi - \frac{\psi_{,ij}}{4 (1 - \nu^C)} \right],
    \label{eq:green}
\end{equation}
where $\phi = -2 \ln |\textbf{x} - \textbf{x}'|$ and $\psi = \frac{|\textbf{x} - \textbf{x}'|^2}{2} (\phi + 1)$ are the 2D harmonic and biharmonic potential functions, respectively; $\nu^C$ refers to the Poisson's ratio of the isotropic comparison medium. Note that these formulae can be generalized to 3D problems using the corresponding Green's functions \cite{yin2022inclusion}. Following the concept mentioned in \cite{Willis2011}, the displacement at any field point can be expressed as the integral equation of sources, 

\begin{equation}
    u_{i}(\textbf{x}) = \int_{\mathcal{D}} \delta_{ij} \delta(\textbf{x} - \textbf{x}') u_j(\textbf{x}') \thinspace d\textbf{x}' = -\int_{\mathcal{D}} \mathcal{L}'_{im} G_{mj}(\textbf{x}, \textbf{x}') u_j(\textbf{x}') \thinspace d\textbf{x}'
    \label{eq:disp_delta}
\end{equation}
where $\bm{\mathcal{L}}'$ operates with respect to $\textbf{x}'$. Using integration by parts twice, the integral equation Eq. (\ref{eq:disp_delta}) can be converted into two boundary integrals and domain integrals as, 

\begin{equation}
\begin{split}
    u_i(\textbf{x}) & = \int_{\partial \mathcal{D}} G_{im}(\textbf{x}, \textbf{x}') \underbrace{\left[ C_{mkjl}^C \thinspace n_k(\textbf{x}') u_{j,l'}(\textbf{x}') \right]}_{\text{Traction: $t^C_{m}(\textbf{x}')$}} \thinspace d\textbf{x}' - \int_{\partial \mathcal{D}} \underbrace{\left[ C^C_{mkjl} \thinspace n_k(\textbf{x}') G_{ij, l'}(\textbf{x}, \textbf{x}') \right]}_{\text{Traction Green's function: $T_{im}(\textbf{x}, \textbf{x}')$}} u_m(\textbf{x}') \thinspace d\textbf{x}' \\
    & + \omega^2 \int_{\mathcal{D}} G_{im}(\textbf{x}, \textbf{x}') \rho_{mk}^C u_k(\textbf{x}') \thinspace d\textbf{x}' - \int_{\mathcal{D}} G_{im}(\textbf{x}, \textbf{x}') C_{mjkl}^C \varepsilon_{kl,j'}^*(\textbf{x}') \thinspace d\textbf{x}' - \omega^2 \int_{\mathcal{D}} G_{im}(\textbf{x}, \textbf{x}') f_{m}^*(\textbf{x}') \thinspace d\textbf{x}'
\end{split}
    \label{eq:disp_bdom}
\end{equation}
where $t^C_{m}(\textbf{x}') = C_{mkjl}^C \thinspace n_k(\textbf{x}') u_{j,l'}(\textbf{x}')$ represents the traction on the boundary; $T_{im}(\textbf{x}, \textbf{x}')$ = $C^C_{mkjl}  n_k(\textbf{x}')$ $G_{ij, l'}(\textbf{x}, \textbf{x}')$ is the Green's function for traction; $(.)_{,i'}$ refers to partial differentiation with respect to $x_i'$; and $\partial \mathcal{D}$ is the boundary of the composite domain $\mathcal{D}$, whose unit outward normal vector is $\textbf{n}$. 

Applying the integration by parts on the eigenstrain $\varepsilon_{kl,j'}$ and Green's function, the displacement in Eq. (\ref{eq:disp_bdom}) can be further simplified as, 

\begin{equation}
    \begin{split}
    u_i(\textbf{x}) & = \int_{\partial \mathcal{D}} G_{im}(\textbf{x}, \textbf{x}') t_m(\textbf{x}') - T_{im}(\textbf{x}, \textbf{x}') u_{m}(\textbf{x}') \thinspace d\textbf{x}' + \omega^2 \int_{\mathcal{D}} G_{im}(\textbf{x}, \textbf{x}') \rho_{mk}^C u_k(\textbf{x}') \thinspace d\textbf{x}'\\
    &  - \int_{\mathcal{D}} G_{im,j}(\textbf{x}, \textbf{x}') C_{mjkl}^C \varepsilon_{kl}^*(\textbf{x}') \thinspace d\textbf{x}' - \omega^2 \int_{\mathcal{D}} G_{im}(\textbf{x}, \textbf{x}') f_{m}^*(\textbf{x}') \thinspace d\textbf{x}'
    \end{split}
    \label{eq:disp_bdom2}
\end{equation}
where $t_m(\textbf{x}') = t_m^C(\textbf{x}') - t_m^*(\textbf{x}')$ refers to the physical boundary traction, and $t^*_{m}(\textbf{x}') = C_{mkjl}^C \thinspace n_k(\textbf{x}') \varepsilon_{jl}^*(\textbf{x}')$ is the traction arising from the eigenstrain on boundary. The latter vanishes when the inhomogeneities are separated from the boundary, and the comparison medium is identical to the matrix phase. 

Among the domain integrals in Eq. (\ref{eq:disp_bdom2}), the first one introduces the inertial effects, which will be converted into two subsequent boundary integrals. In comparison, the other two integrals evaluate the disturbances using eigen-fields, which are handled with Eshelby's formalism.

\subsection*{(i) Dual-reciprocity treatment of inertial integrals}
The dual-reciprocity technique was originally developed by Nardini and Brebbia \cite{Nardini1983} and was subsequently extended to two-dimensional elastodynamic problems by Samman and Rashed \cite{Samaan2007}. The key idea is to approximate the local displacement field using global interpolation functions and unknown virtual-source coefficients. For each interpolation function, a particular solution is constructed under the elastostatic differential operator $\mathcal{L}_{ij}$, such that the domain integrals can be transformed into boundary integrals using Betti's reciprocal theorem. 

Following the above concept, the displacement can be approximated by a global multiquadratic interpolation function as, 

\begin{equation}
    u_i(\textbf{x}) = \sum_{m = 1}^{NN + NS} \beta_{ij}(\textbf{x}, \textbf{x}^m) \alpha_{j}(\textbf{x}^m), \qquad \beta_{ij}(\textbf{x}, \textbf{x}^m) = \delta_{ij} \sqrt{|\textbf{x} - \textbf{x}^m|^2 + \varsigma^2}
    \label{eq:disp_approx}
\end{equation}
where $NN$ and $NS$ refer to the number of boundary nodes and interior interpolation nodes, respectively; $\textbf{x}^m$ denotes the interpolation point; $\beta_{ij}(\textbf{x}, \textbf{x}^m)$ is a second-rank global interpolation function constructed from a multiquadratic radial basis function with a shape parameter $\varsigma$; and $\alpha_{j}(\textbf{x}^m)$ are the virtual source coefficients. This paper uses $\varsigma = 0.15$ in the following analysis. Based on \cite{Samaan2007}, the specific particular solution $\Gamma_{ij}(\textbf{x}, \textbf{x}^m)$ are rearranged as, 

\begin{equation}
    \Gamma_{ij}(\textbf{x}, \textbf{x}^m) = \frac{1}{\mu^C} \left[ A(h) \delta_{ij} -  \gamma B(h) (x_i - x_i^m)(x_j - x_j^m) \right], \quad \mathcal{L}_{ik} \Gamma_{kj}(\textbf{x}, \textbf{x}^m) = \beta_{ij}(\textbf{x}, \textbf{x}^m)
    \label{eq:Gamma}
\end{equation}
and
\begin{equation}
\begin{aligned}
    A(h) & = \frac{1}{3} \left[ \frac{5 - \gamma}{15} h^3 + \frac{5 - 2\gamma}{5} h \varsigma^2 + \frac{5 \gamma -16}{12} \varsigma^3 + \frac{\gamma }{10 (h + \varsigma)}\varsigma^4 - \frac{(2 - \gamma) \varsigma^3}{2} \ln \left( \frac{h + \varsigma}{2 \varsigma} \right) \right] \\ 
    B(h) & = \frac{1}{15} \left(h + \frac{2 \varsigma^2}{h + \varsigma } - \frac{\varsigma^3}{2 (h + \varsigma)^2} \right), \quad h = \sqrt{|\textbf{x} - \textbf{x}^m|^2 + \varsigma^2},  \quad \gamma = \frac{\lambda^C + \mu^C}{\lambda^C + 2\mu^C}
\end{aligned}
    \label{eq:A_B}
\end{equation}

Using Betti's reciprocal theorem and assuming $\rho^C_{ij} = \rho^C \delta_{ij} $, the inertial effect-related domain integral in Eq. (\ref{eq:disp_bdom2}) can be transformed into the following boundary integrals,

\begin{small}
\begin{equation}
    \begin{split}
    \omega^2 \int_{\mathcal{D}} G_{im}(\textbf{x}, \textbf{x}') \rho_{mk}^C u_{k}(\textbf{x}') \thinspace d\textbf{x}' = -\rho^C \omega^2 \sum_{m = 1}^{NN + NS} & \alpha_{j}(\textbf{x}^m) \Big[ \Gamma_{ij}(\textbf{x}, \textbf{x}^m) + \int_{\partial \mathcal{D}} C_{skpl}^C n_{k}(\textbf{x}') G_{ip,l'}(\textbf{x}, \textbf{x}') \Gamma_{sj}(\textbf{x}', \textbf{x}^m) \thinspace d\textbf{x}' \\ & - \int_{\partial \mathcal{D}} G_{ip}(\textbf{x}, \textbf{x}') C_{pksl}^C n_k(\textbf{x}') \Gamma_{sj,l'}(\textbf{x}', \textbf{x}^m) \thinspace d\textbf{x}' \Big]
    \end{split}
    \label{eq:intertial_bie}
\end{equation}
\end{small}

\subsection*{(ii) Eshelby's formulation for disturbances by eigen-fields}

Since the matrix material is employed as the comparison medium, the eigen-fields vanish outside the inhomogeneities, which allows their contributions to be evaluated within each subdomain and subsequently superposed. For illustrative purposes, this paper considers piecewise uniform eigen-fields, such as $f^{I*}_{i}(\textbf{x}) = f_{i}^{I*}$ and $\varepsilon_{ij}^{I*}(\textbf{x}) = \varepsilon_{ij}^{I*}$ over the $\text{I}^\text{th}$ subdomain. The disturbed displacement caused by these eigen-fields can be expressed in terms of two sets of ``Eshelby's tensors'',

\begin{equation}
    - \int_{\mathcal{D}} G_{im}(\textbf{x}, \textbf{x}') C_{mjkl}^C \varepsilon_{kl,j'}^*(\textbf{x}') \thinspace d\textbf{x}' - \omega^2 \int_{\mathcal{D}} G_{im}(\textbf{x}, \textbf{x}') f_{m}^*(\textbf{x}') \thinspace d\textbf{x}' = \sum_{I=1}^{N_I} \left[ g_{ikl}(\textbf{x}) \varepsilon_{kl}^{I*} - \omega^2 L_{im}(\textbf{x}) f_{m}^{I*} \right]
    \label{eq:disturbance}
\end{equation}
where $g_{ikl}(\textbf{x})$ and $\omega^2 L_{im}(\textbf{x})$ are the Eshelby's tensor relating eigenstrain and eigen-body-force to displacement, respectively, with $\omega^2$ retained as an external factor. Following Mura's work, $g_{ikl}$ and $L_{im}$ can be expressed in terms of the superposition of domain integrals of the harmonic and biharmonic potentials, 

\begin{equation}
\begin{aligned}
     L_{im}(\textbf{x}) &= \frac{1}{4 \pi \mu^C} \left[ \delta_{im} \Phi  - \frac{\Psi_{,im}}{4 (1 - \nu^C)} \right]  \\ 
    g_{ikl}(\textbf{x}) & = \frac{1}{8 \pi (1 - \nu^C)} \left[ \Psi_{,kli} - 2 \nu^C  \delta_{kl} \Phi_{,i} - 2 (1 - \nu^C) (\delta_{ik} \Phi_{,l} + \delta_{il} \Phi_{,k}) \right]
\end{aligned}
    \label{eq:eshely_form}
\end{equation}
where the closed-form expressions of $\Phi = \int_{\Omega} \phi \thinspace d\textbf{x}'$ and $\Psi = \int_{\Omega} \psi \thinspace d\textbf{x}'$ have been reported in \cite{Mura1987, Wu2021_jam_polygonal,yin2022inclusion}. Both $g_{ikl}$ and $L_{im}$ are independent of the excitation frequency. The assumption of piecewise uniform eigen-fields is introduced only for a compact representation of the algorithm. Spatial variations of eigen-fields can be incorporated through higher-order polynomials \cite{Mura1987, Wu2021_jam_polygonal} or a refined discretization of each inhomogeneity \cite{zhou2015numerical}, as shown in \smsecref{sec:verify_FEM}. 

Replacing the domain integrals in Eq. (\ref{eq:disp_bdom2}) with Eqs. (\ref{eq:intertial_bie}) and (\ref{eq:disturbance}), the displacement field at any interior point can be obtained, 

\begin{equation}
\begin{split}
    u_i(\textbf{x}) & = \int_{\partial \mathcal{D}} G_{im}(\textbf{x}, \textbf{x}') t_m(\textbf{x}') - T_{im}(\textbf{x}, \textbf{x}') u_{m}(\textbf{x}') \thinspace d\textbf{x}'  -\rho^C \omega^2 \sum_{m = 1}^{NN + NS}  \alpha_{j}(\textbf{x}^m) \\ 
    & \quad \times \Big[ \Gamma_{ij}(\textbf{x}, \textbf{x}^m) + \int_{\partial \mathcal{D}} C_{skpl}^C n_{k}(\textbf{x}') G_{ip,l'}(\textbf{x}, \textbf{x}') \Gamma_{sj}(\textbf{x}', \textbf{x}^m) \thinspace d\textbf{x}' \\ & \quad - \int_{\partial \mathcal{D}} G_{ip}(\textbf{x}, \textbf{x}') C_{pksl}^C n_k(\textbf{x}') \Gamma_{sj,l'}(\textbf{x}', \textbf{x}^m) \thinspace d\textbf{x}' \Big] + \sum_{I=1}^{N_I} \left[ g_{ikl}(\textbf{x}) \varepsilon_{kl}^{I*} - \omega^2 L_{im}(\textbf{x}) f_{m}^{I*} \right]
\end{split}
    \label{eq:disp_final}
\end{equation}

As shown in Eq. (\ref{eq:disp_approx}), the virtual-source coefficients depend on displacements at interior interpolation points and boundary nodes. Therefore, the unknowns are the boundary responses, displacements at interior interpolation points, and two piecewise distributed eigen-fields. The detailed numerical implementation, discretization, and construction of global coefficient matrices to determine those unknowns are elaborated in \ref{sec:ibem_discretization}.

\subsection{Formulation of the elastodynamic eigenvalue problem}
\label{sec:ibem_eigen}
Using the elastostatic Green's function, the frequency-related inertial effects can be explicitly separated as an external factor $-\omega^2$, which allows the discretized elastodynamic system to be reformulated as a linear generalized eigenvalue problem. Although the subsequent homogenization studies focus on the Bloch-form boundary conditions, the underlying DR-iBEM formulation remains applicable to general elastodynamic boundary-value problems. Two types of boundary conditions are considered: (i) homogeneous boundary conditions, for which all prescribed boundary quantities vanish (zero); and (ii) Bloch-form boundary conditions, for which paired boundary quantities are connected by the phase factor $\exp[i \bm{\zeta} \cdot \bm{L}]$. The primary formal expressions are summarized as follows, and the detailed block operations are elaborated in \ref{sec:eigenvalue}. 

Specifically, for a rectangular unit cell, the Bloch-form boundary responses of the left $(L)$ and right $(R)$, bottom $(D)$ and top $(U)$ edges are related as follows,  

\begin{equation}
\begin{aligned}
\bm{u}^{L} \exp[i \zeta_1 L_1] &= \bm{u}^{R}, & \bm{t}^{L} \exp[i \zeta_1 L_1] + \bm{t}^{R} &= 0, \\
\bm{u}^{D} \exp[i \zeta_2 L_2] &= \bm{u}^{U}, & \bm{t}^{D} \exp[i \zeta_2 L_2] + \bm{t}^{U} &= 0.
\end{aligned}
\label{eq:bloch_connect}
\end{equation}
where superscripts $L, R, D, U$ denote responses on the left, right, bottom, and top boundaries, respectively; in the present formulation, the displacements and tractions on the left and bottom boundaries are treated as unknown variables. In contrast, those on the right and top boundaries can be obtained through Eq. (\ref{eq:bloch_connect}). It should be emphasized that the corner quantities are constrained by multiple constrained equations, which are handled by the double-node technique using discontinuous elements. Accordingly, the relations in Eq. (\ref{eq:bloch_connect}) can be expressed through the mapping operators in Eq. (\ref{eq:bloch_gen}), 

\begin{equation}
    \bm{u}^{BC, k} = \bm{R}_{u}(\bm{\zeta}) \bm{u}^{BC, n}, \quad \bm{t}^{BC, k} = \bm{R}_t(\bm{\zeta}) \bm{t}^{BC, n}
    \label{eq:bloch_gen}
\end{equation}
where superscripts $k$ and $n$ denote the eliminated and retained unknown variables, respectively; $\bm{R}_u$ and $\bm{R}_t$ are the displacement and traction mapping operators, whose nonzero entries contain the factors $\exp[i \bm{\zeta} \cdot \textbf{L}]$ and $-\exp[i \bm{\zeta} \cdot \textbf{L}]$, respectively. Note that $\bm{u}^{BC, n}$ also includes displacements at interior interpolation points. For homogeneous boundary conditions, $\bm{u}^{BC, k}$ and $\bm{t}^{BC, k}$ are set to zero. Through proper coefficient reorganization, both boundary conditions yield an identical block structure. Subsequently, the traction $\bm{t}^{BC, n}$ and eigenstrain $\bm{\varepsilon}^*$ are eliminated through block operations, while $\bm{u}^{BC, n}$ and $\bm{f}^*$ are retained as unknowns. With some straightforward derivation, the generalized eigenvalue problem can be formulated as, 

\begin{equation}
    \underbrace{\begin{bmatrix} \bm{K}_{11} & \textbf{0} \\ \bm{K}_{21} & \textbf{I}^f \end{bmatrix}}_{\bm{K}} \underbrace{\begin{bmatrix}  \bm{u}^{BC, n} \\ \bm{f}^* \end{bmatrix}}_{\bm{v}} = \underbrace{-\omega^2}_{\lambda} \underbrace{\begin{bmatrix} \bm{N}_{11} & \bm{N}_{12} \\ \bm{N}_{21} & \bm{N}_{22} \end{bmatrix}}_{\bm{N}} \underbrace{\begin{bmatrix}  \bm{u}^{BC, n} \\ \bm{f}^* \end{bmatrix}}_{\bm{v}}
    \label{eq:form_eigen}
\end{equation}
where the detailed coefficient reorganization, block operations, and explicit expressions of the coefficient matrices are elaborated in \ref{sec:eigenvalue}. It should be emphasized that both $\bm{K}$ and $\bm{N}$ are independent of the excitation frequency, and thus the eigenvalue problem can be solved without frequency sweeping.


\section{Homogenization for effective properties under Bloch-form boundary conditions}
\label{sec:homo}

The previous section developed the DR-iBEM algorithm to solve the boundary value problem of elastodynamic composites using the full-space elastostatic Green's function, which provides boundary responses and eigen-fields and obtains local elastic fields through post-processing. Using the DR-iBEM computational platform, this section develops an eigen-field-based homogenization framework to extract unique effective constitutive properties without introducing auxiliary residual fields. Based on the equivalent conditions in Eq. (\ref{eq:consist_cond}), the local stress and momentum can be written in terms of the comparison-medium properties, the local strain and velocity, and two eigen-fields. Following the classical comparison-medium formulations \cite{Willis1997, Milton2007}, the averaged stress and momentum can be written as, 

\begin{equation}
    \langle \sigma_{ij} \rangle = C^C_{ijkl} \langle \varepsilon_{kl} \rangle - C^C_{ijkl} \langle \varepsilon^*_{kl} \rangle, \quad \langle p_i \rangle = -i \omega \rho^C \langle u_{i} \rangle + i \omega \langle f_{i}^* \rangle 
    \label{eq:avg_cons}
\end{equation}
where the comparison medium is selected as an isotropic, homogeneous medium, i.e., $\bm{C}^C(\textbf{x}) = \bm{C}^C$ and $\rho^C(\textbf{x}) = \rho^C$; the velocity is given by $v_j = -i \omega u_j$ under time-harmonic excitation. Although Eq. (\ref{eq:avg_cons}) follows directly from averaging the local constitutive relations, it does not provide closed effective constitutive relations. As proposed in the pioneering works \cite{Willis1997, Milton2007}, both eigen-fields appear in the Fredholm-type integral equation, implying that the two eigen-fields are simultaneously related to averaged velocity and strain. Moreover, Srivastava \cite{Srivastava2015} emphasized that the effective constitutive relations cannot be obtained by directly averaging the local constitutive equations without accounting for the microscopic interactions. Hence, the present homogenization scheme does not assume that the averaged eigenstrain depends only on the averaged strain or that the averaged eigen-body-force depends only on the averaged velocity. Instead, the two eigen-fields are regarded as bridges between the microscopic fields and macroscopic averaged quantities. The primary objective is to find explicit linear mapping relations from the averaged strain and velocity to both averaged eigen-fields, from which the effective Willis constitutive properties can be determined.

\subsection{Fluctuating elastodynamic fields and their de-phased averages}
When the elastodynamic composite is subjected to Bloch-form boundary conditions, the local fields can be written as a phase-factor function multiplied by a periodic function. For instance, the displacement can be written as, 

\begin{equation}
    u_i(\textbf{x}) = \hat{u}_i(\textbf{x}) \exp[i \bm{\zeta} \cdot \textbf{x}]
    \label{eq:disp_decom}
\end{equation}
where $\bm{\zeta}$ is the two-dimensional Bloch wavenumber vector, and $\exp[i \bm{\zeta} \cdot \textbf{x}]$ is the phase-factor function. The symbol $\hat{(.)}$ refers to the de-phased part of the elastodynamic quantity, which is a periodic function over the unit cell. Following the mean-fluctuation decomposition in micromechanics \cite{NematNasser1993} and the de-phased averaging of Bloch fields \cite{Willis2011, NematNasser2011}, the de-phased elastodynamic quantities can be further decomposed into the macroscopic (de-phased average) and the microscopic (fluctuation) components, i.e., the displacement field, 

\begin{equation}
    \hat{u}_i(\textbf{x}) = \langle u_{i} \rangle + \hat{u}_i^p(\textbf{x})
    \label{eq:fluc_disp}
\end{equation}
where $\langle u_i \rangle$ refers to the de-phased average of the displacement field, which is equivalent to $ \int_{\mathcal{D}} \hat{u}_i(\textbf{x}) \thinspace d\textbf{x}/ A_{\mathcal{D}}$. Since $\hat{u}_i$ is periodic over the unit cell, $\langle u_i \rangle$ is constant. In contrast, the fluctuation part $\hat{u}_i^p$ varies with position and has zero mean over the unit cell. For an elastodynamic composite subjected to Bloch-form boundary conditions, the de-phased average of strain and displacement (or velocity) are kinematically constrained as, 

\begin{equation}
\begin{split}
    \langle \varepsilon_{ij} \rangle & = \frac{1}{2 A_{\mathcal{D}}} \int_{\mathcal{D}} \exp[-i \zeta_{m} x_m ] \left[ u_{i,j}(\textbf{x}) + u_{j, i}(\textbf{x}) \right] \thinspace d\textbf{x} \\ 
    & = \underbrace{\frac{1}{2 A_{\mathcal{D}}} \int_{\mathcal{D}} \frac{\partial}{\partial x_j} [ \exp[-i \zeta_m x_m] u_i(\textbf{x}) ] + \frac{\partial}{\partial x_i} [\exp[-i \zeta_m x_m] u_j(\textbf{x})] \thinspace d\textbf{x}}_{\text{Zero}} \\
    & \quad \quad + \frac{1}{2 A_{\mathcal{D}}}(i\zeta_i \int_{\mathcal{D}} \exp[-i \zeta_m x_m] u_j(\textbf{x}) \thinspace d\textbf{x} + i \zeta_j \int_{\mathcal{D}} \exp[-i \zeta_m x_m] u_i(\textbf{x}) \thinspace d\textbf{x}) \\
    & = i\frac{\zeta_i \langle u_j \rangle + \zeta_j \langle u_i \rangle}{2}
\end{split}
\label{eq:strain_lin}
\end{equation}
where the two boundary integrals vanish due to Bloch-form boundary conditions and the periodic properties of the de-phased displacement field. Based on Eq. (\ref{eq:strain_lin}), the de-phased average displacement and strain are linearly related through the prescribed Bloch wavenumber vector, which explains why the de-phased average strain and displacement cannot be treated as independent macroscopic quantities under a physical Bloch state. Therefore, directly identifying the complete set of effective constitutive properties from these macroscopic fields generally leads to non-unique admissible representatives without introducing additional independent constraints, as mentioned by Willis \cite{Willis2009} on one-dimensional layered composites. 

To address the non-uniqueness of effective constitutive relations, pioneers \cite{Willis2011, Willis2012_MOM, Nassar2015} introduced auxiliary residual fields within the source-driven homogenization framework, such as prescribed inelastic strains and body forces. The introduction of residual fields has two main purposes: (i) they provide independent excitation sources, which provide additional independent macroscopic responses to be generated for the identification of effective constitutive properties; and (ii) the fundamental variables can be redefined; for example, de-phased average strain $\langle \varepsilon_{ij} \rangle$ can be replaced with $\langle \varepsilon_{ij} - \varepsilon_{ij}^R \rangle$, where $\varepsilon_{ij}^R$ denotes the residual strain. Consequently, the redefined averaged strain and displacement are no longer kinematically constrained, as the residual strain can be prescribed independently. These additional degrees of freedom allow the effective constitutive relations to be uniquely identified.

Although the source-driven framework with residual fields can resolve the non-uniqueness of the effective constitutive relations, it also substantially increases computational cost and implementation complexity. In particular, the additional independent excitation sources, such as residual fields, generally introduce additional domain integrals to evaluate their disturbances. Recently, Wu and Yin \cite{Wu2026_mecmat} used de-phased, uniformly distributed inelastic strain as the residual field to extract unique effective kernels for one-dimensional layered composites, where line integrals of residual strain cannot be avoided. Such computational burdens may be manageable for 1D problems, where only one residual strain component is involved. However, the implementation becomes more cumbersome for 2D or 3D problems. Specifically, for the present 2D problem, three de-phased average strain components are kinematically related to two displacement components. A typical source-driven formulation requires five independent excitation cases, which consist of two body forces and three residual strain components. These multiple source responses calculations can be significantly expensive for specimens with a large number of inhomogeneities, and may introduce concerns regarding convergence, numerical stability, and accuracy. These computational challenges motivate the development of an alternative homogenization framework that extracts unique constitutive relations without introducing auxiliary residual fields or solving the corresponding source-driven problems.

Based on the DR-iBEM formulation in Eq. (\ref{eq:disp_strain_post}), the displacement and strain at interior field points can be obtained by post-processing the coefficient matrices and the system responses. Formally, the de-phased average displacement and strain can be expressed as the products of the assembled coefficient matrices and the response vector, 

\begin{equation}
\begin{aligned}
    \hat{u}_j(\textbf{x}) = \bm{\mathcal{Y}}_{j}(\textbf{x}) \thinspace \bm{\mathcal{X}}, \quad \langle u_j \rangle = \overline{\bm{\mathcal{Y}}}_{j} \thinspace \bm{\mathcal{X}}, \quad \hat{u}_j^p = \underbrace{(\bm{\mathcal{Y}}_{j}(\textbf{x}) - \overline{\bm{\mathcal{Y}}}_j)}_{\widetilde{\bm{\mathcal{Y}}}_j(\textbf{x}) } \bm{\mathcal{X}} \\ 
    \hat{\varepsilon}_{jk}(\textbf{x}) = \bm{\mathcal{Z}}_{jk}(\textbf{x}) \thinspace \bm{\mathcal{X}}, \quad \langle \varepsilon_{jk} \rangle = \overline{\bm{\mathcal{Z}}}_{jk} \thinspace \bm{\mathcal{X}}, \quad \hat{\varepsilon}_{jk}^p (\textbf{x}) = \underbrace{(\bm{\mathcal{Z}}_{jk}(\textbf{x}) - \overline{\bm{\mathcal{Z}}}_{jk} )}_{\widetilde{\bm{\mathcal{Z}}}_{jk} (\textbf{x})} \thinspace \bm{\mathcal{X}}
\end{aligned}
    \label{eq:ds_avg_flc}
\end{equation}
where $\bm{\mathcal{X}}$ refers to the global response vector defined in Eq. (\ref{eq:svec}); coefficient matrices $\bm{\mathcal{Y}}$ and $\overline{\bm{\mathcal{Y}}}$ correspond to the de-phased and de-phased average displacement, respectively; $\bm{\mathcal{Z}}$ and $\overline{\bm{\mathcal{Z}}}$ evaluate the de-phased and de-phased average strain, respectively. Hence, the fluctuation displacement and strain can be obtained through the coefficient matrices of their differences, which are denoted as $\widetilde{\bm{\mathcal{Y}}} = \bm{\mathcal{Y}}- \overline{\bm{\mathcal{Y}}}$ and $\widetilde{\bm{\mathcal{Z}}}=\bm{\mathcal{Z}} - \overline{\bm{\mathcal{Z}}}$, respectively. The detailed derivations to evaluate these coefficient matrices and the global response vector are provided in \ref{sec:avg_fluc}.

The periodic fluctuations of the de-phased displacement and strain fields (and other elastic quantities) can be determined by subtracting their corresponding unit-cell averages. The local responses are calculated through spatially dependent coefficient matrices, while their de-phased average counterparts are constant which are independent of the observation point for a given microstructure, frequency, and Bloch wavenumber vector. Consequently, the local fields, macroscopic de-phased averages, and periodic fluctuation components can all be evaluated from the same response vector $\bm{\mathcal{X}}$.

\subsection{Relations between eigen-fields and averaged elastodynamic fields}
The preceding subsection shows that the de-phased elastic fields and their average and fluctuation parts can be expressed in terms of the coefficient matrices and the response vector. As discussed in Eq. (\ref{eq:avg_cons}), if we can obtain the relations between the de-phased average eigen-fields and the averaged displacement/strain, we can extract the effective constitutive relations. Therefore, this subsection employs two equivalent conditions as an alternative route to find relations between eigen-fields and averaged elastodynamic fields. 

As indicated by Eq. (\ref{eq:consist_cond}), the de-phased displacement and strain fields can be recovered from the eigen-body-force and eigenstrain, respectively, by inverting the corresponding constitutive relations. Specifically, for a field point $\textbf{x}$, the de-phased displacement and strain are, 

\begin{equation}
    \hat{u}_i(\textbf{x}) = \exp[-i \zeta_m x_m] [\rho_{ij}^C - \rho_{ij}(\textbf{x})]^{-1} f_{j}^*(\textbf{x}), \quad \hat{\varepsilon}_{ij}(\textbf{x}) = \exp[-i \zeta_m x_m] \left[ C^C_{ijkl} - C_{ijkl}(\textbf{x}) \right]^{-1} C^C_{klmn} \varepsilon_{mn}^*(\textbf{x})
    \label{eq:ds_by_eigen}
\end{equation}

The equivalent conditions in Eq. (\ref{eq:consist_cond}) should be satisfied at every interior point, including the matrix and inhomogeneities. However, inverting these conditions requires special attention. If both material mismatch tensors, $\rho_{ij}^C - \rho_{ij}(\textbf{x})$ and $C^C_{ijkl} - C_{ijkl}(\textbf{x})$, are invertible throughout the specimen, Eq. (\ref{eq:ds_by_eigen}) can be applied to the entire specimen domain. As mentioned in Section \ref{sec:ibem}, to save computational effort, the present paper utilizes the matrix material as the comparison medium; therefore, Eq. (\ref{eq:ds_by_eigen}) can only be applied to subdomains, because $[\rho_{ij}^C - \rho_{ij}(\textbf{x})]^{-1}$ and $\left[ C^C_{ijkl} - C_{ijkl}(\textbf{x}) \right]^{-1}$ cannot be defined in the matrix phase with zero mismatches. Note that when the material contrast in either mass density or stiffness vanishes identically within a subdomain, the corresponding eigen-field vanishes and can be excluded from the unknowns and the related equivalent conditions. In particular, a numerical example is provided in \ref{sec:1D_case}.

Without loss of generality, consider the field point $\textbf{x}$ located within the $I^\text{th}$ subdomain, and substitute Eq. (\ref{eq:ds_by_eigen}) into Eq. (\ref{eq:ds_avg_flc}), which yields the fluctuation part of the de-phased displacement and strain, 

\begin{equation}
\begin{aligned}
    \exp[-i \zeta_m x_m] (\Delta \rho^I_{ij})^{-1} f_{j}^{I*} = \langle u_i \rangle + \hat{u}_i^p(\textbf{x}), \quad 
    \exp[-i \zeta_m x_m] (\Delta C^I_{ijkl})^{-1} C^C_{klmn} \varepsilon_{mn}^{I*} = \langle \varepsilon_{ij} \rangle + \hat{\varepsilon}_{ij}^p(\textbf{x})
\end{aligned}
    \label{eq:ds_eigen_fluc}
\end{equation}
where $\Delta \rho_{ij}^I = \rho^C_{ij} - \rho^I_{ij}$ and $\Delta C_{ijkl}^I = C^C_{ijkl} - C^I_{ijkl}$ refer to the material mismatches between the comparison medium and the $I^\text{th}$ subdomain in mass density and stiffness, respectively. Note that Eq. (\ref{eq:ds_eigen_fluc}) shows that the eigen-fields are linked with the average and fluctuation parts of the de-phased displacement and strain. Hence, replacing the two fluctuation terms in Eq. (\ref{eq:ds_eigen_fluc}) with those in Eq. (\ref{eq:ds_avg_flc}) with coefficient matrices, two additional equations for the de-phased average displacement and strain can be constructed as, 

\begin{equation}
\begin{aligned}
    \langle u_j \rangle & = \left( -\widetilde{\bm{\mathcal{Y}}}_j(\textbf{x}^{IC}) + \exp[-i \zeta_m x_m^{IC}] (\Delta \rho^I_{jl})^{-1} \textbf{P}_{f_l^*}^{I} \right) \bm{\mathcal{X}} = \bm{\mathcal{A}}_{j}(\textbf{x}^{IC}) \bm{\mathcal{X}} \\
    \langle \varepsilon_{jk} \rangle & = \left( -\widetilde{\bm{\mathcal{Z}}}_{jk}(\textbf{x}^{IC}) + \exp[-i \zeta_m x_m^{IC}] (\Delta C^I_{jkls})^{-1} C^C_{lspq} \textbf{P}_{\varepsilon_{pq}^*}^{I} \right) \bm{\mathcal{X}} = \bm{\mathcal{B}}_{jk}(\textbf{x}^{IC}) \bm{\mathcal{X}}
\end{aligned}
    \label{eq:detail_equiv}
\end{equation}
where two selection operators (vectors) $\textbf{P}_{f_l^*}^I$ and $\textbf{P}_{\varepsilon_{ls}^*}^I$ denote the selection operators that extract the corresponding eigen-body-force and eigenstrain in the $I^\text{th}$ subdomain from the response vector $\bm{\mathcal{X}}$. For instance, $\textbf{P}_{f^*_l}^I \bm{\mathcal{X}} = f_l^{I*}$ and $\textbf{P}_{\varepsilon^*_{pq}}^I \bm{\mathcal{X}} = \varepsilon_{pq}^{I*}$. Eq. (\ref{eq:detail_equiv}) establishes the relations between the microscopic response vector and the de-phased average displacement and strain by enforcing the eigen-field equivalent conditions at the center of each subdomain of $\textbf{x}^{IC}$. Assembling these similar relations over all subdomains yields a global linear system of the form $\bm{\mathcal{C}}\bm{\mathcal{X}}=\bm{\mathcal{I}}\hat{\textbf{U}}$, expressed as follows:

\begin{small}
\begin{equation}
\underbrace{
\begin{bmatrix}
\bm{\mathcal{A}}_{1}(\mathbf{x}^{1C}) \\
\bm{\mathcal{A}}_{2}(\mathbf{x}^{1C}) \\
\bm{\mathcal{B}}_{11}(\mathbf{x}^{1C}) \\
\bm{\mathcal{B}}_{22}(\mathbf{x}^{1C}) \\
\bm{\mathcal{B}}_{12}(\mathbf{x}^{1C}) \\
\vdots \\
\bm{\mathcal{A}}_{1}(\mathbf{x}^{N_I C}) \\
\bm{\mathcal{A}}_{2}(\mathbf{x}^{N_I C}) \\
\bm{\mathcal{B}}_{11}(\mathbf{x}^{N_I C}) \\
\bm{\mathcal{B}}_{22}(\mathbf{x}^{N_I C}) \\
\bm{\mathcal{B}}_{12}(\mathbf{x}^{N_I C})
\end{bmatrix}
}_{\bm{\mathcal{C}}}  
\underbrace{
\begin{bmatrix}
\bm{u}^{BC} \\ \bm{u}^{N} \\ \bm{t}^{BC} \\ \bm{f}^{*} \\ \bm{\varepsilon}^{*}
\end{bmatrix}
}_{\bm{\mathcal{X}}} \; 
\; = \;\underbrace{
\begin{bmatrix}
\textbf{I}^{(5)} \\ \vdots \\ \textbf{I}^{(5)}
\end{bmatrix}
}_{\bm{\mathcal{I}}}  
\;
\underbrace{
\begin{bmatrix}
\langle u_{1} \rangle \\
\langle u_{2} \rangle \\
\langle \varepsilon_{11} \rangle \\
\langle \varepsilon_{22} \rangle \\
\langle \varepsilon_{12} \rangle
\end{bmatrix}
}_{\hat{\textbf{U}}}
    \label{eq:ds_eigen_glb}
\end{equation}
\end{small}
where $\textbf{I}^{(5)}$ refers to the $5 \times 5$ identity matrix. The global linear system in Eq. (\ref{eq:ds_eigen_glb}) includes the full response vector, which comprises the boundary responses, interior nodal displacements, and two eigen-fields. Since the primary objective is to establish the direct relation between two eigen-fields and de-phased average displacement and strain, it is necessary to eliminate the auxiliary displacement and traction degrees of freedom. As indicated in Eq. (\ref{eq:bloch_rea}), the elimination can be achieved using the Bloch-form boundary conditions through a combination of dependent variables. Once the boundary and interior nodal responses are expressed in terms of the two eigen-fields, the global system can be reformulated with modified coefficient matrices involving only the eigen-field components. In this case, the original system becomes a reduced one that connects the eigen-fields to the de-phased average displacement and strain. The detailed implementation of the elimination process is developed in the following subsection. 
The uniqueness discussed herein is understood with respect to the prescribed de-phased averaging (with a uniform weight function) and the selected generalized macroscopic inputs, provided the eigen-response operator (matrix) is well-defined. It should be emphasized that this does not imply invariance of the effective constitutive relations under different averaging (weighting) schemes.

\subsection{Reduction of the global system and eigen-field response operators} \label{sec:homo_reduce}
As previously discussed in Section \ref{sec:ibem_eigen} (ii), when the specimen is subjected to Bloch-form boundary conditions, the boundary responses (including interior nodal displacements) can be classified into the unknown and dependent groups, which are denoted by superscripts $k$ and $n$, respectively. Since this subsection aims to find the relations between eigen-fields and de-phased average displacements and strains, the first step is to express the unknown boundary traction and displacement in terms of eigen-fields. Following Eq. (\ref{eq:bloch_rea}), the coefficient matrices can be rearranged and partitioned according to the corresponding degrees of freedom. Formally, it can be written as, 

\begin{equation}
    \begin{bmatrix} \bm{\mathcal{H}}^{11} & \bm{\mathcal{H}}^{12} \\ 
    \bm{\mathcal{H}}^{21} & \bm{\mathcal{H}}^\text{22} 
    \end{bmatrix} \begin{bmatrix} \bm{\mathcal{X}}^{1} \\ \bm{\mathcal{X}}^2 \end{bmatrix}
    = \begin{bmatrix} \textbf{0} \\ \textbf{0} \end{bmatrix}, \quad \bm{\mathcal{X}}^1 = \begin{bmatrix} \bm{u}^{BC, n} \\ \bm{t}^{BC, n} \end{bmatrix}, \quad \bm{\mathcal{X}}^2 = \begin{bmatrix} \bm{f}^* \\ \bm{\varepsilon}^* \end{bmatrix}
    \label{eq:block_rea_form}
\end{equation}
where the detailed components are listed as, 
\begin{equation}
\begin{aligned}
    \bm{\mathcal{H}}^{11} & = \begin{bmatrix} \overline{\bm{H}}^{d, n} + \omega^2 \overline{\bm{M}}^{d,n} & - \overline{\bm{S}}^{d,n} \end{bmatrix}, &\quad \bm{\mathcal{H}}^{12} & = \begin{bmatrix} \omega^2 \bm{L}^d & - \bm{J}^d \end{bmatrix} \\
    \bm{\mathcal{H}}^{21} & = \begin{bmatrix} \overline{\bm{H}}^{\rho, n} + \omega^2 \overline{\bm{M}}^{\rho, n} & - \overline{\bm{S}}^{\rho, n} \\ \overline{\bm{H}}^{C, n} + \omega^2 \overline{\bm{M}}^{C, n} & - \overline{\bm{S}}^{C, n} \end{bmatrix}, &\quad \bm{\mathcal{H}}^{22} & = \begin{bmatrix} \omega^2 \bm{L}^{\rho} + \textbf{I}^f & -\bm{J}^{\rho} \\ \omega^2 \bm{L}^{C} & -\bm{J}^{C} + \bm{C}^C \textbf{I}^{\varepsilon} \end{bmatrix}
\end{aligned}
    \label{eq:bloch_rea_2}
\end{equation}
Based on Eqs. (\ref{eq:block_rea_form}) and (\ref{eq:bloch_rea_2}), the unknown displacements and tractions ($\bm{\mathcal{X}}^1$) can be expressed in terms of eigen-fields only,  

\begin{equation}
    \bm{\mathcal{X}}^1 = -\left( \bm{\mathcal{H}}^{11} \right)^{-1} \bm{\mathcal{H}}^{12} \bm{\mathcal{X}}^2
    \label{eq:dt_in_eigen}
\end{equation}
where $\bm{\mathcal{H}}^{11}$ denotes the rearranged coefficient matrix of the conventional DRBEM for the homogeneous comparison medium under Bloch-form boundary conditions, whose invertibility requirements and conditions are discussed in the subsequent subsection. After incorporating the Bloch-form boundary constraints in Eq. (\ref{eq:bloch_gen}), the coefficient matrix $\bm{C}$ is reorganized into two blocks, $\bm{C}^{1}$ and $\bm{C}^{2}$, corresponding to $\bm{X}^{1}$ and $\bm{X}^{2}$, respectively. Substituting Eq. (\ref{eq:dt_in_eigen}) into Eq. (\ref{eq:ds_eigen_glb}) and reorganizing $\bm{\mathcal{X}}$ in terms $\bm{\mathcal{X}}^1$ and $\bm{\mathcal{X}}^2$, the global system of linear equations is reduced to the one connecting two eigen-fields in each subdomain and de-phased average displacement and strain,

\begin{equation}
    \bm{\mathcal{C}}^{1} \bm{\mathcal{X}}^{1} + \bm{\mathcal{C}}^{2} \bm{\mathcal{X}}^{2} = \left[ \bm{\mathcal{C}}^2 - \bm{\mathcal{C}}^1 \left( \bm{\mathcal{H}}^{11} \right)^{-1} \bm{\mathcal{H}}^{12} \right] \bm{\mathcal{X}}^2 = \bm{\mathcal{I}} \hat{\textbf{U}}
\label{eq:sys_eg_avg}
\end{equation}
which provides the linear mapping among two eigen-fields and de-phased average displacement/strain, 

\begin{equation}
    \bm{\mathcal{X}}^2 = \bm{\mathcal{R}}^{-1} \bm{\mathcal{I}} \hat{\textbf{U}}, \qquad \bm{\mathcal{R}} = \left[ \bm{\mathcal{C}}^2 - \bm{\mathcal{C}}^1 \left( \bm{\mathcal{H}}^{11} \right)^{-1} \bm{\mathcal{H}}^{12} \right] 
    \label{eq:map_eig_avg}
\end{equation}
where $\bm{\mathcal{R}}^{-1} \bm{\mathcal{I}}$ establishes the linear mapping from the five generalized elastodynamic inputs to the eigen-body-force and eigenstrain components in each subdomain, with dimensions $(5 N_I) \times 5$ for the two-dimensional problem. Specifically, these five generalized elastodynamic inputs consist of two displacement and three strain components, which are treated as separate arguments in the construction of the extended constitutive operator. It should be emphasized that for physically admissible Bloch states, the de-phased average displacement and strain must satisfy the kinematic constraint in Eq. (\ref{eq:strain_lin}). Therefore, the generalized elastodynamic inputs extend beyond the subspace of physically admissible Bloch responses, which allows the complete constitutive matrix to be constructed. The theoretical equivalence of the above construction and the conventional residual-field-driven homogenization approach is provided in Section \ref{sec:proof}, which considers de-phased, uniformly distributed residual strains. 

Using the matrix $\bm{\mathcal{R}}^{-1} \bm{\mathcal{I}}$, the de-phased average eigen-fields can be expressed in terms of de-phased displacement and strain through a linear mapping matrix $\bm{\mathcal{G}} = \bm{\mathcal{P}} \bm{\mathcal{R}}^{-1} \bm{\mathcal{I}}$, where $\bm{\mathcal{P}}$ refers to the de-phased spatial averaging operation. Specifically, $\bm{\mathcal{G}}$ can be constructed explicitly as, 

\begin{equation}
    \begin{bmatrix} \langle f_1^* \rangle \\ \langle f_2^* \rangle \\ \langle \varepsilon_{11}^* \rangle \\ \langle \varepsilon_{22}^* \rangle \\ \langle \varepsilon_{12}^* \rangle \end{bmatrix} = \begin{bmatrix} 
    \mathcal{G}_{11} & \mathcal{G}_{12} & \mathcal{G}_{13} & \mathcal{G}_{14} & \mathcal{G}_{15} \\
    \mathcal{G}_{21} & \mathcal{G}_{22} & \mathcal{G}_{23} & \mathcal{G}_{24} & \mathcal{G}_{25} \\
    \mathcal{G}_{31} & \mathcal{G}_{32} & \mathcal{G}_{33} & \mathcal{G}_{34} & \mathcal{G}_{35} \\
    \mathcal{G}_{41} & \mathcal{G}_{42} & \mathcal{G}_{43} & \mathcal{G}_{44} & \mathcal{G}_{45} \\
    \mathcal{G}_{51} & \mathcal{G}_{52} & \mathcal{G}_{53} & \mathcal{G}_{54} & \mathcal{G}_{55}
    \end{bmatrix} 
    \begin{bmatrix} \langle u_1 \rangle \\ \langle u_2 \rangle \\ \langle \varepsilon_{11} \rangle \\ \langle \varepsilon_{22} \rangle \\ \langle \varepsilon_{12} \rangle \end{bmatrix}
    \label{eq:lin_map}
\end{equation}
where the matrix component $\mathcal{G}_{ij} = \sum_{I=1}^{N_I} w^I \left[\mathcal{R}^{-1} \mathcal{I}\right]  (5(I-1) + i, j)$, in which $\left[\mathcal{R}^{-1} \mathcal{I}\right](5(I-1) + i, j)$ refers to matrix component at the $(5(I-1) + i)^\text{th}$ row and $j^\text{th}$ column; $w^I$ represents the weight of the $I^\text{th}$ subdomain, which depends on the interpolation of the eigen-fields. For piecewise uniform eigen-fields in physical space, as illustrated in Section \ref{sec:ibem}, the averaging weight is $w^I = \dfrac{1}{A_{\mathcal{D}}} \int_{\Omega^I} \exp[-i\bm{\zeta}\cdot\textbf{x}] \, \mathrm{d}\textbf{x}$. Note that the averaging matrix $\bm{\mathcal{P}}$ is independent of the excitation frequency. Substituting Eq. (\ref{eq:lin_map}) into Eq. (\ref{eq:avg_cons}) yields the effective constitutive relations. For compactness, the following coefficient matrices are introduced, 

\begin{equation}
\begin{aligned}
    \begin{bmatrix} c_{11} & c_{12} & c_{13} \\ c_{21} & c_{22} & c_{23} \\ c_{31} & c_{32} & c_{33} \end{bmatrix} &= \begin{bmatrix} C_{1111}^C & C_{1122}^C & 2 C_{1112}^C \\ C_{2211}^C & C^C_{2222} & 2C^C_{2212} \\ C^C_{1211} & C^C_{1222} & 2C^C_{1212}\end{bmatrix} \\ \mathcal{E}_{\alpha j} = c_{\alpha 1} \mathcal{G}_{3j} + c_{\alpha 2} \mathcal{G}_{4j} + c_{\alpha 3} & \mathcal{G}_{5j}, \quad \alpha = 1, 2, 3, \quad j = 1, 2, 3, 4, 5
    \end{aligned}
\end{equation}
and the effective properties in Eq. (\ref{eq:cons_law}) can be explicitly obtained as, 

\begin{equation}
    \begin{bmatrix} \langle \sigma_{11} \rangle \\ \langle \sigma_{22} \rangle \\ \langle \sigma_{12} \rangle \\ \langle p_{1} \rangle \\ \langle p_{2} \rangle \end{bmatrix} 
    = \begin{bmatrix} c_{11} - \mathcal{E}_{13} & c_{12} - \mathcal{E}_{14} & c_{13}-\mathcal{E}_{15} & \frac{\mathcal{E}_{11}}{i \omega} & \frac{\mathcal{E}_{12}}{i \omega} \\ 
    c_{21} - \mathcal{E}_{23} & c_{22} - \mathcal{E}_{24} & c_{23} - \mathcal{E}_{25} & \frac{\mathcal{E}_{21}}{i \omega} & \frac{\mathcal{E}_{22}}{i \omega} \\ 
    c_{31} - \mathcal{E}_{33} & c_{32} - \mathcal{E}_{34} & c_{33} - \mathcal{E}_{35} & \frac{\mathcal{E}_{31}}{i \omega} & \frac{\mathcal{E}_{32}}{i \omega} \\ 
     i \omega \mathcal{G}_{13} & i \omega \mathcal{G}_{14} & i \omega \mathcal{G}_{15} & \rho^C - \mathcal{G}_{11} & -\mathcal{G}_{12} \\ 
     i \omega \mathcal{G}_{23} & i \omega \mathcal{G}_{24} & i \omega \mathcal{G}_{25} & - \mathcal{G}_{21} & \rho^C-\mathcal{G}_{22} \end{bmatrix} \;
     \begin{bmatrix} \langle \varepsilon_{11} \rangle \\ \langle \varepsilon_{22} \rangle \\ \langle \varepsilon_{12} \rangle \\ \langle v_1 \rangle \\ \langle v_{2} \rangle \end{bmatrix}
    \label{eq:effec_detail}
\end{equation}

The resulting formulation evaluates Willis-type effective properties through the relations between eigen-fields and averaged macroscopic fields. This homogenization scheme directly constructs the effective operator and does not introduce auxiliary residual fields or solve their related boundary value problems, saving the computational cost of evaluating domain integrals of residual fields and performing matrix decomposition. Moreover, the derivations in Section \ref{sec:proof} establish the theoretical equivalence between the present homogenization scheme and the conventional residual-field-driven homogenization approach. This equivalence justifies extracting the complete elastodynamic Willis constitutive operator from independent generalized macroscopic inputs.

\subsection{Singularity conditions and effective constitutive properties}
\label{sec:homo_singular}

\subsubsection*{(i) The coefficient matrix of $\bm{\mathcal{H}}^{11}$ from the conventional DRBEM} 
The coefficient matrix of $\bm{\mathcal{H}}^{11}$ from the conventional DRBEM formulation depends on the homogeneous comparison medium under Bloch-form boundary conditions, which can be chosen differently from the particle or matrix phases. The invertibility of $\bm{\mathcal{H}}^{11}$ is determined by the dispersion characteristics of the homogeneous comparison medium instead of those of the actual heterogeneous composite. Hence, this coefficient matrix is generally invertible unless the prescribed frequency $\omega$ and Bloch wavenumber vector $\bm{\zeta}$ coincide with an eigen-pair of the homogeneous comparison medium. In a particulate composite, inhomogeneities can significantly change dispersion characteristics, and the dispersion relations of the actual composite and the homogeneous comparison medium generally differ. For instance, even when $(\omega, \bm{\zeta})$ coincides with a Bloch eigenstate of the actual composite, $\bm{\mathcal{H}}^{11}$ generally remains invertible. Therefore, the elimination process in Eqs. (\ref{eq:block_rea_form}) and (\ref{eq:dt_in_eigen}) can still be conducted at the resonant frequencies of the actual composites, provided that the selected comparison medium does not share the same eigenmode.

However, the invertibility requirement of $\bm{\mathcal{H}}^{11}$ introduces an important limitation associated with the selection of the comparison medium. When $(\omega, \bm{\zeta})$ coincides with the Bloch eigenpair of the homogeneous comparison medium, $\bm{\mathcal{H}}^{11}$ becomes singular even though the pair does not belong to the dispersion spectrum of the actual composite. Consequently, the elimination process in Eq. (\ref{eq:dt_in_eigen}) is no longer applicable. Note that such a singularity does not necessarily imply that the actual boundary value problem of the composite specimen is singular, because the corresponding frequency and Bloch wavenumber vector may not satisfy the dispersion relation of the composite. This mathematical difficulty results from the particular algebraic decomposition. Since the actual local responses and effective constitutive relations are independent of the selection of the comparison medium, an alternative comparison medium can avoid this singularity and restore the applicability of the elimination process.

\subsubsection*{(ii) The coefficient matrix of  $\bm{\mathcal{R}}$}
The invertibility of coefficient matrix $\bm{\mathcal{R}}$ in Eq. (\ref{eq:map_eig_avg}) requires further examination, in particular when the frequency and Bloch wavenumber vector coincide with a Bloch eigenmode of the actual composite. In this case, the full coefficient matrix in Eq. (\ref{eq:block_rea_form}) is singular. Based on the previous discussion of $\bm{\mathcal{H}}^{11}$, the singularity condition can be expressed through the Schur complement, provided $\bm{\mathcal{H}}^{11}$ is invertible,

\begin{equation}
\det \left[ \bm{\mathcal{H}}^{22} - \bm{\mathcal{H}}^{21} (\bm{\mathcal{H}}^{11})^{-1}
\bm{\mathcal{H}}^{12} \right]=0
\label{eq:s_comp}
\end{equation}

Unlike the Schur complement in Eq. (\ref{eq:s_comp}), the coefficient matrix of $\bm{\mathcal{R}}$ is obtained by combining the conventional DRBEM formulation with equivalent conditions, in which the de-phased average and fluctuation parts have been separated. Hence, $\bm{\mathcal{R}}$ exhibits a different structure from the Schur complement in Eq. (\ref{eq:s_comp}), which implies that two coefficient matrices generally do not share the same singularity conditions. Note that the homogeneous Bloch eigenvalue problem determines whether the composite admits a nontrivial displacement field without any external loads. In contrast, the rearranged formulation links the eigen-fields to five independently prescribed generalized macroscopic inputs, which consists of two displacement and three strain components. Such independent macroscopic inputs allow the microscopic fluctuation fields to be determined without imposing the macroscopic kinematic constraints associated with the particular Bloch state. Therefore, the construction of a unique eigen-field response operator may remain effective even at a Bloch eigenfrequency, provided that the coefficient matrix is still invertible. 

However, it should be emphasized that the invertibility of $\bm{\mathcal{R}}$ does not hold at every frequency and Bloch wavenumber. For instance, a nontrivial eigen-field configuration associated with vanishing generalized macroscopic inputs may make the rearranged system singular. The condition can be further clarified by considering a Bloch eigenmode with vanishing de-phased average displacement, i.e., $\langle u_i \rangle = 0$. For a nontrivial Bloch eigenmode, the de-phased average strain and displacement are kinematically related, and therefore the de-phased average strain $\langle \varepsilon_{ij} \rangle = 0$. Based on Eq. (\ref{eq:dt_in_eigen}) and provided that the coefficient matrix $\bm{\mathcal{H}}^{11}$ is invertible, the nontrivial Bloch eigenmode requires the eigen-field response vector is nonzero, i.e., $\bm{\mathcal{X}}^2 \neq \textbf{0}$. Substituting those conditions into Eq. (\ref{eq:sys_eg_avg}) yields, 

\begin{equation}
    \bm{\mathcal{R}} \bm{\mathcal{X}}^{2} = \textbf{0}, \quad \bm{\mathcal{X}}^{2} \neq \textbf{0}
    \label{eq:eigen_nonzero}
\end{equation}
because the right-hand side of Eq. (\ref{eq:eigen_nonzero}) is zero, while the vector $\bm{\mathcal{X}}^2 \neq \textbf{0}$. This result further demonstrates that a Bloch eigenmode with vanishing de-phased average displacement is a sufficient condition for the singularity of $\bm{\mathcal{R}}$ in Eq. (\ref{eq:map_eig_avg}). However, this sufficient condition does not imply the invertibility of $\bm{\mathcal{R}}$ when the de-phased average displacement of a Bloch eigenmode is nonzero. When $\bm{\mathcal{R}}$ remains invertible, the effective constitutive properties can be extracted at a resonant frequency, even when the original coefficient matrix in Eq. (\ref{eq:block_rea_form}) becomes singular. Specifically, Section \ref{sec:efc_resonant} presents numerical examples for $\bm{\zeta} = (0, 10)$ and $\bm{\zeta} = (3, 3)$ to examine the distinction by extracting effective properties at the resonant frequencies. 

Beyond the invertibility of $\bm{\mathcal{R}}$, another fundamental question remains to be investigated. Because the effective constitutive properties are extracted by averaging the $\bm{\mathcal{R}}^{-1} \mathcal{I}$ over the entire composite specimen, the singularity of $\bm{\mathcal{R}}^{-1}$ can directly affect the resulting effective constitutive tensors. However, as numerical results presented in Section \ref{sec:examples}, i.e., the effective mass density components at Bloch wavenumber $\bm{\zeta} = (10, 0)$ in Fig. \ref{fig:M3-032-R-100}, $\rho_{11}^\text{eff}$ and $\rho_{22}^\text{eff}$ exhibit markedly different frequency-dependent behaviors in the vicinity of certain singular frequencies of $\bm{\mathcal{R}}^{-1}$. This phenomenon suggests that the singularity of $\bm{\mathcal{R}}^{-1}$ itself does not necessarily lead to singular behavior in each effective constitutive component. Therefore, the determination of singular frequencies or resonant frequencies of the coefficient matrix $\bm{\mathcal{R}}$ is insufficient to fully characterize the singular behaviors of every individual component. Motivated by this observation, the following discussion examines the residues related to these singular frequencies to formulate a criterion for removable and non-removable singularities in all effective constitutive components.

\subsubsection*{(iii) Identification of singularities in every effective constitutive component}
Before discussing the singularities in effective tensors, this subsection first identifies the frequencies at which the coefficient matrix $\bm{\mathcal{R}}$ is singular. Note that the coefficient matrix $\bm{\mathcal{R}}$ in Eq. (\ref{eq:map_eig_avg}) contains the component $(\bm{\mathcal{H}}^{11})^{-1}$, which exhibits a nonlinear dependence on $\omega^2$. To avoid solving the nonlinear eigenvalue problem, this subsection refers back to Eq. (\ref{eq:sys_eg_avg}) and reformulates it without eliminating the response vector $\bm{\mathcal{X}}^1$,

\begin{equation}
    \underbrace{ \begin{bmatrix} \bm{\mathcal{H}}^{11} & \bm{\mathcal{H}}^{12} \\ \bm{\mathcal{C}}^1 & \bm{\mathcal{C}}^2 \end{bmatrix} }_{\bm{\mathcal{Q}}}
    \begin{bmatrix} \bm{\mathcal{X}}^1 \\ \bm{\mathcal{X}}^2 \end{bmatrix} =
    \begin{bmatrix} \textbf{0} \\ \bm{\mathcal{I}}
    \end{bmatrix} \widehat{\textbf{U}}
    \label{eq:aug_cons}
\end{equation}
Provided that $\bm{\mathcal{H}}^{11}$ is invertible, the determinant of the coefficient matrix $\bm{\mathcal{Q}}$ can be simplified as $\det(\bm{\mathcal{Q}}) = \det(\bm{\mathcal{H}}^{11}) \det(\bm{\mathcal{R}})$, since $\bm{\mathcal{R}}$ is the Schur complement of $\bm{\mathcal{H}}^{11}$ in $\bm{\mathcal{Q}}$. Hence, the singular frequencies of $\bm{\mathcal{R}}$ can be determined by examining the singularity of $\bm{\mathcal{Q}}$. As Eqs. (\ref{eq:assem_coef}), (\ref{eq:detail_equiv}), and (\ref{eq:bloch_rea_2}) show, the matrix components $\bm{\mathcal{H}}^{11}$, $\bm{\mathcal{H}}^{12}$, $\bm{\mathcal{C}}^1$, and $\bm{\mathcal{C}}^{2}$ can be decomposed into frequency-independent and frequency-dependent ($\omega^2$) parts, which allows the singular frequencies to be directly identified through a linear generalized eigenvalue problem. 

Similar to the formulation in Section \ref{sec:ibem_eigen}, the coefficient matrix $\bm{\mathcal{Q}}(\omega, \bm{\zeta}) = \bm{\mathcal{Q}}^S(\bm{\zeta}) + \omega^2\bm{\mathcal{Q}}^F(\bm{\zeta})$, where the superscripts $S$ and $F$ refer to the static and frequency-dependent contributions, respectively. Both $\bm{\mathcal{Q}}^S(\bm{\zeta})$ and $\bm{\mathcal{Q}}^F(\bm{\zeta})$ are independent of frequency, because the frequency dependence arises from the external factor $\omega^2$. Subsequently, the singular frequencies of $\bm{\mathcal{Q}}$ can be determined by solving the linear generalized eigenvalue problem, $-\bm{\mathcal{Q}}^S \bm{b}_s = \omega_s^2 \bm{\mathcal{Q}}^F \bm{b}_s, \bm{b}_s \neq \textbf{0}$. The finite eigenvalues of this generalized eigenvalue problem determine the squared singular frequencies of $\bm{\mathcal{Q}}$. These frequencies are also singular frequencies of $\bm{\mathcal{R}}$, provided that $\bm{\mathcal{H}}^{11}$ remains invertible. However, it should be emphasized that the generalized eigenvalue problem for $\bm{\mathcal{Q}}$ is substantially different from the conventional Bloch eigenvalue problem in Section \ref{sec:ibem_eigen}. The present one determines the singularity frequencies related to the effective constitutive relations; in contrast, the former one concerns the resonant frequencies of the actual composite. 

Consider a nonzero singular frequency $\omega_{s}$ related to a simple finite eigenvalue $\omega_s^2$, the corresponding left $\bm{a}_{s}$ and right $\bm{b}_{s}$ eigenvectors can be defined by $\bm{\mathcal{Q}}(\omega_s)\bm{b}_s = \textbf{0}$ and $\bm{a}_{s}^\dagger \bm{\mathcal{Q}}(\omega_{s}) = \textbf{0}^T$. Note that the treatment of multiple eigenvalues requires a more general spectral analysis and is beyond the scope of the present work. Based on Keldysh's theorem for simple eigenvalues (see Eq. (6) and Theorem 2.4 in \cite{Beyn2012}), the inverse of $\bm{\mathcal{Q}}$ admits the following expansion in the vicinity of a nonzero singular frequency $\omega_{s}$, 

\begin{equation}
    \bm{\mathcal{Q}}^{-1}(\omega) = \frac{\bm{T}_{s}}{\omega - \omega_{s}} + \bm{V}_{s}(\omega)
    \label{eq:Q_expansion}
\end{equation}
where $\bm{T}_{s}$ is the residue of $\bm{\mathcal{Q}}^{-1}$ at the singular frequency $\omega_{s}$, and $\bm{V}_{s}(\omega)$ is holomorphic in a neighborhood of $\omega_{s}$. Without the normalization in Eq. (5) of \cite{Beyn2012}, the residue matrix $\bm{T}_{s}$ can be further expressed with the corresponding left and right eigenvectors, 

\begin{equation}
    \bm{T}_{s} = \frac{\bm{b}_{s} \bm{a}_{s}^\dagger}{ \bm{a}_{s}^\dagger \bm{\mathcal{Q}}'(\omega_{s}) \bm{b}_{s} } = \frac{\bm{b}_{s} \bm{a}_s^\dagger }{2 \omega_{s} \bm{a}_{s}^\dagger \bm{\mathcal{Q}}^F \bm{b}_{s}}
     \label{eq:Q_residue}
\end{equation}
where $\bm{\mathcal{Q}}'(\omega_{s}) = \frac{\partial \bm{\mathcal{Q}}}{\partial \omega}|_{\omega = \omega_{s}}$. Because $\bm{\mathcal{Q}} = \bm{\mathcal{Q}}^S(\bm{\zeta}) + \omega^2\bm{\mathcal{Q}}^F(\bm{\zeta})$, the partial differentiation with respect to $\omega$ (at $\omega_{s}$) yields $2 \omega_{s} \bm{\mathcal{Q}}^F$. Therefore, both the singular frequencies and residues of $\bm{\mathcal{Q}}^{-1}$ can be handled by the linear generalized eigenvalue problem. 

It should be emphasized that the effective constitutive properties are obtained using the eigen-field response operator $\bm{\mathcal{R}}^{-1} \bm{\mathcal{I}}$ in Eq. (\ref{eq:map_eig_avg}), which do not use the complete inverse matrix $\bm{\mathcal{Q}}^{-1}$. Hence, the left and right eigenvectors are partitioned based on the block structure of $\bm{\mathcal{Q}}$ as, $\bm{a}_{s} = \begin{bmatrix} \bm{a}_{s}^1 & \bm{a}_{s}^2 \end{bmatrix}^T$ and $\bm{b}_{s} = \begin{bmatrix} \bm{b}_{s}^1 & \bm{b}_{s}^2 \end{bmatrix}^T$. According to the partitioned eigenvectors, the eigen-field response operator $\bm{\mathcal{R}}^{-1}\bm{\mathcal{I}}$ can be obtained equivalently from the lower-right (corner) block of $\bm{\mathcal{Q}}^{-1}$ multiplied by $\bm{\mathcal{I}}$. Hence, the residue of the eigen-field response operator can be directly extracted from Eq. (\ref{eq:Q_residue}). Finally, as Eq. (\ref{eq:lin_map}) indicates, the coefficient matrix $\bm{\mathcal{G}}$ can be obtained through de-phased averaging of the eigen-field response operator $\bm{\mathcal{R}}^{-1} \bm{\mathcal{I}}$. Because such an averaging process ($\bm{\mathcal{P}}$) is linear and independent of the frequency $\omega$, the residue of $\bm{\mathcal{G}}$ is obtained by applying the same de-phased averaging procedure to the residue of $\bm{\mathcal{R}}^{-1} \bm{\mathcal{I}}$, 

\begin{equation}
    \mathop{\mathrm{Res}}_{\omega=\omega_s} \left[ \bm{\mathcal{R}}^{-1}\bm{\mathcal{I}} \right] = \frac{\bm{b}_s^2 ( \bm{a}_s^2 )^\dagger \bm{\mathcal{I}}}{2 \omega_{s} \bm{a}_{s}^\dagger \bm{\mathcal{Q}}^F \bm{b}_{s}}, \qquad 
    \mathop{\mathrm{Res}}_{\omega=\omega_s} \bm{\mathcal{G}} = \frac{(\bm{\mathcal{P}}\bm{b}_s^2)
        (\bm{a}_s^2)^\dagger \bm{\mathcal{I}}}{2 \omega_{s} \bm{a}_{s}^\dagger \bm{\mathcal{Q}}^F \bm{b}_{s}}
    \label{eq:RG_residue}
\end{equation}
where the numerator is expressed as the outer product of two vectors. Consequently, the residue matrix of $\bm{\mathcal{G}}$ has rank at most $1$, and has rank exactly $1$ when both vectors are nonzero. This rank-one structure reveals that the singular behaviors of different components of $\bm{\mathcal{G}}$ are not independent, but originate from the same singular mode. Hence, the singularity in a particular component of $\bm{\mathcal{G}}$ can be eliminated if the corresponding component of either $\bm{\mathcal{P}}\bm{b}_s^2$ or $(\bm{a}_s^2)^\dagger\bm{\mathcal{I}}$ is zero. The former is related to the de-phased average of the eigen-field, and the latter implies that the corresponding macroscopic inputs cannot excite the singular mode.

Since Eq. (\ref{eq:RG_residue}) derives the residue of the linear mapping matrix $\bm{\mathcal{G}}$, the residue of the effective constitutive components can then be obtained using constitutive relations, as shown in Eq. (\ref{eq:effec_detail}). Because these constitutive transformations are holomorphic at singular frequencies, the singular behavior of each constitutive component is now governed by its residue. In particular, a nonzero residue indicates a non-removable singularity in the effective constitutive component, and a vanishing residue implies that the singularity of that component is removable. Therefore, although the coefficient matrix $\bm{\mathcal{R}}$ is singular at certain frequencies $\omega_{s}$, the effective constitutive components may not share the same singular behavior. Unlike the determination of singular frequencies alone, the present residue analysis allows the singular behaviors of each effective constitutive component to be characterized, particularly for some singularities with small residues. Consequently, the singular frequencies of the augmented coefficient matrix only identify the candidate constitutive poles; however, it is the respective residues that determines whether these poles can survive the reflection onto the effective constitutive operator and its individual components. Specific numerical analysis of the residue in Section \ref{sec:efc_resonant} shows that removable and non-removable singularities can coexist. 

\section{Theoretical equivalence of the proposed homogenization framework and the residual-source-driven approach} \label{sec:proof}

This section provides mathematical justification for the theoretical equivalence between the residual-source-free (present) homogenization framework and conventional residual-source-driven approaches. Specifically, this section employs the solution decomposition to construct a comparison-medium particular solution for residual fields. Subtracting the particular solution from the complete response provides the same integral formulation and eigen-response operator matrix as those obtained without residual fields. In addition, \smsecref{sec:Fourier_proof} employs the Fourier-series-based homogenization method \cite{NematNasser2011} and compares the coefficient operator (matrices) with the nonzero Fourier modes. Both derivations show that the residual-source-free and residual-source-driven approaches share the same linear mappings from their respective generalized macroscopic inputs to the eigen-fields. Therefore, the two formulations yield the same effective constitutive operator. 

To identify the unique effective kernels, Willis \cite{Willis2011} introduced residual fields in the source-driven framework, where the residual fields serve as independent driving sources and yield modified macroscopic variables that are not constrained by the kinematic relations in Eq. (\ref{eq:strain_lin}). Specifically, as Eq. (5.9) in \cite{Willis2011} indicates, $j(x) = \tilde{j} \omega_0(x - y) e^{-iky}$, the residual fields can be defined as some constants multiplied by the de-phasing factor and the weight function, in which the weight function modulates the source distribution. A uniform weight function yields spatially uniform de-phased residual fields, such as inelastic strains. Our recent work \cite{Wu2026_mecmat} used the spatially de-phased uniform inelastic strain as the de-phased residual field to extract the unique effective kernels of laminated composites, which agree well with Willis' exact homogenization method using microstructure-specific Green's functions \cite{Willis2009, Willis2012_MOM}. Hence, the following derivation examines whether the two formulations share the same fluctuation and eigen-field response operators, which lead to the same effective constitutive properties. It should be emphasized that this equivalence only concerns the effective constitutive operator, rather than the local fields under different driving conditions. 

Following Willis' construction, we establish the connection by introducing spatially uniform de-phased body forces and de-phased inelastic strains, $\varepsilon_{ij}^R$, into the two homogenization methods. The choice of spatially uniform de-phased residual fields is sufficient here because it allows independent macroscopic mechanical-strain inputs while contributing only to the zero Fourier mode. Accordingly, the effective constitutive relations involving residual strains bridge macroscopic stress/momentum and macroscopic displacement/mechanical strain, i.e., $\langle \varepsilon_{ij} - \varepsilon_{ij}^R \rangle$. The de-phased body forces and inelastic strains are uniform over the unit cell, which can be written as $\hat{f}_i(\textbf{x}) = \hat{f}_i^0$ and $\hat{\varepsilon}^R_{ij}(\textbf{x}) = \hat{\varepsilon}_{ij}^R$, respectively. The de-phased local constitutive relations, in which the mechanical strain is obtained by subtracting the inelastic strain, can be expressed as, 

\begin{equation}
    \hat{\sigma}_{ij}(\textbf{x}) = C_{ijkl}(\textbf{x}) \left[ \left(i \zeta_l + \frac{\partial}{\partial x_l} \right) \hat{u}_k(\textbf{x}) - \hat{\varepsilon}_{kl}^R \right] , \quad \hat{p}_{i}(\textbf{x}) = -i \omega \rho_{ij}(\textbf{x}) \hat{u}_{j}(\textbf{x})
    \label{eq:loc_four}
\end{equation}
Following the equivalent conditions in Eq. (\ref{eq:consist_cond}), Eq. (\ref{eq:loc_four}) is rewritten in terms of the comparison medium, eigen-fields, and residual fields. In the following, the material mismatch tensors are previously defined as $\Delta C_{ijkl}^I = C^C_{ijkl} - C^I_{ijkl}$ and $\Delta \rho_{ij}^I = \rho^C \delta_{ij} - \rho^I_{ij}$, consistently with the derivation in Section \ref{sec:ibem_discretization} and \ref{sec:fourier_der},

\begin{equation}
    \hat{\sigma}_{ij}(\textbf{x}) =  C^C_{ijkl} \left[ \left(i \zeta_l + \frac{\partial}{\partial x_l} \right) \hat{u}_k(\textbf{x}) - \hat{\varepsilon}_{kl}^R \right] - C^C_{ijkl} \hat{\varepsilon}_{kl}^{*}(\textbf{x}), \quad \hat{p}_i(\textbf{x}) = -i \omega \rho^C \hat{u}_{i}(\textbf{x}) + i \omega \hat{f}_{i}^*(\textbf{x}) 
    \label{eq:loc_four_re}
\end{equation}

Substituting Eq. (\ref{eq:loc_four_re}) into Eq. (\ref{eq:motion_harmonic}), the governing equation includes eigen-fields and residual-fields, 

\begin{equation}
\begin{split}
    C^C_{ijkl} \left( i \zeta_j + \frac{\partial}{\partial x_j} \right) \left( i \zeta_l + \frac{\partial}{\partial x_l} \right) \hat{u}_{k}(\textbf{x}) + \rho^C \omega^2 \hat{u}_i(\textbf{x}) & = \Big[ \omega^2 \hat{f}_{i}^*(\textbf{x}) + C^C_{ijkl} \left( i \zeta_j + \frac{\partial}{\partial x_j} \right) \hat{\varepsilon}_{kl}^*(\textbf{x}) \\ 
    & + C^C_{ijkl} \left( i \zeta_j + \frac{\partial}{\partial x_j} \right) \hat{\varepsilon}_{kl}^R - \hat{f}_i^0 \Big]
\end{split}
    \label{eq:elastic_fluc_re}
\end{equation}

Because the de-phased residual fields are spatially uniform, the last two terms in Eq. (\ref{eq:elastic_fluc_re}) reduce to $i \zeta_j C^C_{ijkl} \hat{\varepsilon}_{kl}^R - \hat{f}_i^0$, which is constant over the unit cell. The constant residual term allows us to construct a particular solution that accounts for the residual fields, and then subtract it from the complete elastodynamic response. Specifically, a comparison-medium particular solution can be defined as, 

\begin{equation}
    u_i^{S}(\textbf{x}) = \exp[i \bm{\zeta} \cdot \textbf{x}] \hat{u}_i^S
    \label{eq:res_def_dis}
\end{equation}
where the superscript $S$ denotes the constructed comparison-medium particular solution, which corresponds to the residual term. Substituting Eq. (\ref{eq:res_def_dis}) into the governing equation of the homogeneous comparison medium and canceling the common phase factor $\exp[i \bm{\zeta} \cdot \textbf{x}]$ yields a constant de-phased particular solution $\hat{u}_i^S$ as follows:

\begin{equation}
    \left[ \omega^2 \rho^C \delta_{ik} - C^C_{ijkl} \zeta_j \zeta_l \right] \hat{u}^S_k = i \zeta_j C_{ijkl}^C \hat{\varepsilon}_{kl}^R - \hat{f}_i^0
    \label{eq:par_sol} \quad \text{or equivalently} \quad \hat{u}_k^S = \mathcal{D}_{ki}(\bm{\zeta}, \textbf{0})^{-1} \left[ i \zeta_j C_{ijmn}^C \hat{\varepsilon}_{mn}^R - \hat{f}_i^0 \right]
\end{equation}
where the comparison-medium operator is $\mathcal{D}_{ik}(\bm{\zeta}, \textbf{0}) = \omega^2 \rho^C \delta_{ik} - C^C_{ijkl} \zeta_j \zeta_l$. Its second argument, $\textbf{0}$, specifies the zero reciprocal-lattice vector, which is consistent with the notation introduced for nonzero Fourier modes in \ref{sec:fourier_der}. Given the Bloch wavenumber vector and frequency, the linear operator and the de-phased residual term are constant over the unit cell, so the constructed de-phased particular solution is spatially constant. The invertibility condition is associated with the dispersion relation of the comparison medium and is similar to the discussion on $\bm{\mathcal{H}}^{11}$ in Section \ref{sec:homo}, which is not repeated below.

Applying the boundary integral equation in Eq. (\ref{eq:disp_bdom2}), the particular solution can be expressed as, 

\begin{equation}
    \begin{split}
    u_i^S(\textbf{x}) & = \int_{\partial \mathcal{D}} G_{im}(\textbf{x}, \textbf{x}') t_m^S(\textbf{x}') - T_{im}(\textbf{x}, \textbf{x}') u_{m}^S(\textbf{x}') \thinspace d\textbf{x}' + \omega^2 \int_{\mathcal{D}} G_{im}(\textbf{x}, \textbf{x}') \rho_{mk}^C u_k^S(\textbf{x}') \thinspace d\textbf{x}'\\
    &  - \int_{\mathcal{D}} G_{im,j}(\textbf{x}, \textbf{x}') C_{mjkl}^C \varepsilon_{kl}^R(\textbf{x}') \thinspace d\textbf{x}' + \int_{\mathcal{D}} G_{im}(\textbf{x}, \textbf{x}') f_{m}^0(\textbf{x}') \thinspace d\textbf{x}'
    \end{split}
    \label{eq:disp_par}
\end{equation}
where the traction is $t_{m}^S(\textbf{x}') = C^C_{mkjl} n_k(\textbf{x}') (\varepsilon_{jl}^S - \varepsilon_{jl}^R)$. The complete displacement, including effects of residual fields and eigen-fields, can be expressed as, 

\begin{equation}
    \begin{split}
    u_i(\textbf{x}) & = \int_{\partial \mathcal{D}} G_{im}(\textbf{x}, \textbf{x}') t_m(\textbf{x}') - T_{im}(\textbf{x}, \textbf{x}') u_{m}(\textbf{x}') \thinspace d\textbf{x}' + \omega^2 \int_{\mathcal{D}} G_{im}(\textbf{x}, \textbf{x}') \rho_{mk}^C u_k(\textbf{x}') \thinspace d\textbf{x}'\\
    &  - \int_{\mathcal{D}} G_{im,j}(\textbf{x}, \textbf{x}') C_{mjkl}^C [\varepsilon_{kl}^R(\textbf{x}') + \varepsilon_{kl}^*(\textbf{x}')] \thinspace d\textbf{x}' + \int_{\mathcal{D}} G_{im}(\textbf{x}, \textbf{x}') [f_{m}^0(\textbf{x}') - \omega^2 f_{m}^*(\textbf{x}')] \thinspace d\textbf{x}'
    \end{split}
    \label{eq:disp_overall}
\end{equation}
where the complete traction becomes $t_m(\textbf{x}') = C^C_{mkjl} n_k(\textbf{x}') (\varepsilon_{jl} - \varepsilon^*_{jl} - \varepsilon_{jl}^R)$. Subtracting the particular solution from the complete response provides, 

\begin{equation}
\begin{split}
    u_i(\textbf{x}) - u_i^S(\textbf{x}) & = \int_{\partial \mathcal{D}} G_{im}(\textbf{x}, \textbf{x}') t_m^A(\textbf{x}') - T_{im}(\textbf{x}, \textbf{x}') [u_{m}(\textbf{x}') - u_m^{S}(\textbf{x}')] \thinspace d\textbf{x}'  \\ & + \omega^2 \int_{\mathcal{D}} G_{im}(\textbf{x}, \textbf{x}') \rho_{mk}^C [u_k(\textbf{x}') - u_k^S(\textbf{x}')] \thinspace d\textbf{x}'\\
    &  - \int_{\mathcal{D}} G_{im,j}(\textbf{x}, \textbf{x}') C_{mjkl}^C \varepsilon_{kl}^*(\textbf{x}') \thinspace d\textbf{x}' - \omega^2 \int_{\mathcal{D}} G_{im}(\textbf{x}, \textbf{x}') f_{m}^*(\textbf{x}') \thinspace d\textbf{x}'
\end{split}
    \label{eq:disp_sub}
\end{equation}
where $t_{m}^A(\textbf{x}') = C^C_{mkjl} n_k(\textbf{x}') (\varepsilon_{jl} - \varepsilon_{jl}^S - \varepsilon^*_{jl})$. It should be emphasized that Eq. (\ref{eq:disp_sub}) contains no explicit residual field terms, because their contributions or effects have been absorbed into the particular solution. Hence, it shares the same boundary integral structure as the residual-source-free formulation. Based on the coefficient matrices in Eq. (\ref{eq:ds_avg_flc}) in Section \ref{sec:homo}, the differences between the complete and particular displacement and strain fields can be expressed using the same coefficient matrices, 

\begin{equation}
    \begin{aligned}
    \hat{u}_j(\textbf{x}) - \hat{u}_j^S = \bm{\mathcal{Y}}_j(\textbf{x}) \bm{\mathcal{X}}', \quad \langle u_j \rangle - \hat{u}_j^S = \overline{\bm{\mathcal{Y}}}_j \bm{\mathcal{X}}', \quad \hat{u}_j^p - \hat{u}_j^{S,p} = \hat{u}_j^p = \tilde{\bm{\mathcal{Y}}}_j(\textbf{x}) \bm{\mathcal{X}}' \\
    \hat{\varepsilon}_{jk}(\textbf{x}) - \hat{\varepsilon}_{jk}^S = \bm{\mathcal{Z}}_{jk}(\textbf{x}) \thinspace \bm{\mathcal{X}}', \quad \langle \varepsilon_{jk} \rangle - \hat{\varepsilon}_{jk}^S= \overline{\bm{\mathcal{Z}}}_{jk} \thinspace \bm{\mathcal{X}}', \quad \hat{\varepsilon}_{jk}^p (\textbf{x}) - \hat{\varepsilon}_{jk}^{S,p} = \hat{\varepsilon}_{jk}^p =(\bm{\mathcal{Z}}_{jk}(\textbf{x}) - \overline{\bm{\mathcal{Z}}}_{jk}) \bm{\mathcal{X}}'
    \end{aligned}
    \label{eq:ds_avg_flc_re}
\end{equation}
where the de-phased particular displacement and strain fields are constant over the unit cell, so their de-phased fluctuation components vanish. The coefficient matrices $\bm{\mathcal{Y}}$ and $\bm{\mathcal{Z}}$ are exactly the same as in Eq. (\ref{eq:ds_avg_flc}), but the solution vector must be modified to account for the subtraction in Eq. (\ref{eq:disp_sub}) as,

\begin{equation}
    \bm{\mathcal{X}}' = \begin{bmatrix}
        \bm{u}^{BC} - \bm{u}^{S, BC} & \bm{u}^N - \bm{u}^{S, N} & \bm{t}^{A} & \bm{f}^* & \bm{\varepsilon}^*
    \end{bmatrix}^T
\end{equation}

Based on the equivalent conditions in Eq. (\ref{eq:consist_cond}), the de-phased eigen-body-force within the $\text{I}^\text{th}$ subdomain can be written as, 

\begin{equation}
\begin{aligned}
    \hat{f}^{I*}_{i} = \Delta \rho_{ij}^I \hat{u}_j = \Delta \rho^I_{ij} \left[ \bm{\mathcal{Y}}_{j}(\textbf{x}) \bm{\mathcal{X}}' + \hat{u}_j^S \right] = \Delta \rho^I_{ij} \left[ \left( \overline{\bm{\mathcal{Y}}}_j \bm{\mathcal{X}}' + \hat{u}_j^S \right) + \tilde{\bm{\mathcal{Y}}}_j(\textbf{x}) \bm{\mathcal{X}}' \right] = \Delta \rho^I_{ij} \left[ \langle u_j \rangle + \tilde{\bm{\mathcal{Y}}}_j(\textbf{x}) \bm{\mathcal{X}}' \right] 
    \end{aligned}
    \label{eq:up_for}
\end{equation}

The equivalent stress conditions require modification to account for the prescribed residual strain, $C_{ijkl}^C \hat{\varepsilon}_{kl}^{I*} = \Delta C_{ijkl}^I \left[ \hat{\varepsilon}_{kl} - \hat{\varepsilon}_{kl}^R \right]$. Substituting Eq. (\ref{eq:ds_avg_flc_re}) into the modified equivalent stress condition provides, 

\begin{equation}
\begin{split}
    C_{ijkl}^C \hat{\varepsilon}_{kl}^{I*} & = \Delta C^I_{ijkl} \left[ \bm{\mathcal{Z}}_{kl}(\textbf{x}) \bm{\mathcal{X}}' + \hat{\varepsilon}_{kl}^S - \hat{\varepsilon}_{kl}^R \right] = \Delta C^I_{ijkl} \left[ (\overline{\bm{\mathcal{Z}}}_{kl} \bm{\mathcal{X}}' + \hat{\varepsilon}_{kl}^S) + \tilde{\bm{\mathcal{Z}}}_{kl}(\textbf{x}) \bm{\mathcal{X}}'- \hat{\varepsilon}_{kl}^R \right] \\
    & = \Delta C^I_{ijkl} \left[ \langle \varepsilon_{kl} - \varepsilon_{kl}^R \rangle + \tilde{\bm{\mathcal{Z}}}_{kl}(\textbf{x}) \bm{\mathcal{X}}' \right]
\end{split}
\label{eq:up_str}
\end{equation}

Following the derivation process in Eqs. (\ref{eq:ds_eigen_fluc}) and (\ref{eq:detail_equiv}), the de-phased average displacement and mechanical strain in Eqs. (\ref{eq:up_for}) and (\ref{eq:up_str}) can be isolated as, 

\begin{equation}
    \begin{aligned}
    \langle u_j \rangle & = \left( -\widetilde{\bm{\mathcal{Y}}}_j(\textbf{x}^{IC}) + \exp[-i \zeta_m x_m^{IC}] (\Delta \rho^I_{jl})^{-1} \textbf{P}_{f_l^*}^{I} \right) \bm{\mathcal{X}}' = \bm{\mathcal{A}}_{j}(\textbf{x}^{IC}) \bm{\mathcal{X}}' \\
    \langle \varepsilon_{jk} - \varepsilon_{jk}^R \rangle & = \left( -\widetilde{\bm{\mathcal{Z}}}_{jk}(\textbf{x}^{IC}) + \exp[-i \zeta_m x_m^{IC}] (\Delta C^I_{jkls})^{-1} C^C_{lspq} \textbf{P}_{\varepsilon_{pq}^*}^{I} \right) \bm{\mathcal{X}} '= \bm{\mathcal{B}}_{jk}(\textbf{x}^{IC}) \bm{\mathcal{X}}'
    \end{aligned}
\end{equation}

These relations have the same form as Eq. (\ref{eq:detail_equiv}). The essential distinction lies in the definition of the generalized macroscopic elastodynamic inputs. In particular, the averaged total strain is replaced by the averaged mechanical strain. Assembling these relations over all subdomains, following the same construction procedure as for Eq. (\ref{eq:detail_equiv}), yields the global system of linear equations, with the generalized macroscopic inputs as $\hat{\textbf{U}}' = \begin{bmatrix} \langle u_{1} \rangle & \langle u_{2} \rangle & \langle \varepsilon_{11} - \varepsilon_{11}^R \rangle & \langle \varepsilon_{22} - \varepsilon_{22}^R \rangle & \langle \varepsilon_{12} - \varepsilon_{12}^R \rangle \end{bmatrix}^T$. 

%

Hence, the two formulations differ only in their respective solution vectors and generalized macroscopic inputs, and the underlying linear mapping is unchanged, 

\begin{equation}
    \begin{aligned}
    \bm{\mathcal{C}} \bm{\mathcal{X}} &= \bm{\mathcal{I}} \hat{\textbf{U}}, \quad \text{without residual fields} \\
    \bm{\mathcal{C}} \bm{\mathcal{X}}' &= \bm{\mathcal{I}} \hat{\textbf{U}}', \quad \text{with residual fields}
    \end{aligned}
\end{equation}
It should be emphasized that subtracting the particular solution eliminates the explicit contributions of the residual fields from the boundary integral equation, while their contributions to the equivalent conditions have been accounted in Eqs. (\ref{eq:up_for}) and (\ref{eq:up_str}). Therefore, the discretization of Eq. (\ref{eq:disp_sub}) provides the same relation between the boundary responses and eigen-fields as that in the residual-source-free formulation, 

\begin{equation}
    \bm{\mathcal{H}}^{11} \bm{\mathcal{X}}^{1'} + \bm{\mathcal{H}}^{12} \bm{\mathcal{X}}^{2'} = \textbf{0}, \quad \bm{\mathcal{X}}^{1'} = \begin{bmatrix} \bm{u}^{BC, n} - \bm{u}^{S, BC} \\ \bm{t}^{A, n} \end{bmatrix}, \quad \bm{\mathcal{X}}^{2'}= \begin{bmatrix} \bm{f}^* \\ \bm{\varepsilon}^* \end{bmatrix}
\end{equation}
Provided that $\bm{\mathcal{H}}^{11}$ is invertible, the boundary response can be expressed in terms of the eigen-fields as $\bm{\mathcal{X}}^{1'} = -(\bm{\mathcal{H}}^{11})^{-1} \bm{\mathcal{H}}^{12} \bm{\mathcal{X}}^{2'}$, which provides, 

\begin{equation}
    \bm{\mathcal{C}}^1 \bm{\mathcal{X}}^{1'} + \bm{\mathcal{C}}^2 \bm{\mathcal{X}}^{2'} = \left[ \bm{\mathcal{C}}^2 - \bm{\mathcal{C}}^1(\bm{\mathcal{H}}^{11})^{-1} \bm{\mathcal{H}}^{12}\right]\bm{\mathcal{X}}^{2'} = \bm{\mathcal{I}} \hat{\textbf{U}}'
\end{equation}
which provides the same coefficient matrix $\bm{\mathcal{R}}$ as that defined in Eq. (\ref{eq:map_eig_avg}). Hence, the eigen-fields in the two formulations can be expressed as, 

\begin{equation}
    \begin{aligned}
        \bm{\mathcal{X}}^2 &= \bm{\mathcal{R}}^{-1} \bm{\mathcal{I}} \hat{\textbf{U}}, \quad \text{without residual fields} \\
        \bm{\mathcal{X}}^{2'} &= \bm{\mathcal{R}}^{-1} \bm{\mathcal{I}} \hat{\textbf{U}}', \quad \text{with residual fields}
    \end{aligned}
\end{equation}
Therefore, although the residual-source-driven formulation and the residual-source-free construction have different generalized macroscopic inputs due to the definition of strain, they share the same eigen-field response operator (matrix). Applying the same de-phased averaging procedure to the eigen-fields provides identical linear mappings from their respective generalized macroscopic inputs to the averaged eigen-fields, and therefore they share the same effective constitutive operator.

While the residual-source-driven formulation extracts the effective constitutive properties through several prescribed auxiliary residual sources, the present formulation directly constructs the complete and unique Willis effective constitutive operator without solving the residual-source-driven boundary value problems. It should be emphasized that the five components of $\hat{\textbf{U}}$ are treated as independent generalized macroscopic inputs in the construction of the constitutive operator. The independence should be distinguished from independent realization under prescribed residual fields. In particular, the independent realization requires the residual sources and macroscopic inputs mapping to have full rank at a given Bloch wavenumber vector and frequency. Based on the previous derivation, this additional condition is not necessary to establish the equivalence of the eigen-response operator matrices.

\section{Cross-validation and examples}
\label{sec:examples}

This section cross-validates the proposed DR-iBEM-based homogenization framework against the Fourier-series-based method \cite{Srivastava2011} and the finite element method (FEM) with residual fields. Particular emphasis is placed on the distinction between Bloch resonant frequencies and constitutive pole frequencies, and the selective manifestations of constitutive singularities through residue analysis. The homogenization framework is further compared against the exact homogenization method for a 1D laminated composite in \ref{sec:1D_case}. 

\subsection{Geometry, material properties, and boundary conditions}
\label{sec:geo_bound}

\begin{figure}
    \centering
    \includegraphics[width=0.5\linewidth]{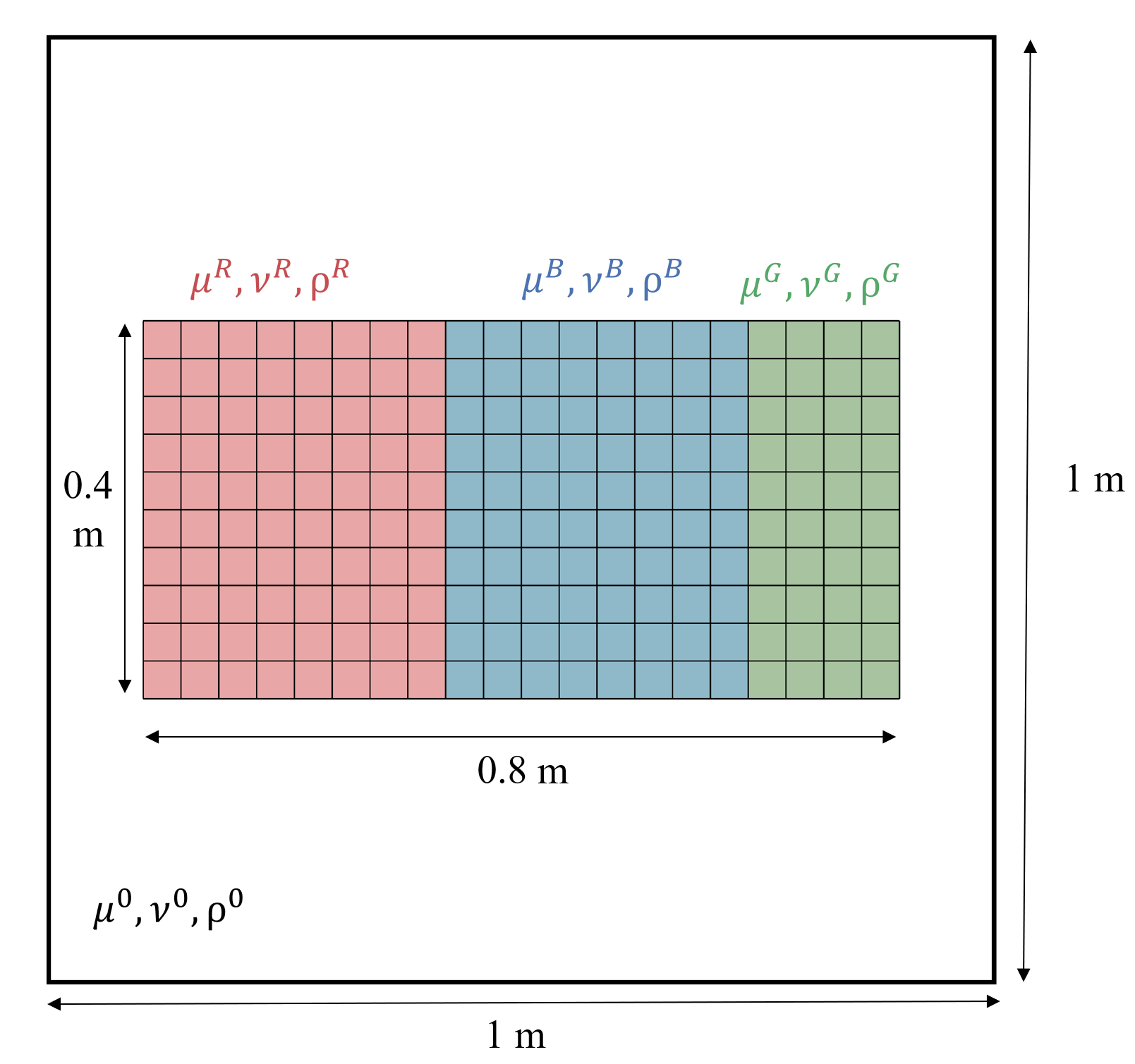}
    \caption{Schematic plot of a square composite containing $200$ uniformly distributed square inhomogeneities within the region $0.8 \times 0.4$ m, and the area fraction of inhomogeneities is $32\%$. The composite specimen is under Bloch-form boundary conditions with the Bloch wavenumber vector $\bm{\zeta}$. The red, blue, and green regions exhibit three different material properties, which are denoted by $R, G$, and $B$, respectively.}
    \label{fig:three_mat}
\end{figure}

As Fig. \ref{fig:three_mat} shows, a square composite specimen of length $1$ m is under Bloch-form boundary conditions, with Bloch wavenumber vector $\bm{\zeta}$. $200$ square inhomogeneities are uniformly distributed within the region $0.8 \times 0.4$ m, whose length is $0.04$ m, and the area fraction $\sum_{I=1}^{N_I} A_{\Omega^I}/A_{\mathcal{D}} = 32\%$. This relatively simple microstructure is selected to provide a reproducible benchmark for alternative homogenization methods rather than to reflect the computational limitations of the DR-iBEM.

The inhomogeneous region, with dimensions of $0.8\times0.4$, is divided into three small regions, denoted by red, blue, and green, respectively. The isotropic material properties are specified as follows: (i) the matrix, $\mu^0=30$ GPa, $\nu^0=0.2$, and $\rho^0=2,500$ kg/m$^3$; (ii) the red region, consisting of 8 columns of inhomogeneities, $\mu^R=60$ GPa, $\nu^R=0.15$, and $\rho^R=8,500$ kg/m$^3$; (iii) the blue region, consisting of 8 columns of inhomogeneities, $\mu^B=100$ GPa, $\nu^B=0.2$, and $\rho^B=6,500$ kg/m$^3$; and (iv) the green region, consisting of 4 columns of inhomogeneities, $\mu^G=400$ GPa, $\nu^G=0.25$, and $\rho^G=4,500$ kg/m$^3$. The frequency range $f\in[0,2000]$ Hz is considered, with a sampling interval of $20$ Hz.

In the following case studies, the Fourier-series-based homogenization utilizes $201^2 - 1$ series terms, with $201$ reciprocal-lattice nodes in each direction. The DR-iBEM employs $400$ boundary elements, $404$ boundary nodes, $8\times8$ evenly distributed interior interpolation nodes, and $100\times100$ evenly distributed sampling points to evaluate the averaged elastodynamic fields. The corners are handled using the double-node technique with eight discontinuous elements. The DR-iBEM employs piecewise uniform eigen-fields in physical space, while the Fourier-series formulation utilizes piecewise uniform de-phased eigen-fields. The convergence and computational efficiency results are elaborated in \smsecref{sec:comp_effc}.

The cross-validation considers three Bloch wavenumber vectors, $\bm{\zeta}=(0,0)$, $(10,0)$, and $(0,10)$, to demonstrate the frequencey-wavenumber dependence of the effective constitutive properties. For compactness of the main text, two cases $\bm{\zeta} = (0, 0)$ and $(0, 10)$ are discussed in \ref{sec:case00} and \ref{sec:case010} of the Supplemental Materials, respectively. 

\subsection{\texorpdfstring{Bloch wavenumber vector $\bm{\zeta} = (10,0)$}{}}

\begin{figure}[!htbp]
    \centering
    \includegraphics[width=1\linewidth]{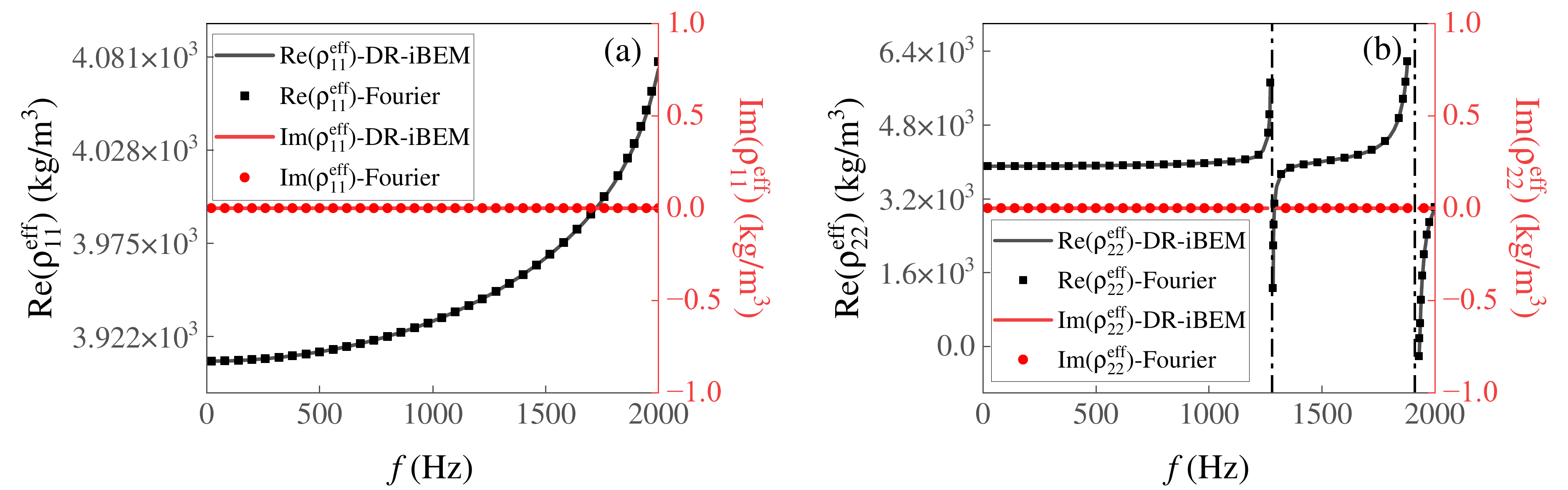}
    \caption{Comparison and variation of the effective mass density components between the DR-iBEM and Fourier-series-based homogenization method, (a) $\rho_{11}^\text{eff}$ and (b) $\rho_{22}^\text{eff}$. The frequency $f \in [0, 2000]$ Hz, and the Bloch wavenumber vector $\bm{\zeta} = (10, 0)$.}
    \label{fig:M3-032-R-100}
\end{figure}

\begin{figure}[!htbp]
    \centering
    \includegraphics[width=0.6\linewidth]{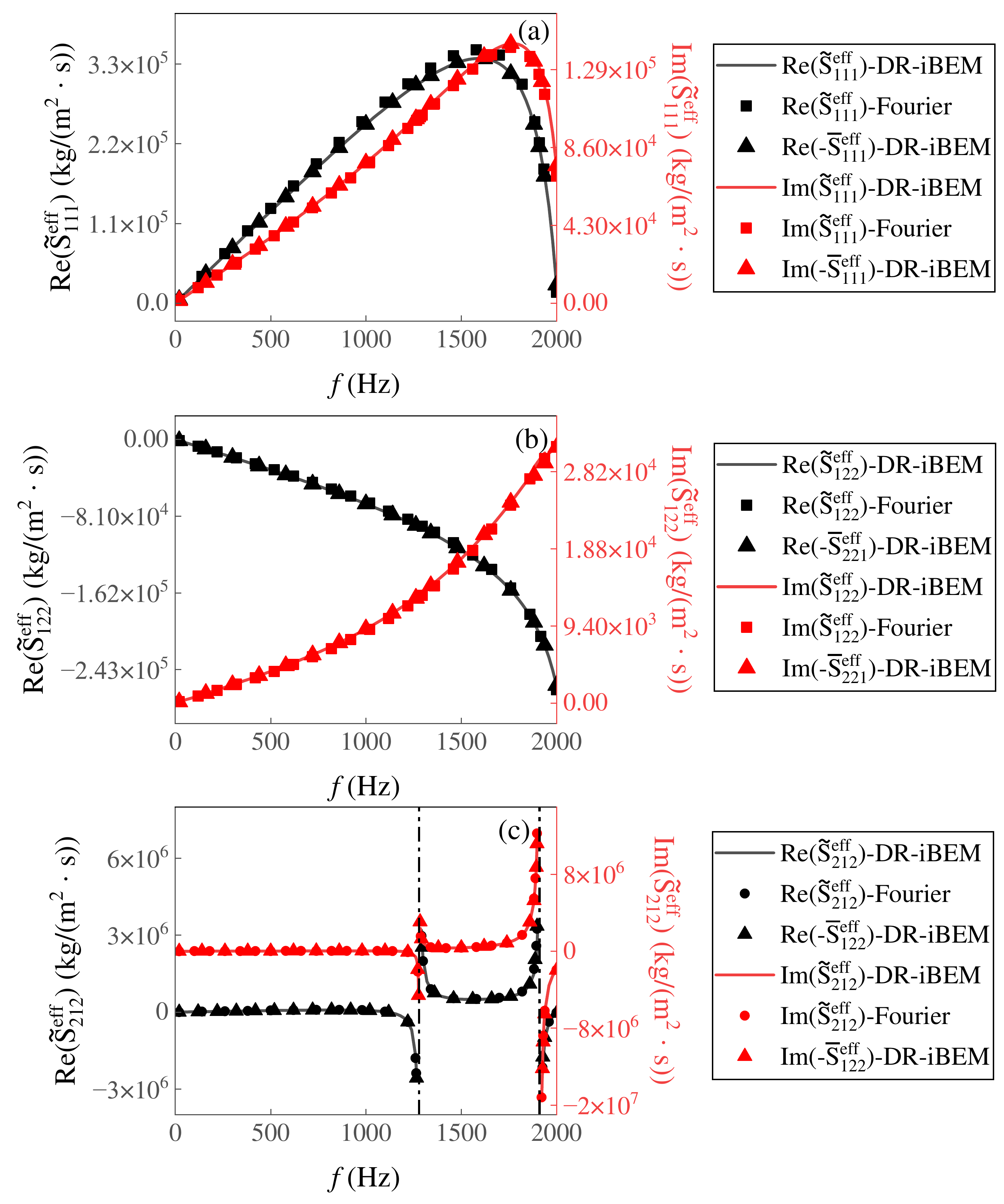}
    \caption{Comparison and variation of the effective cross-coupling components between the DR-iBEM and Fourier-series-based homogenization method, (a) $\tilde{S}^\text{eff}_{111}$, $-\overline{S}^\text{eff}_{111}$; (b) $\tilde{S}^\text{eff}_{122}$, $-\overline{S}^\text{eff}_{221}$; and (c) $\tilde{S}^\text{eff}_{212}$, $-\overline{S}^\text{eff}_{122}$. The frequency $f \in [0, 2000]$ Hz, and the Bloch wavenumber vector $\bm{\zeta} = (10, 0)$.}
    \label{fig:M3-032-R_C-100}
\end{figure}

Figs. \ref{fig:M3-032-R-100} and \ref{fig:M3-032-R_C-100} compare the effective mass density and Willis cross-coupling components obtained by the DR-iBEM and Fourier-series-based homogenization methods at $\bm{\zeta} = (10, 0)$. Good agreement can be observed across the entire presented frequency range $f \in [0, 2000]$ Hz. In particular, compared with the zero-wavenumber results ($\bm{\zeta} = (0, 0)$) in the Supplemental Materials (see Figs. \ref{fig:M3-032-R-00} and \ref{fig:M3-032-R_C-00}), the effective constitutive components are obviously dependent on the Bloch wavenumber vector, such as anisotropic inertia and nonzero real parts of the Willis cross-coupling components, which is consistent with the spatiotemporal nonlocal nature of Willis-type effective constitutive relations. 

\begin{figure}[!htbp]
    \centering
    \includegraphics[width=1\linewidth]{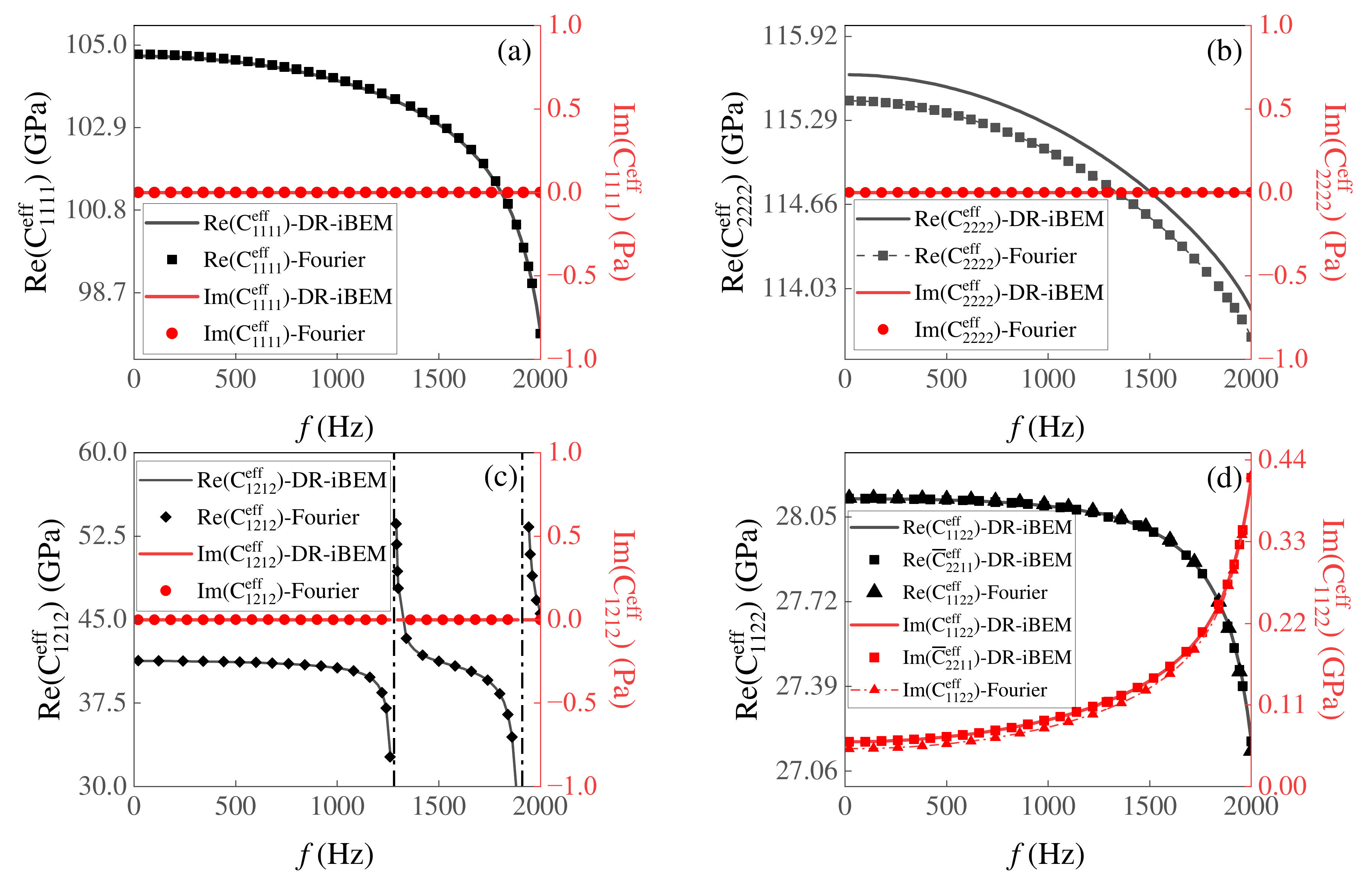}
    \caption{Comparison and variation of the effective stiffness components between the DR-iBEM and Fourier-series-based homogenization method, (a) $C_{1111}^\text{eff}$, (b) $C_{2222}^\text{eff}$, (c) $C_{1212}^\text{eff}$, and (d) $C^\text{eff}_{1122}$. The frequency $f \in [0, 2000]$ Hz, and the Bloch wavenumber vector $\bm{\zeta} = (10, 0)$.}
    \label{fig:M3-032-C-100}
\end{figure}

A particularly interesting phenomenon is the selective manifestation of constitutive singularities. Note that for $\bm{\zeta} = (0, 0)$, there exists no constitutive pole frequencies when $f \in [0, 2000]$ Hz, as shown in \smsecref{sec:case00}. While $\rho_{11}^\text{eff}$, $\tilde{S}^\text{eff}_{111}$, and $\tilde{S}_{122}^\text{eff}$ are comparatively smooth, $\rho_{22}^\text{eff}$ and $\tilde{S}_{212}^\text{eff}$ clearly exhibit pronounced variations within the same frequency neighborhoods. Similar variation behaviors can be found in the effective shear stiffness $C_{1212}^\text{eff}$ in Fig. \ref{fig:M3-032-C-100} (c), but effective normal stiffness components in Figs. \ref{fig:M3-032-C-100} (a,b,d) remain comparatively smooth. These observations imply that different constitutive component may have substantially different singular behaviors even related to the common constitutive pole frequency. 

\begin{figure}[!htbp]
    \centering
    \includegraphics[width=0.6\linewidth]{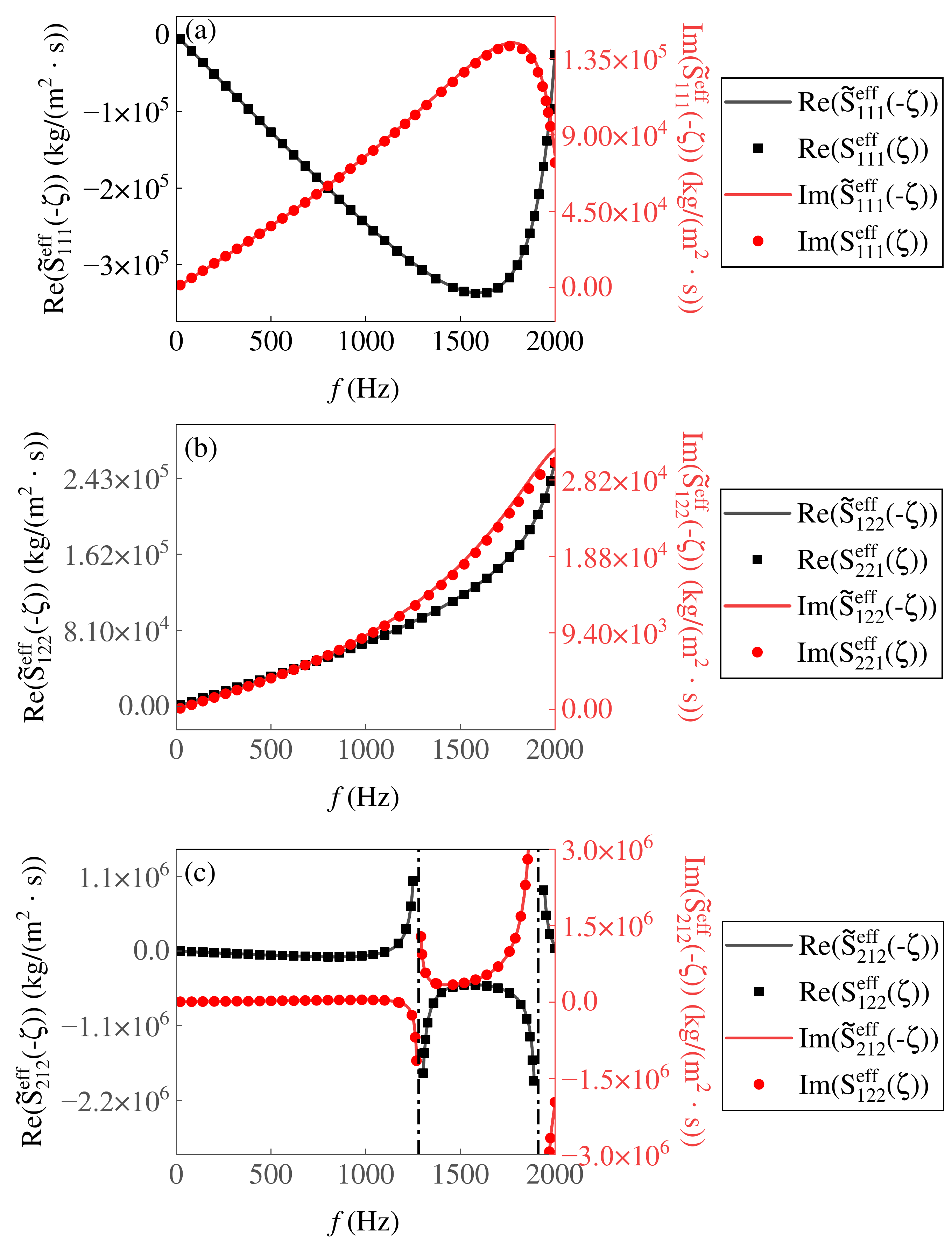}
    \caption{Comparison of the effective Willis cross-coupling components by the DR-iBEM at the wavenumbers $\bm{\zeta} = (10, 0)$ and $-\bm{\zeta} = (-10, 0)$. The theoretical reciprocity relations are examined, (a) $\tilde{S}^\text{eff}_{111}(-\bm{\zeta})$, $S^\text{eff}_{111}(\bm{\zeta})$; (b) $\tilde{S}^\text{eff}_{122}(-\bm{\zeta})$, $S^\text{eff}_{221}(\bm{\zeta})$; and (c) $\tilde{S}^\text{eff}_{212}(-\bm{\zeta})$, $S^\text{eff}_{122}(\bm{\zeta})$. The frequency $f \in [0, 2000]$ Hz.}
    \label{fig:REC-R_C-100}
\end{figure}

The numerical results are also consistent with the theoretical requirement of losslessness and reciprocity. Specifically, Figs. \ref{fig:REC-R_C-100} (a-c) further examine the theoretical reciprocity relations between the cross-coupling components at the opposite wavenumbers, namely $\bm{\zeta} = (10, 0)$ and $-\bm{\zeta} = (-10, 0)$. In particular, the effective stiffness and mass density tensors should exhibit Hermitian symmetry, and the two Willis cross-coupling tensors are related through negative transposition at the same wavenumber. In addition, the Willis cross-coupling tensors are related through transposition at opposite wavenumbers, which has been demonstrated by Srivastava and Nemat-Nasser \cite{Srivastava2011} using the Fourier formulation. As Figs. \ref{fig:REC-R_C-100} (a) and (b) show, close agreement is observed between the real and imaginary parts of the respective coupling components over the entire frequency range. Compared $\tilde{S}_{111}^\text{eff}(-\bm{\zeta})$ and $\tilde{S}_{122}^\text{eff}(-\bm{\zeta})$ to $\tilde{S}_{111}^\text{eff}(\bm{\zeta})$ and $\tilde{S}_{122}^\text{eff}(\bm{\zeta})$ in Figs. \ref{fig:M3-032-R_C-100} (a) and (b), the signs of the real parts reverse, while the signs of their imaginary parts remain the same. Similar phenomenon can be observed for $\tilde{S}_{212}^\text{eff}$ in Fig. \ref{fig:M3-032-R_C-100} (c), including the pronounced variations.

It should be emphasized that the absence of pronounced variations in individual constitutive components does not necessarily imply the absence of their associated poles, and the obvious selectivity cannot be fully understood using the frequency-sampling results alone. This motivates the theoretical part in Section \ref{sec:homo_singular} and subsequent mathematical investigations in Section \ref{sec:efc_resonant} on their residues.

\subsection{Constitutive pole structure and relation to resonant frequencies}
\label{sec:efc_resonant}
This subsection systematically investigates the structure of the effective constitutive tensors and their relation to resonant frequencies. First, it validates the resonant frequency predicted by the DR-iBEM by comparing it with the finite element analysis. The constitutive pole frequencies are determined through a generalized eigenvalue problem and compared with the resonant frequencies. Second, the relationship between the de-phased averaged displacement of Bloch eigenmodes and effective properties is investigated near the resonant frequencies. Third, the residues of the constitutive poles are determined to explain their different manifestations among effective constitutive components. Finally, the extracted effective properties are employed as the constitutive relations of an equivalent homogeneous medium, and this subsection verifies whether it can reproduce the dispersion relation of the heterogeneous composites.

\subsubsection{Comparison of resonant frequencies and constitutive pole frequencies}

This subsection compares the Bloch resonant frequencies and constitutive pole frequencies for three wavenumber vectors, $\bm{\zeta} = (10, 0)$, $(0, 10)$, and $(3, 3)$, including longitudinal, transverse, and oblique propagation directions. The resonant frequencies obtained by the DR-iBEM are compared with those predicted by the FEM, which uses $200 \times 200$ bilinear quadrilateral elements. The DR-iBEM settings remain the same as those in Section \ref{sec:geo_bound}. As discussed in Section \ref{sec:homo_singular}, the resonant frequencies and constitutive pole frequencies are linked to different coefficient matrices. Hence, these two sets of frequencies are independently determined by solving their respective generalized eigenvalue problems.

\begin{table}[htbp]
\centering
\caption{Comparison of the first two resonant frequencies and constitutive pole frequencies at three Bloch wavenumber vectors, $\bm{\zeta} = (10, 0)$, $(0, 10)$, and $(3, 3)$. The FEM solution serves as the reference for the error analysis of resonant frequencies.}
\label{tab:freq_cmp}
\begin{tabular}{cccccc}
\toprule
\multirow{2}{*}{Wavenumber $\bm{\zeta}$} 
& \multirow{2}{*}{Index} 
& \multicolumn{3}{c}{resonant frequency} 
& \multirow{2}{*}{\shortstack{Constitutive pole\\frequency (Hz)}} \\
\cmidrule(lr){3-5}
& & FEM (Hz) & DR-iBEM (Hz) & Error (\%) & \\
\midrule
\multirow{2}{*}{$(10,0)$}
& 1 & 1273.187 & 1273.959 & 0.061 & 1279.262 \\
& 2 & 1902.430 & 1902.507 & 0.004 & 1912.401 \\
\midrule
\multirow{2}{*}{$(0,10)$}
& 1 & 1177.671 & 1177.598 & 0.006 & 1177.642 \\
& 2 & 1897.939 & 1898.856 & 0.048 & 1898.345 \\
\midrule
\multirow{2}{*}{$(3,3)$}
& 1 & 1891.666 & 1892.274 & 0.032 & 2035.498 \\
& 2 & 2156.588 & 2155.544 & 0.048 & 2315.462 \\
\bottomrule
\end{tabular}
\end{table}

Table \ref{tab:freq_cmp} compares the first two Bloch resonant frequencies and constitutive pole frequencies for the three wavenumber vectors. Note that the complete comparison of the first five frequencies and the detailed error analysis are provided in \smsecref{sec:freq_cmp}, and the main observations are summarized as: (i) the DR-iBEM provides accurate predictions of the resonant frequencies for all three wavenumber vectors, with the maximum error of $0.123\%$; (ii) the constitutive pole frequencies do not necessarily coincide with the resonant frequencies. For instance, the difference between the first frequencies for $\bm{\zeta} = (3, 3)$ reaches $143.224$ Hz. However, for $\bm{\zeta} = (0, 10)$, the first resonant frequency and the first constitutive pole frequency are numerically too close, and the small difference may be interpreted in view of the numerical discretization errors. These observations motivate the subsequent investigation of the effective constitutive behavior near or at the resonant frequencies.

\subsubsection{Effective properties near and at the first resonant frequency}

To further clarify the distinction between Bloch resonant frequencies and constitutive pole frequencies, this subsection considers two particular cases: (i) $\bm{\zeta} = (0, 10)$, for which the difference between the two frequencies is very small; and (ii) $\bm{\zeta} = (3, 3)$, for which these two frequencies are obviously separated. The detailed numerical procedures and comparisons of all effective constitutive components are provided in \ref{sec:effec_resonance}. Here, the primary observations and relations between the Bloch eigenmodes and singular behaviors of the effective constitutive properties are summarized. 

For $\bm{\zeta} = (0, 10)$, the effective properties are evaluated at frequencies $1$ Hz below the respective first resonant frequencies predicted by DR-iBEM, FEM, and the Fourier-series-based homogenization method. As shown in Table \ref{tab:0_10}, the three methods agree well and capture the pronounced directional amplification of the effective constitutive components. Specifically, $\rho_{11}^\text{eff}$ reaches approximately $7 \times 10^4$ kg/m$^3$, and the other diagonal component $\rho_{22}^\text{eff}$ remains approximately $4 \times 10^3$ kg/m$^3$. A similar phenomenon can be observed in certain Willis cross-coupling components. In contrast, for $\bm{\zeta} = (3, 3)$, all effective constitutive components remain finite at the first resonant frequency $1892.274$ Hz, as demonstrated in Table \ref{tab:willis_3_3}. 

To further investigate the origin of the intensively amplified effective properties, the macroscopic de-phased averaged displacement with the first Bloch eigenmode is evaluated by the DR-iBEM and FEM. To understand the relations between the macroscopic displacement and the microscopic fluctuation displacement, the normalized ratio is defined: 

\begin{equation}
    \tau_{u_i} = \frac{|\langle u_i \rangle|}{{\sqrt{\dfrac{1}{A_{\mathcal{D}}} \int_{\mathcal{D}} \| \hat{\bm{u}}(\textbf{x}) \|^{2}_{2} \thinspace d\textbf{x} }}}
\end{equation}
where $\|\cdot\|_2$ denotes the Euclidean norm, and the denominator represents the root-mean-square magnitude of the microscopic displacement field. For $\bm{\zeta} = (0, 10)$, the normalized ratios are: (i) DR-iBEM: $\tau_{u_1}^\text{DR-iBEM} = 0.265\%$ and $\tau_{u_2}^\text{DR-iBEM} = 0.013\%$; and (ii) FEM: $\tau_{u_1}^\text{FEM} = 0.259\%$ and $\tau_{u_2}^\text{FEM} = 0.014\%$, respectively. In contrast, for $\bm{\zeta} = (3, 3)$, the normalized ratios are: (i) DR-iBEM: $\tau_{u_1}^\text{DR-iBEM} = 37.157\%$ and $\tau_{u_2}^\text{DR-iBEM} = 50.892\%$; and (ii) FEM: $\tau_{u_1}^\text{FEM} = 37.004\%$ and $\tau_{u_2}^\text{FEM} = 50.621\%$, respectively. The predictions by the two methods agree well with each other, which imply the different macroscopic contribution of two Bloch eigenmodes. Based on Eq. (\ref{eq:eigen_nonzero}), a nontrivial Bloch eigenmode with vanishing de-phased average displacement is sufficient to cause the singularity of the coefficient matrix $\bm{\mathcal{R}}$. Although the de-phased average displacements for $\bm{\zeta} = (0, 10)$ are small but nonzero, the condition number of $\bm{\mathcal{R}}$ at the first resonant frequency is approximately $550$ times ($1.08\times10^8$) that for $\bm{\zeta} = (3, 3)$ ($1.95\times10^5$). The substantially better conditioning is consistent with the stable evaluation of the effective properties. These results further support the distinction between the singularities of the constitutive mappings and the Bloch eigenmode of the actual composite.

\subsubsection{Residue analysis of the effective constitutive components}
It remains unclear whether the absence of pronounced variations in certain effective components implies the mathematical absence of poles or only reflects their weak singular contributions. To investigate this fundamental issue, the residue analysis derived in Section \ref{sec:homo_singular} (iii) is utilized to investigate each constitutive component. Specifically, four constitutive poles are considered: (i) two constitutive pole frequencies for $\bm{\zeta} = (10, 0)$ at $1279.262$ and $1912.401$ Hz; and (ii) two constitutive pole frequencies for $\bm{\zeta} = (0, 10)$ at $1177.642$ and $1898.345$ Hz.

As Table \ref{tab:0_10} shows, the effective mass density, Willis cross-coupling, and stiffness tensors have different dimensions (units). Hence, the residues of the effective constitutive components are normalized for comparison. Consider the dimensionless frequency, $\omega^\text{norm} = \omega / \omega^\text{ref}$, in which $\omega^\text{ref} = 1,000$ rad/s. The normalized residues are: (i) for mass density component, $\rho^\text{norm}_{ij} = \text{Res}_{\omega = \omega^\text{s}} \left[ \rho^\text{eff} \right] / ( \omega^\text{ref} \rho^C)$; (ii) for cross-coupling component, $S^\text{norm}_{ijk} = \text{Res}_{\omega = \omega^\text{s}} \left[ S^\text{eff}_{ijk} \right] / ( \omega^\text{ref} \sqrt{\rho^C \mu^C})$; and (iii) for stiffness component, $C^{\text{norm}}_{ijkl} = \text{Res}_{\omega = \omega^\text{s}} \left[ C^\text{eff}_{ijkl} \right] / ( \omega^\text{ref} \mu^C)$. The same normalization rule applies to the other cross-coupling tensor $\tilde{S}^\text{eff}_{ijk}$, and the superscript $(.)^\text{norm}$ refers to the normalized residue of the effective constitutive component. The magnitudes of the normalized residues are presented on a logarithmic scale to show the dominant, weak, and numerically negligible pole contributions. 

\begin{figure}
    \centering
    \includegraphics[width = 0.8\linewidth]{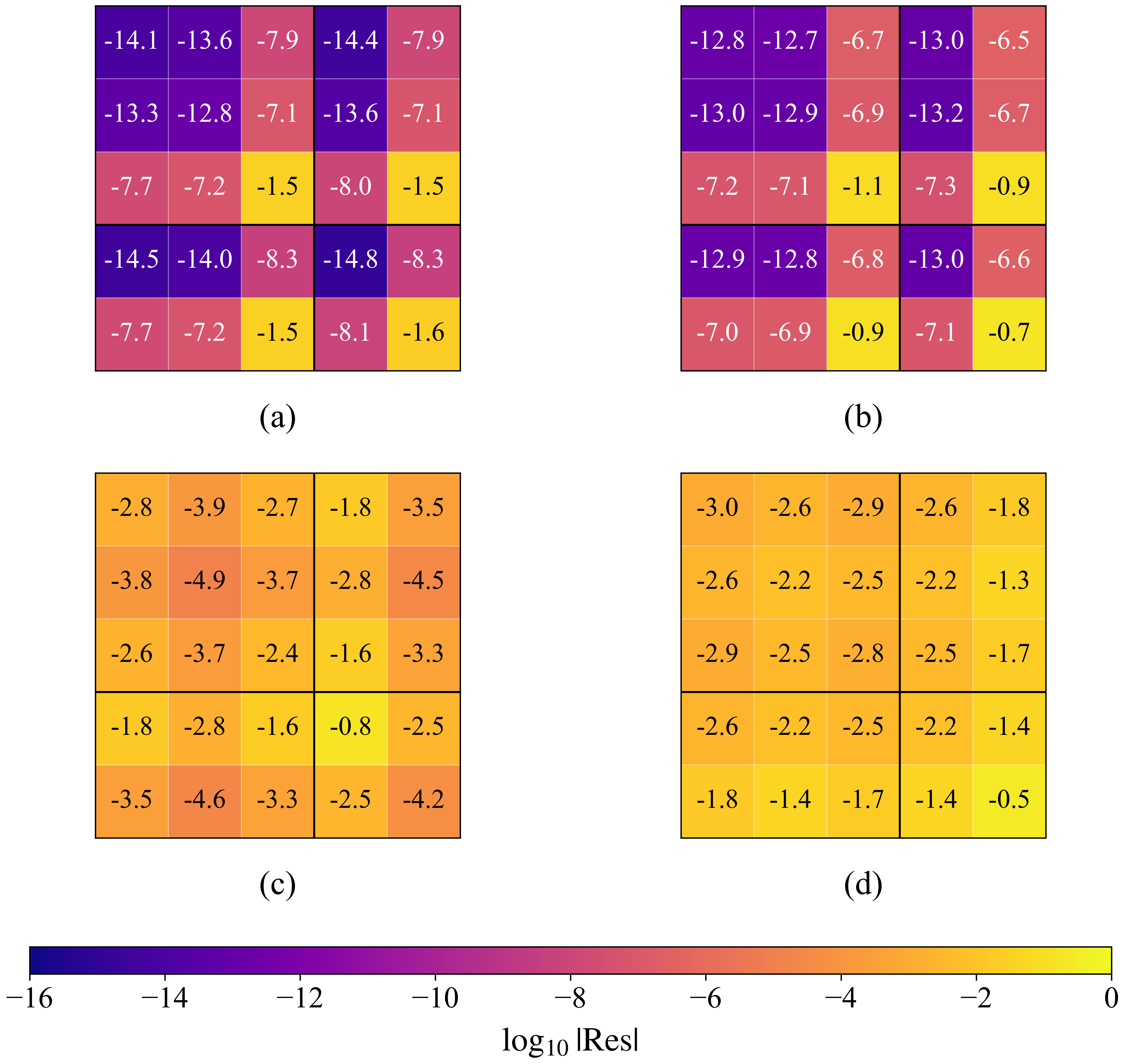}
    \caption{Logarithmic magnitudes of the normalized residues ($\log_{10} |\text{Res}|$) of the $5 \times 5$ effective constitutive components at the first (a) and second (b) pole frequencies for $\bm{\zeta} = (10, 0)$; and $5 \times 5$ effective constitutive components at the first (c) and second (d) pole frequencies for $\bm{\zeta} = (0, 10)$. The locations of the components follow from Table \ref{tab:0_10}.}
    \label{fig:residues_normal}
\end{figure}

Fig. \ref{fig:residues_normal} shows the logarithmic magnitude of the normalized residues ($\log_{10} |\text{Res}|$) of every effective constitutive component, which involves the first two pole frequencies for wavenumbers $\bm{\zeta} = (10, 0)$ and $\bm{\zeta}=(0, 10)$. For $\bm{\zeta} = (10, 0)$, a similar distribution of logarithmic magnitudes can be observed in both Figs. \ref{fig:residues_normal} (a) and (b). Specifically, the magnitudes at the first and second constitutive pole frequencies demonstrate that only four constitutive components have ``obvious'' magnitudes, including $C_{1212}^\text{eff}$, $S^\text{eff}_{122}$, $\tilde{S}^\text{eff}_{212}$, and $\rho_{22}^\text{eff}$. In particular, the residue magnitudes of the remaining components are at least five orders of magnitude smaller than those of these four components above. The concentration of the dominant residues in these four constitutive components is consistent with the rank-one structure in Eq. (\ref{eq:RG_residue}). Specifically, the singularities in mass density, cross-coupling, and stiffness components do not originate from independent singular modes at a simple pole. Instead, they represent different manifestations of the same singular mode through different macroscopic input channels; see the discussion after Eq. (\ref{eq:RG_residue}) on two vectors. Hence, the rank-one structure provides a unified interpretation of the selective manifestation of constitutive singularities. 

In the present numerical examples, the logarithmic normalized residue magnitudes below $-8$ may be considered numerically negligible, and other components with non-negligible but small residues indicate weak singular behavior. It should be emphasized that this numerical threshold is introduced only to distinguish the comparative significance of the pole contributions, which is not a strict mathematical criterion for removable singularities. The simple pole is removable only when the respective residue vanishes exactly. Based on the logarithmic magnitudes, the numerical results in Figs. \ref{fig:M3-032-R-100} - \ref{fig:M3-032-C-100} can be further interpreted: (i) $\rho_{11}^\text{eff}$ in Fig. \ref{fig:M3-032-R-100} (a), $\tilde{S}^\text{eff}_{111}, \tilde{S}^\text{eff}_{122}$ in Figs. \ref{fig:M3-032-R_C-100} (a, b), and $C^\text{eff}_{1111}, C^\text{eff}_{2222}, C^\text{eff}_{1122}$ in Figs. \ref{fig:M3-032-C-100} (a, b, d) do not exhibit observable singular behavior near both constitutive pole frequencies; (ii) $\rho_{22}^\text{eff}$ in Fig. \ref{fig:M3-032-R-100} (b), $\tilde{S}^\text{eff}_{212}, S^\text{eff}_{122}$ in Fig. \ref{fig:M3-032-R_C-100} (c), and $C^{\text{eff}}_{1212}$ are singular at both constitutive frequencies. The residue analysis quantitatively explains these seemingly distinct singular responses. Moreover, these observations show that a pole frequency in the matrix $\bm{\mathcal{R}}^{-1} \bm{\mathcal{I}}$ does not necessarily lead to observable singular responses in every effective constitutive component. The residue determines whether the simple pole is removable and quantifies the strength of its singular responses. At the same time, observable responses also depend on the distance to the pole and the regular contributions. 

In contrast to the composite selective case observed for $\bm{\zeta} = (10, 0)$, Figs. \ref{fig:residues_normal} (c) and (d) show that obvious residue magnitudes are found for the entire effective constitutive matrix for $\bm{\zeta} = (0, 10)$. In particular, the logarithmic normalized residue magnitudes range from $-4.9$ to $-0.5$ at the first and second constitutive pole frequencies. Hence, singular responses are expected for all effective constitutive components, which further explains the seemingly different singular behaviors. Specifically, Fig. \ref{fig:M3-032-R-010} (a) of the Supplemental Materials shows that the singular variations of $\rho_{11}^\text{eff}$ are different at the two constitutive pole frequencies. Because the logarithmic magnitudes are $-0.8$ and $-2.2$ at the first and second pole frequencies, respectively, the larger residue generally leads to more drastic variations in the components. Subsequently, $\rho_{22}^\text{eff}$ in Fig. \ref{fig:M3-032-R-010} (b) of the Supplemental Materials has two mathematical poles, although only the second one has been detected by the present frequency-sampling results. These consistent results show that the absence of singular variations near the pole frequency does not imply the absence of actual singularities. A similar pattern can be observed in other components, such as $C^\text{eff}_{2222}$ in Fig. \ref{fig:M3-032-C-010} (b) of the Supplemental Materials. Hence, the constitutive singularities depend strongly on both the wavenumber and the specific component. The results further support the previous statement that identifying the pole frequencies is not enough to fully characterize the singular behaviors of effective tensors, which requires a component-wise examination of the associated residues. 

\begin{figure}
    \centering
    \includegraphics[width = 0.8\linewidth]{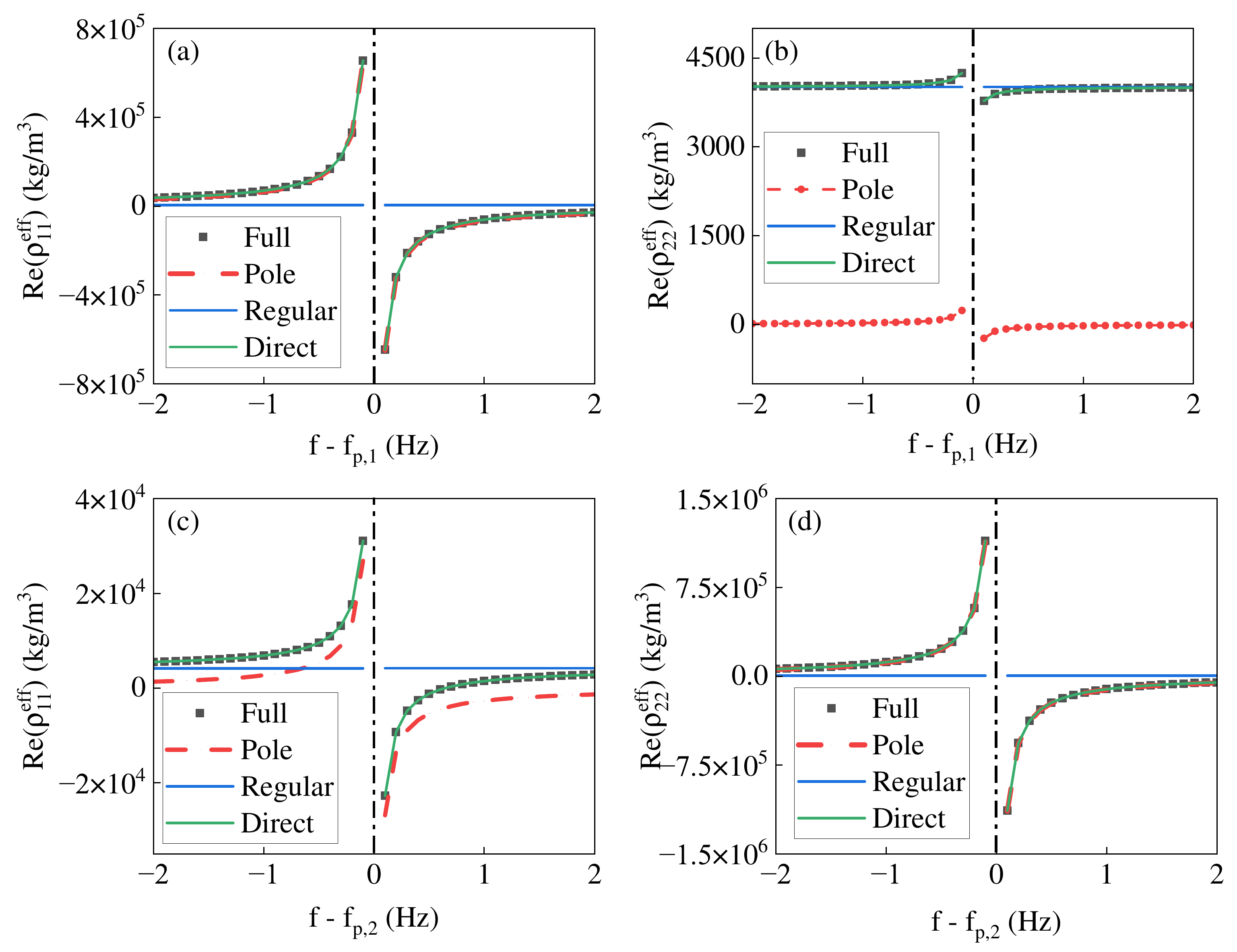}
    \caption{Decomposition of the effective mass density components $\text{Re}(\rho_{11}^\text{eff})$ and $\text{Re}(\rho_{22}^\text{eff})$ into the regular and pole contributions in the vicinity of the first (a, b) and second (c, d) constitutive pole frequencies for $\bm{\zeta} = (0, 10)$. The frequency range $f - f_{p,i} \in [-2, 2]$ with a sampling interval of $0.1$ Hz (i = 1, 2), where $f_{p,1} = 1177.642$ and $f_{p, 2} = 1898.345$ Hz. The labels ``Full'', ``Pole'', ``Regular'', and ``Direct'' denote the full response reconstructed from the pole and regular contributions, the contribution related to the corresponding pole, the remaining regular contribution, and the effective properties independently evaluated using the original DR-iBEM homogenization formulation, respectively. }
    \label{fig:(0,10)_residue_mass}
\end{figure}

Fig. \ref{fig:(0,10)_residue_mass} illustrates the decomposition of the effective mass density components into their regular and pole contributions in the vicinity of the first and second constitutive pole frequencies for $\bm{\zeta} = (0, 10)$. For instance, the frequency range is $f - f_{p, i} \in [-2, 2]$ (i = 1, 2) with a sampling frequency interval of $0.1$ Hz. Based on Table \ref{tab:freq_cmp}, the first and second constitutive pole frequencies are $1177.642$ and $1898.345$ Hz, respectively. The labels ``Full'', ``Pole'', ``Regular'', and ``Direct'' denote the full response reconstructed from the pole and regular contributions, the contribution related to the corresponding pole, the remaining regular contribution, and the effective properties independently evaluated using the original DR-iBEM homogenization formulation, respectively. In the vicinity of the first constitutive pole frequency, the component $\rho_{11}^\text{eff}$ in Fig. \ref{fig:(0,10)_residue_mass} (a) is predominantly governed by the pole contributions; while the other component $\rho_{22}^\text{eff}$ in Fig. \ref{fig:(0,10)_residue_mass} (b) is dominated by its regular part, although the pole contributions exist. These observations agree well with the heatmaps in Fig. \ref{fig:residues_normal} (c), as their respective logarithmic residue magnitudes are $-0.8$ and $-4.2$, which exhibit three orders of magnitude difference. In contrast, as shown in Figs. \ref{fig:(0,10)_residue_mass} (c,d), the pole contributions are dominant in the vicinity of the second constitutive pole frequency, which are consistent with the relative logarithmic residue magnitudes in Fig. \ref{fig:residues_normal} (d).  

\begin{figure}
    \centering
    \includegraphics[width = 0.8\linewidth]{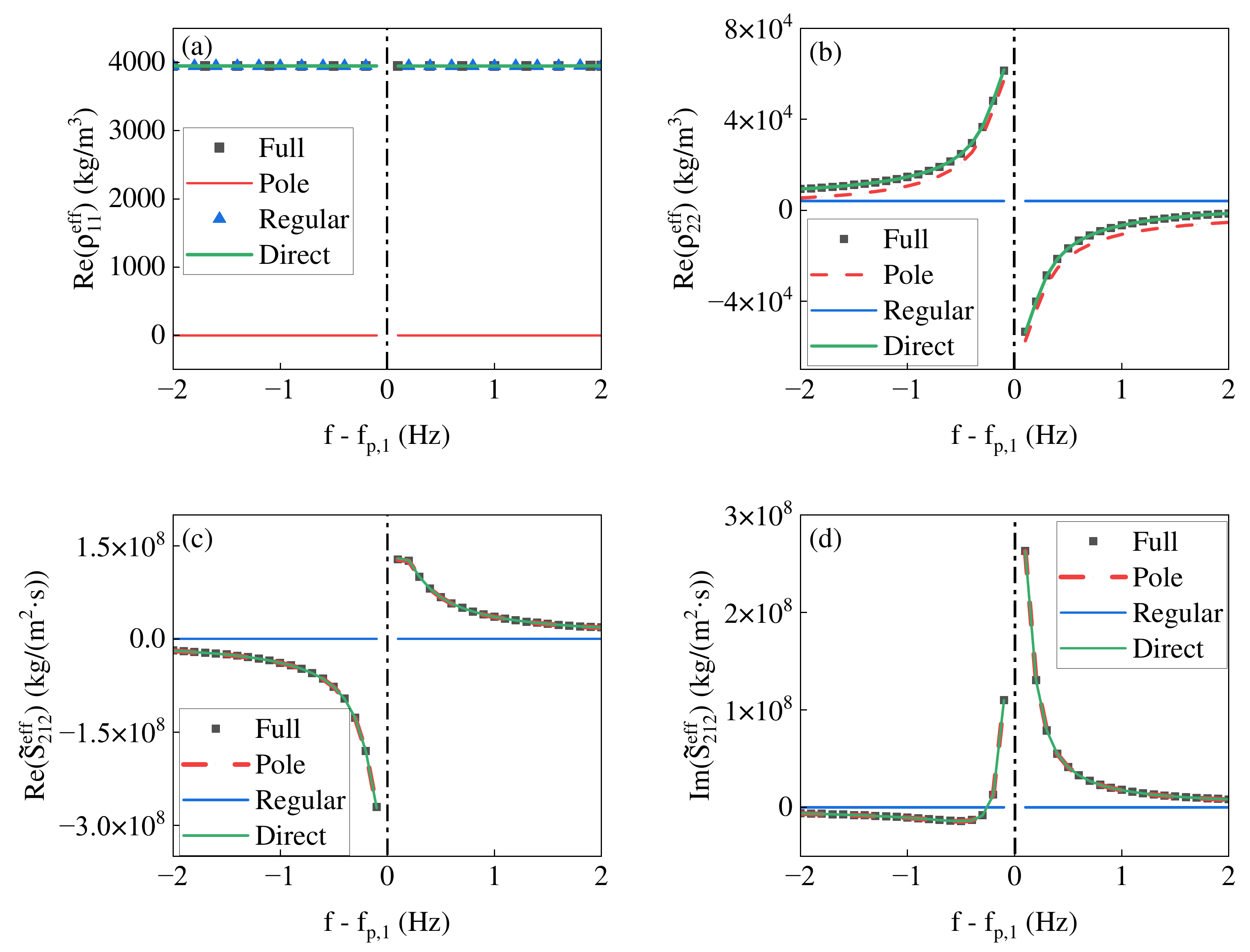}
    \caption{Decomposition of the effective constitutive components (a) $\text{Re}(\rho_{11}^\text{eff})$, (b) $\text{Re}(\rho_{22}^\text{eff})$, (c) $\text{Re}(\tilde{S}_{212}^\text{eff})$, and (d) $\text{Im}(\tilde{S}_{212}^\text{eff})$, into the regular and pole contributions in the vicinity of the first constitutive pole frequency $f_{p,1} = 1279.262$ Hz for $\bm{\zeta} = (10, 0)$. The frequency range $f - f_{p,1} \in [-2, 2]$ with a sampling interval of $0.1$ Hz. The labels ``Full'', ``Pole'', ``Regular'', and ``Direct'' denote the full response reconstructed from the pole and regular contributions, the contribution related to the corresponding pole, the remaining regular contribution, and the effective properties independently evaluated using the original DR-iBEM homogenization formulation, respectively. }
    \label{fig:(10,0)_residue}
\end{figure}

For $\bm{\zeta} = (10, 0)$, Fig. \ref{fig:(10,0)_residue} further illustrates the selective manifestation of constitutive singularities. While the pole contributions in $\rho_{11}^\text{eff}$ are numerically negligible, the pronounced variations in $\rho_{22}^\text{eff}$ and both real and imaginary parts in $\tilde{S}^\text{eff}_{212}$ are governed by their respective pole contributions. In particular, removing these pole contributions leaves the finite, smooth, and slowly varying regular contributions, which further supports the proposed residue formulations. In both figures, good agreement can be observed between ``Full'' and ``Direct'' curves, which are evaluated by the augmented matrix formulation in Section \ref{sec:homo_singular} (iii) and the original DR-iBEM formulation in Section \ref{sec:homo_reduce}. Finally, the decomposition into regular and pole contributions quantitatively explains the seemingly distinct singular behaviors of each effective constitutive component.

\subsubsection{Recovery of the resonant frequency from the effective constitutive relations}

This subsection validates whether the extracted effective properties can reproduce the Bloch eigenstate of the original heterogeneous composite. Following the pioneering Willis-type dynamic homogenization framework \cite{Norris2012}, the macroscopic dispersion relation can be recovered by using the effective constitutive relations with the governing equation on average. Specifically, it can be written as, 

\begin{equation}
    \mathcal{L}^\text{eff}_{ik} (\bm{\zeta}, \omega) \langle u_k \rangle = 0, \quad \mathcal{L}^\text{eff}_{ik} = C^\text{eff}_{ijkl} \zeta_j \zeta_l + \omega \zeta_j (\tilde{S}^\text{eff}_{ijk} - S^\text{eff}_{ijk}) - \omega^2 \rho^\text{eff}_{ik} 
    \label{eq:ope_eff}
\end{equation}

In the following, we consider the first Bloch eigenmode at $\bm{\zeta} = (3, 3)$, for which the effective properties remain bounded. Using the effective properties in Table \ref{tab:willis_3_3}, the ratios between the minimum and maximum singular values of $\bm{\mathcal{L}}^\text{eff}$ are $1.400 \times 10^{-3}$, $2.497 \times 10^{-3}$, and $2.126 \times 10^{-4}$ for DR-iBEM, Fourier, and FEM, respectively. These results demonstrate the consistency between the effective Willis constitutive relations and the Bloch eigenvalue problem of the heterogeneous composite. 

However, it should be emphasized that the recovery of the resonant frequency through Eq. (\ref{eq:ope_eff}) is dependent jointly on the nonzero de-phased average displacement and a well-defined effective constitutive operator. For some Bloch eigenmodes with vanishing de-phased average displacement, their de-phased fluctuating displacement can remain nonzero. As illustrated in Section \ref{sec:homo_singular} (ii), such an eigenmode can necessarily lead to the singularity of the coefficient matrix for the eigen-field response vector. In addition, when the de-phased average displacement is zero, Eq. (\ref{eq:ope_eff}) is trivially satisfied, and it imposes no constraints on $\bm{\mathcal{L}}^\text{eff}$. Therefore, a Bloch eigenmode with vanishing de-phased average displacement cannot be identified through the condition $\det(\mathcal{L}^\text{eff}_{ik}) = 0$. 

These observations are consistent with the discussions of exceptional points and the visibility of Bloch eigenmodes in previous homogenization studies \cite{Norris2012, Meng2018}. The present work distinguishes the Bloch eigenvalue problem from the eigenvalue problem governing the constitutive singularities. Moreover, the residue-based decomposition in Section \ref{sec:homo_singular} provides a component-wise characterization of the constitutive singularities, which reveals how the same singular mode can manifest differently in the effective stiffness, mass density, as well as Willis cross-coupling tensors.

\section{Conclusions}
\label{sec:conclusion}

This paper develops an elastodynamic homogenization framework for particulate composites, which constructs the complete and unique Willis effective constitutive operator without introducing auxiliary residual fields. The homogenization framework is powered by the developed computational method, the dual-reciprocity inclusion-based boundary element method (DR-iBEM), which integrates Eshelby's equivalent inclusion method with the dual-reciprocity boundary element method. The primary conclusions are summarized as follows.

\begin{enumerate}
    \item The DR-iBEM is developed to solve elastodynamic boundary value problems for particulate composites, which is based on the full-space elastostatic Green's function. The material mismatches in mass density and stiffness are handled by eigen-body-force and eigenstrain, respectively, and their disturbances are evaluated by closed-form classic Eshelby's tensors. The explicit separation of the excitation frequency $\omega^2$ allows for reusing global coefficient matrices across different frequencies. Moreover, the eigenvalue problem is formulated as a linear generalized eigenvalue problem, which avoids frequency sweeping and nonlinear eigenvalue analysis commonly associated with elastodynamic Green's functions.  
    %
    \item The homogenization scheme seeks linear mappings from generalized macroscopic elastodynamic displacement and strain components to two eigen-fields, which utilize eigen-field responses as the bridge to obtain a unique effective constitutive operator. Unlike conventional residual-source-driven approaches, the present homogenization scheme does not require introducing auxiliary residual fields or solving their corresponding boundary value problem, which substantially saves computational effort. 
    %
    \item The theoretical equivalence between the proposed homogenization scheme and the conventional residual-source-driven approaches is clarified and proved using a particular construction and the Fourier-series-based homogenization method. The first derivation constructs a particular solution of the homogeneous comparison medium to account for the residual fields, thereby recovering the identical eigen-field response system of the present formulation. The second derivation demonstrates that the introduction of spatially de-phased uniform residual fields can only affect the Fourier zero mode. Both derivations show the identical linear mappings from the corresponding macroscopic inputs to two eigen-fields, which provides independent mathematical justification to extract unique effective properties without introducing residual fields. 
    %
    \item The spectral analysis distinguishes Bloch eigenfrequencies and constitutive pole frequencies, which do not necessarily coincide. Although singularities in the eigen-response operator matrices can lead to divergent effective constitutive tensors, this system's singularity does not necessarily cause singularities in all effective constitutive components. The residue analysis provides a component-wise characterization of constitutive singularities. At a simple constitutive pole, the rank-one structure of the residue matrix reveals that selective manifestations of constitutive singularities can originate from the same singular mode. The respective residue matrix quantifies their pole contributions. 
    %
    \item The proposed homogenization framework is validated against the analytical benchmark for a one-dimensional bimaterial laminate and cross-validated by the Fourier-series-based homogenization method for two-dimensional particulate composites. We further compare the eigenvalue analysis and near-resonant effective properties with finite element analysis. The close agreement and consistency with theoretical losslessness and reciprocity constraints demonstrate the applicability of the present framework to extract Willis-type effective properties of particulate composites.
\end{enumerate}

Beyond the computational advantages of the proposed numerical method, this paper establishes an alternative homogenization framework for directly constructing the complete, nonlocal, and unique Willis effective constitutive operator. Future work will extend the present DR-iBEM framework to multi-physical coupled-field problems in particulate composites, with particular emphasis on piezoelectricity, as well as the thermal bianisotropy and thermomomentum coupling in thermoelasticity. This extension will enable systematic investigation of microstructural effects, such as the spatial alignment and geometry of inhomogeneities, on frequency-dependent effective coupling properties.

\section*{CRediT Author Statement}
\textbf{Ning Ding}: Methodology, Data curation, Validation, Visualization, Writing -- original draft;
\textbf{Gal Shmuel}: Methodology (suggesting a more explicit treatment of the residual-source terms in the equivalence proof), Validation, Writing -- review \& editing;
\textbf{Huiming Yin}: Writing -- review \& editing;
\textbf{Chunlin Wu}: Conceptualization, Methodology, Data curation, Validation, Visualization, Supervision, Writing -- original draft, Writing -- review \& editing.

\section*{Acknowledgment}
CW's work is supported by National Natural Science Foundation of China Grant No. 12302086.
GS's work is supported by the European Union (ERC, EXCEPTIONAL, Project No.~101045494) funded by the European Union. The views and opinions expressed are those of the author(s) only and do not necessarily reflect those of the European Union or the European Research Council Executive Agency. Neither the European Union nor the granting authority can be held responsible for them. GS's Research was also sponsored by the Army Research Office and was accomplished under Grant Number W911NF-26-1-A161. The views and conclusions contained in this document are those of the authors and should not be interpreted as representing the official policies, either expressed or implied, of the Army Research Office or the U.S. Government. The U.S. Government is authorized to reproduce and distribute reprints for Government purposes notwithstanding any copyright notation herein. GS' work is also funded by the Israeli Ministry of Innovation, Science \& Technology. 
HY's work was sponsored by the US Department of Agriculture NIFA \#2021-67021-34201 and the National Science Foundation (NSF) (IIP \#1738802 and IIP \#1941244). These supports are gratefully acknowledged.

\appendix 

\section{Discretization and implementation of the DR-iBEM algorithm} \label{sec:ibem_discretization}

The previous subsection derives the continuous form of integral equations in Eq. (\ref{eq:disp_final}), including influences from boundary responses, interior displacement, and two eigen-fields. To solve this composite linear equation system numerically, this subsection illustrates the discretization and subsequent implementation of the DR-iBEM. The DR-iBEM requires the boundary mesh of the specimen, including $NN$ boundary nodes and $NE$ boundary elements. In addition to the boundary mesh, $NS$ interior interpolation points are selected to improve the global interpolation accuracy of the displacement field. Introducing interior interpolation points is routine in DRBEM \cite{Samaan2007}, and the numbers $NN, NE, NS$ will be specified in the subsequent case study.

Thanks to the boundary mesh, Eq. (\ref{eq:disp_final}) can be expressed in the discretized form, which requires evaluating four boundary integrals of Green's functions (kernels) over each boundary element, 

\begin{equation}
\begin{aligned}
    H_{ij}^e & = \int_{\Omega^e} T_{ij}(\textbf{x}, \textbf{x}') N^e(\textbf{x}') \thinspace d\textbf{x}', & \quad S_{ij}^e & = \int_{\Omega^e} G_{ij}(\textbf{x}, \textbf{x}') N^e(\textbf{x}') \thinspace d\textbf{x}' \\
    \Xi_{ij}^e & = \int_{\Omega^e} T_{ik}(\textbf{x}, \textbf{x}') \Gamma_{kj}(\textbf{x}', \textbf{x}^m) N^e(\textbf{x}') \thinspace d\textbf{x}', & \quad \Pi^e_{ij} &= \int_{\Omega^e} G_{ip}(\textbf{x}, \textbf{x}') C^C_{pksl} n_{k}(\textbf{x}') \Gamma_{sj,l'}(\textbf{x}', \textbf{x}^m) N^e(\textbf{x}') \thinspace d\textbf{x}'
\end{aligned}
\label{eq:bound_kernels}
\end{equation}
where $N^e(\textbf{x})$ is the shape function of the $\text{e}^\text{th}$ boundary element. The boundary integrals $H_{ij}^e$ and $S_{ij}^e$ are the same as in elastostatic problems and introduce boundary effects into the system, such as boundary displacement and traction. The other two boundary integrals, $\Xi_{ij}^e$ and $\Pi_{ij}^e$, involve the global radial function $\Gamma$ and its normal partial derivatives and capture the inertial effects. Even though $H_{ij}^e, S_{ij}^e, \Xi_{ij}^e, \Pi_{ij}^e$ are dissimilar integrals in the continuous form, the discretized form of $\Xi_{ij}^e$ and $\Pi_{ij}^e$ can be expressed in terms of $H_{ij}^e$ and $S_{ij}^e$, multiplied by corresponding interpolation functions, which avoids evaluating the same boundary integrals twice. 

With the discretized form of integral equations, the DR-iBEM assembles a global system of linear equations by collocating the displacement equations at both boundary and interior interpolation nodes. For two-dimensional problems, each collocation point provides two linearly independent displacement equations, yielding $2 \times (NN + NS)$ equations in total. Under the piecewise uniform assumption of eigen-fields, the equivalent conditions in Eq. (\ref{eq:consist_cond}) introduce three equations for eigenstrain and two for the eigen-body-force in each subdomain. Thus, the complete global system has $2 \times (NN + NS) + 5 \times N_I$ equations and unknowns. The resulting system can be formally expressed as Eq. (\ref{eq:form_global}), with all coefficient matrices specified in Eq. (\ref{eq:coef_matrix}).

\begin{equation}
    \textbf{H} \textbf{U} + \textbf{S} \textbf{W} + \omega^2 \textbf{M} \textbf{X} = \textbf{0}
    \label{eq:form_global}
\end{equation}
where matrix components are listed as, 

\begin{equation}
    \begin{aligned}
    \textbf{H} & = \textbf{H}^S + \omega^2 \textbf{H}^F, \quad  \textbf{S} = \begin{bmatrix} \bm{S}^{d} & \cdots & \Delta \bm{\rho}^{I} \bm{S}^{\rho} & \Delta \bm{C}^{I} \bm{S}^{C} & \cdots \end{bmatrix}^T
    \\ \textbf{H}^F &= \begin{bmatrix} \textbf{0} & \cdots & \bm{L}^{d,I} & \textbf{0} & \cdots & \\ \textbf{0} & \cdots & \Delta \bm{\rho}^{I} \bm{L}^{\rho, I} & \textbf{0} & \cdots \\ \textbf{0} & \cdots & \Delta \bm{C}^{I} \bm{L}^{C, I} & \textbf{0} & \cdots \end{bmatrix} , \quad \textbf{H}^S = \begin{bmatrix} \bm{c}^{d} + \bm{H}^{d} & \cdots & \textbf{0} & -\bm{J}^{d, I} & \cdots & \\ \Delta \bm{\rho}^{I} \bm{H}^{\rho} & \cdots & \textbf{0} & -\Delta \bm{\rho}^{I} \bm{J}^{\rho, I} & \cdots \\ \Delta \bm{C}^{I} \bm{H}^{C} & \cdots & \textbf{0} & -\Delta \bm{C}^I \bm{J}^{C, I} & \cdots \end{bmatrix} \\
    \textbf{E} & = \begin{bmatrix} \bm{\Xi}^d & \cdots & \Delta \bm{\rho}^{I} \bm{\Xi}^{\rho, I} & \Delta \bm{C}^{I} \bm{\Xi}^{C, I} & \cdots \end{bmatrix}^T, \quad 
    \textbf{P} = \begin{bmatrix} \bm{\Pi}^d & \cdots & \Delta \bm{\rho}^{I} \bm{\Pi}^{\rho, I} & \Delta \bm{C}^{I} \bm{\Pi}^{C, I} & \cdots \end{bmatrix}^T
     \\
    \textbf{M} & = \rho^C (\bm{\Gamma} + \textbf{E} - \textbf{P}) [\bm{\beta}]^{-1}, \quad \textbf{W} = [\bm{t}], \quad \textbf{X} = [\bm{u}], \quad \textbf{U} = \begin{bmatrix} \bm{u} & \cdots & \bm{f}^{I*} & \bm{\varepsilon}^{I*} & \cdots \end{bmatrix}^T
    \end{aligned}
    \label{eq:coef_matrix}
\end{equation}
where the superscript $d$ refers to coefficients associated with displacement equations constructed at boundary nodes or interior interpolation points, while the superscripts $\rho$ and $C$ represent coefficients related to equivalent force and stress conditions, respectively. The free term coefficient $c^d_{ij}$ takes the values $\delta_{ij}$ and $0.5 \delta_{ij}$ for interior and smooth boundary collocation points, respectively. The material mismatches between the $\text{I}^\text{th}$ subdomain and the comparison medium in mass density and stiffness are denoted by $\Delta \bm{\rho}^I = \bm{\rho}^C - \bm{\rho}^{I}$ and $\Delta \bm{C}^{I} = \bm{C}^C - \bm{C}^I$, respectively.

Since the displacement component vector $\textbf{X}$ also appears in the solution vector $\textbf{U}$, the dual-reciprocity (inertial) contribution can be incorporated into the global coefficient matrix through a proper displacement-selection operation, i.e., $\textbf{X} = \textbf{P}_{U} \textbf{U}$. Moreover, the coefficient matrix $\textbf{H}$ can be decomposed into two parts: $\textbf{H}^S$ and $\textbf{H}^F$, the steady-state and frequency-related parts, respectively. Based on Eq. (\ref{eq:coef_matrix}), the global system of linear equations can be reorganized to separate the frequency-related part, 

\begin{equation}
    \left(\textbf{H}^S + \omega^2 \left[ \textbf{H}^F + \textbf{M} \textbf{P}_{U} \right] \right) \textbf{U} + \textbf{S} \textbf{W} = \textbf{0}
    \label{eq:form_global_freq}
\end{equation}
where all coefficient matrices, $\textbf{H}^S, \textbf{H}^F, \textbf{S}, \textbf{M}$, and the displacement-selection matrix $\textbf{P}_U$ can be reused at different excitation frequencies, which substantially saves computational resources for frequency sweeping. The next step is to determine the unknown boundary responses, nodal displacements at interior interpolation points, and two eigen-fields in each subdomain. Once these quantities are determined, the displacement at an arbitrary interior point can be obtained using Eq. (\ref{eq:disp_final}), where the post-process matrices are evaluated at the field point by isolating the displacement from the integral equation.  

\begin{equation}
\begin{aligned}
    \bm{u}(\textbf{x}) & = \left(\textbf{H}^{S}(\textbf{x}) + \omega^2 \left[ \textbf{H}^{F}(\textbf{x}) + \textbf{M}(\textbf{x}) \textbf{P}_{U} \right] \right) \textbf{U} + \textbf{S}(\textbf{x}) \textbf{W} \\
    \bm{\varepsilon}(\textbf{x}) & = \left(\textbf{H}^{S, \varepsilon}(\textbf{x}) + \omega^2 \left[ \textbf{H}^{F, \varepsilon}(\textbf{x}) + \textbf{M}^{\varepsilon}(\textbf{x}) \textbf{P}_{U} \right] \right) \textbf{U} + \textbf{S}^{\varepsilon}(\textbf{x}) \textbf{W}
\end{aligned}
    \label{eq:disp_strain_post}
\end{equation}
where the free-term coefficient $c^{d}_{ij} = \delta_{ij}$ in Eq. (\ref{eq:coef_matrix}) is applied for an interior field point; and the superscript $\varepsilon$ denotes the operation of a symmetric gradient on the spatial dependence of each displacement coefficient matrix. An important feature is that the coefficient matrices, $\textbf{H}^S(\textbf{x})$, $\textbf{H}^F(\textbf{x})$, $ \textbf{S}(\textbf{x})$, $\textbf{M}(\textbf{x})$, are dependent on the position of the prescribed observation point. Meanwhile, the boundary responses and eigen-fields (solution vector) remain unchanged. Like the global coefficient matrices used to solve microscopic unknowns, the above coefficient matrices are also independent of the excitation frequency. Therefore, the post-process coefficient matrices can be reused across different excitation frequencies. 

For subsequent Willis homogenization, the de-phased spatial averaging can be applied directly to the coefficient matrices and evaluated only once during the simulation. Hence, the macroscopic fields are determined by linear mappings of the solved microscopic unknowns (the solution vector). The local stress and momentum fields can be constructed from the strain and velocity fields using the local constitutive relation, which will be applied for verification against the finite element analysis in \smsecref{sec:verify_FEM}.

\section{Detailed formulation of the generalized eigenvalue problem}
\label{sec:eigenvalue}

This appendix first distinguishes between prescribed and retained unknown variables, denoted by superscripts $k$ and $n$, respectively. For conventional boundary conditions, $\bm{u}^{BC, k}$ and $\bm{t}^{BC, k}$ refer to prescribed (boundary) displacements and traction, respectively. $\bm{u}^{BC, n}$ and $\bm{t}^{BC, n}$ denote the unknown quantities, with $\bm{u}^{BC, n}$ also containing unknown interior displacements. 

\subsection*{(i) Reorganization of coefficient matrices for homogeneous boundary condition}
Separating the prescribed and unknown quantities in Eq. (\ref{eq:form_global}) provides, 

\begin{small}
\begin{equation}
    \begin{bmatrix} \bm{H}^{d,k} & \bm{H}^{d,n} & \omega^2 \bm{L}^{d} & -\bm{J}^{d} \\ \bm{H}^{\rho, k} & \bm{H}^{\rho,n} & \omega^2 \bm{L}^{\rho} + \textbf{I}^{f} & - \bm{J}^{\rho} \\ \bm{H}^{C, k} & \bm{H}^{C, n} & \omega^2 \bm{L}^{C} & - \bm{J}^{C} + \bm{C}^C \textbf{I}^{\varepsilon} \end{bmatrix} %
    \begin{bmatrix} \bm{u}^{BC, k} \\ \bm{u}^{BC, n} \\ \bm{f}^* \\ \bm{\varepsilon}^* \end{bmatrix} %
    - \begin{bmatrix} \bm{S}^{d, k} & \bm{S}^{d, n} \\ \bm{S}^{\rho, k} & \bm{S}^{\rho, n} \\ \bm{S}^{C, k} & \bm{S}^{C, n} \end{bmatrix} %
    \begin{bmatrix} \bm{t}^{BC, k} \\ \bm{t}^{BC, n} \end{bmatrix} %
    = -\omega^2 \begin{bmatrix} \bm{M}^{d, k} & \bm{M}^{d, n} \\ \bm{M}^{\rho, k} & \bm{M}^{\rho, n} \\ \bm{M}^{C, k} & \bm{M}^{C, n} \end{bmatrix} \begin{bmatrix} \bm{u}^{BC, k} \\ \bm{u}^{BC, n} \end{bmatrix}
    \label{eq:rea_homo}
\end{equation}
\end{small}
where superscripts $k$ and $n$ denote coefficients associated with the prescribed and unknown quantities, respectively; specifically, $\bm{H}^{d,k}$ and $\bm{H}^{d,n}$ collect the boundary influence coefficients related to the displacement integral equations;  $\bm{S}^{d,k}$ and $\bm{S}^{d,n}$ represent the traction influence coefficients; row superscripts $\rho$ and $C$ refer to operators associated with the equivalent conditions for the eigen-body-force and eigenstrain, respectively, which incorporate the material mismatches $\Delta \bm{\rho}$ and $\Delta \bm{C}$; the matrices $\bm{L}^d$ and $\bm{J}^d$ represent the contributions of the eigen-body-force and eigenstrain to the displacement, respectively. Note that the other matrices $\bm{L}^{\rho}, \bm{L}^{C}$ and $\bm{J}^{\rho}, \bm{J}^{C}$ involve the material mismatches. The identity tensors $\textbf{I}^{f}$ and $\textbf{I}^{\varepsilon}$ arise from the explicit eigen-field terms $\bm{f}^*$ and $\textbf{C}^C : \bm{\varepsilon}^*$, respectively, in the rearranged equivalent conditions of Eq. (\ref{eq:consist_cond}).

Since the prescribed boundary responses are homogeneous, $\bm{u}^{BC,k}$ and $\bm{t}^{BC,k}$ can be set as zero in Eq. (\ref{eq:rea_homo}). Hence, the solution vector becomes $\begin{bmatrix} \bm{u}^{BC, n} & \bm{t}^{BC, n} & \bm{f}^{*} & \bm{\varepsilon}^* \end{bmatrix}^T$, which provides the simplified system, 

\begin{equation}
    \begin{bmatrix} \bm{H}^{d,n} & -\bm{S}^{d, n} & \omega^2 \bm{L}^{d} & -\bm{J}^{d} \\ \bm{H}^{\rho, n} & -\bm{S}^{\rho, n} & \omega^2 \bm{L}^{\rho} + \textbf{I}^f & -\bm{J}^{\rho} \\ \bm{H}^{C, n} & -\bm{S}^{C, n} & \omega^2 \bm{L}^{C} & -\bm{J}^{C} + \bm{C}^C \textbf{I}^{\varepsilon} \end{bmatrix} %
    \begin{bmatrix} \bm{u}^{BC, n} \\ \bm{t}^{BC, n} \\ \bm{f}^* \\ \bm{\varepsilon}^*  \end{bmatrix} = - \omega^2 \begin{bmatrix} \bm{M}^{d, n} \\ \bm{M}^{\rho, n} \\ \bm{M}^{C, n} \end{bmatrix} \begin{bmatrix} \bm{u}^{BC, n} \end{bmatrix}
    \label{eq:rea_homo_2}
\end{equation}

\subsection*{(ii) Reorganization of coefficient matrices for Bloch-form boundary condition}

For periodic composites subjected to Bloch-form boundary conditions, the responses on opposite boundaries are not independently prescribed but are connected through the phase factor. Hence, the boundary variables of two paired boundaries can be reduced by expressing the responses on one side. To keep consistent notation with the preceding formulation of homogeneous boundary conditions, $\bm{u}^{BC,n}$ refers to displacements of the left/bottom edges and interior interpolation points, while $\bm{t}^{BC,n}$ collects tractions of the left/bottom edges. Since $\bm{u}^{BC,n}$ also contains interior displacements, while $\bm{t}^{BC,n}$ consists of only boundary tractions, the two mapping operators in Eq. (\ref{eq:bloch_gen}) generally have different dimensions and structures. Substituting Eq. (\ref{eq:bloch_gen}) into Eq. (\ref{eq:rea_homo}) provides,

\begin{equation}
    \begin{bmatrix} \overline{\bm{H}}^{d,n} & -\overline{\bm{S}}^{d, n} & \omega^2 \bm{L}^{d} & -\bm{J}^{d} \\ \overline{\bm{H}}^{\rho, n} & -\overline{\bm{S}}^{\rho, n} & \omega^2 \bm{L}^{\rho} + \textbf{I}^f & -\bm{J}^{\rho} \\ \overline{\bm{H}}^{C, n} & -\overline{\bm{S}}^{C, n} & \omega^2 \bm{L}^{C} & -\bm{J}^{C} + \bm{C}^C \textbf{I}^{\varepsilon} \end{bmatrix} %
    \begin{bmatrix} \bm{u}^{BC, n} \\ \bm{t}^{BC, n} \\ \bm{f}^* \\ \bm{\varepsilon}^*  \end{bmatrix} = - \omega^2 \begin{bmatrix} \overline{\bm{M}}^{d, n} \\ \overline{\bm{M}}^{\rho, n} \\ \overline{\bm{M}}^{C, n} \end{bmatrix} \begin{bmatrix} \bm{u}^{BC, n} \end{bmatrix}
    \label{eq:bloch_rea}
\end{equation}
where the coefficients $\overline{\bm{H}}^{r, n}, \overline{\bm{S}}^{r, n}$, and $\overline{\bm{M}}^{r, n}$ are expressed as:  

\begin{equation}
    \overline{\bm{H}}^{r, n} = \bm{H}^{r,n} + \bm{H}^{r, k} \bm{R}_{u}, \quad \overline{\bm{S}}^{r, n} = \bm{S}^{r, k} \bm{R}_t + \bm{S}^{r, n}, \quad \overline{\bm{M}}^{r, n} = \bm{M}^{r, k} \bm{R}_u + \bm{M}^{r,n}
    \label{eq:bloch_coef}
\end{equation}
in which the superscript $r = d, \rho, C$, respectively. The comparison between Eqs. (\ref{eq:bloch_rea}) and (\ref{eq:rea_homo_2}) shows that the two formulations share an identical block structure, and the Bloch phase shifts have been integrated into the modified coefficient matrices. Hence, the subsequent eigenvalue analysis uses homogeneous boundary conditions; the Bloch-form case can be handled by the same procedure, replacing the coefficient matrices.

\subsection*{(iii) Block operations for eigenvalue analysis}
As Eq. (\ref{eq:rea_homo_2}) shows, the inertia-related components are multiplied by the excitation frequency $\omega^2$, while the coefficients for traction and eigenstrain do not depend on the excitation frequency explicitly. Therefore, to formulate the generalized eigenvalue problem, this subsection eliminates $\bm{t}^{BC, n}$ and $\bm{\varepsilon}^*$ and retains $\bm{u}^{BC, n}$ and $\bm{f}^*$ as the reduced unknowns, namely the eigenvector $\begin{bmatrix} \bm{u}^{BC, n} & \bm{f}^* \end{bmatrix}^T$.

To eliminate tractions and eigenstrain, this subsection reorders the rows of the displacement integral equations based on the retained displacement and traction degrees of freedom. For a two-dimensional composite system with $NN$ boundary nodes and $NS$ interior interpolation points, there are $2 \times (NN + NS)$ displacement equations. Let $n_u$ and $n_t$ denote the number of unknown displacement and traction components, respectively. For a well-posed system $n_u + n_t = 2 \times (NN + NS)$. The superscripts $u$ and $t$ only label the two corresponding groups of equation rows, which are not different types of integral equations. Hence, Eq. (\ref{eq:rea_homo_2}) can be rearranged so that the coefficients associated with displacements can be further partitioned into the displacement- and traction-related parts, 

\begin{equation}
    \begin{bmatrix} \bm{H}^{d,n, u} & -\bm{S}^{d,n,u} & \omega^2 \bm{L}^{d, u} & - \bm{J}^{d, u} \\ \bm{H}^{d, n, t} & - \bm{S}^{d, n, t} & \omega^2 \bm{L}^{d, t} & -\bm{J}^{d,t} \\ \bm{H}^{\rho, n} & - \bm{S}^{\rho, n} & \omega^2 \bm{L}^{\rho} + \textbf{I}^f & - \bm{J}^{\rho} \\ \bm{H}^{C, n} & - \bm{S}^{C, n} & \omega^2 \bm{L}^C & - \bm{J}^C + \bm{C}^C \textbf{I}^{\varepsilon} \end{bmatrix} %
    \begin{bmatrix} \bm{u}^{BC, n} \\ \bm{t}^{BC, n} \\ \bm{f}^* \\ \bm{\varepsilon}^*  \end{bmatrix} = - \omega^2 \begin{bmatrix} \bm{M}^{d, u} \\ \bm{M}^{d, t} \\ \bm{M}^{\rho, n} \\ \bm{M}^{C, n} \end{bmatrix} \begin{bmatrix} \bm{u}^{BC, n} \end{bmatrix}
    \label{eq:homo_final}
\end{equation}

For instance, a mesh with $80$ boundary nodes and $20$ interior interpolation points provides $200$ displacement equations. Note that the first block is not obtained by simply taking the first $n_u$ rows of the original system. Instead, the u-block is assembled from the collocation displacement equations, which correspond to the unknown displacements at this point. A similar procedure applies to the interior interpolation points. In such a case, the rest of the equations automatically form the t-row block. Based on this rearrangement, $\bm{H}^{d, n, u}, \bm{S}^{d,n,t}$ are square blocks of dimensions $n_u \times n_u$ and $n_t \times n_t$, respectively. 

Subsequently, the traction $\bm{t}^{BC, n}$ and eigenstrain $\bm{\varepsilon}^*$ can be expressed by the unknown displacement and eigen-body-force. Assuming that $\bm{S}^{d,n,t}$ and $\bm{\mathcal{A}}$ are invertible, the traction $\bm{t}^{BC, n}$ and eigenstrain $\bm{\varepsilon}^*$ can be expressed by the unknown displacement and eigen-body-force. With some straightforward derivation, they can be written as,

\begin{equation}
    \begin{aligned}
    \bm{\varepsilon}^* & = \bm{\mathcal{A}}^{-1} \left( \bm{\mathcal{U}}^1 \bm{u}^{BC, n} - \omega^2 \bm{\mathcal{U}}^{2} \bm{f}^* - \omega^2 \bm{\mathcal{U}}^3 \bm{u}^{BC, n} \right) \\
    \bm{t}^{BC, n} & = -(\bm{S}^{d, n, t})^{-1} \left[ \bm{\mathcal{V}}^1 \bm{u}^{BC, n} - \omega^2 \bm{\mathcal{V}}^2 \bm{f}^* - \omega^2 \bm{\mathcal{V}}^3 \bm{u}^{BC, n} \right]
    \end{aligned}
    \label{eq:tra_str_exp}
\end{equation}
where the compact notations of matrices are, 

\begin{equation}
\begin{aligned}
    \bm{\mathcal{A}} = - \bm{J}^C + \bm{C}^C \textbf{I}^\varepsilon + \bm{S}^{C, n} (\bm{S}^{d, n, t})^{-1} \bm{J}^{d, t}, \quad \bm{\mathcal{U}}^{1} = -\bm{H}^{C, n} +  \bm{S}^{C, n} (\bm{S}^{d, n, t})^{-1} \bm{H}^{d, n, t} \\
    \bm{\mathcal{U}}^2 = \bm{L}^C - \bm{S}^{C, n} (\bm{S}^{d, n, t})^{-1} \bm{L}^{d, t}, \quad \bm{\mathcal{U}}^3 = \bm{M}^{C, n} - \bm{S}^{C, n} (\bm{S}^{d, n, t})^{-1} \bm{M}^{d, t} \\
    \bm{\mathcal{V}}^1 = -\bm{H}^{d, n, t} + \bm{J}^{d, t} \bm{\mathcal{A}}^{-1} \bm{\mathcal{U}}^1, \quad \bm{\mathcal{V}}^2 = \bm{L}^{d, t} + \bm{J}^{d, t} \bm{\mathcal{A}}^{-1} \bm{\mathcal{U}}^2, \quad \bm{\mathcal{V}}^{3} = \bm{M}^{d, t} + \bm{J}^{d, t} \bm{\mathcal{A}}^{-1} \bm{\mathcal{U}}^3
\end{aligned}
\end{equation}

Substituting the expressions for unknown traction and eigenstrain into the first and third block rows of Eq. (\ref{eq:homo_final}) and collecting the terms associated with $\omega^2$ on the right-hand side yields the reduced generalized eigenvalue problem in Eq. (\ref{eq:form_eigen}), where the six frequency-independent blocks are given as,

 \begin{equation}
     \begin{aligned}
     & \bm{K}_{11} =  \bm{H}^{d, n, u} + \bm{S}^{d,n,u} (\bm{S}^{d,n,t})^{-1} \bm{\mathcal{V}}^1 - \bm{J}^{d,u} \bm{\mathcal{A}}^{-1} \bm{\mathcal{U}}^{1}
     \\ & \bm{K}_{21} = \bm{H}^{\rho, n} + \bm{S}^{\rho, n} (\bm{S}^{d,n,t})^{-1} \bm{\mathcal{V}}^1 - \bm{J}^{\rho} \bm{\mathcal{A}}^{-1} \bm{\mathcal{U}}^1 \\
     & \bm{N}_{11} = \bm{M}^{d, u} + \bm{J}^{d, u} \bm{\mathcal{A}}^{-1} \bm{\mathcal{U}}^3 - \bm{S}^{d, n, u} (\bm{S}^{d, n, t})^{-1} \bm{\mathcal{V}}^3 \\
     & \bm{N}_{12} = \bm{L}^{d, u} + \bm{J}^{d, u} \bm{\mathcal{A}}^{-1} \bm{\mathcal{U}}^2 - \bm{S}^{d, n, u} (\bm{S}^{d, n, t})^{-1} \bm{\mathcal{V}}^2 \\
     & \bm{N}_{21} = \bm{M}^{\rho, n} + \bm{J}^{\rho} \bm{\mathcal{A}}^{-1} \bm{\mathcal{U}}^3 - \bm{S}^{\rho, n} (\bm{S}^{d, n, t})^{-1} \bm{\mathcal{V}}^3 \\
     & \bm{N}_{22} = \bm{L}^{\rho} + \bm{J}^{\rho} \bm{\mathcal{A}}^{-1} \bm{\mathcal{U}}^2 - \bm{S}^{\rho, n} (\bm{S}^{d, n, t})^{-1} \bm{\mathcal{V}}^2
     \end{aligned}
 \end{equation}

\section{Derivation of coefficient matrices for de-phased averaged and fluctuating displacement and strain fields}
\label{sec:avg_fluc}

Eq. (\ref{eq:disp_strain_post}) shows that the displacement and strain at interior field points can be obtained by post-processing the coefficient matrices and the system responses. Hence, the de-phased average displacement and strain can be written as, 

\begin{equation}
\begin{aligned}
    \hat{u}_{j}(\textbf{x}) & = \exp[-i \zeta_{m} x_m] \left[  \left(\textbf{H}^{S}_{j}(\textbf{x}) + \omega^2 \left[ \textbf{H}^{F}_{j}(\textbf{x}) + \textbf{M}_{j}(\textbf{x}) \textbf{P}_{U} \right] \right) \textbf{U} + \textbf{S}_{j}(\textbf{x}) \textbf{W} \right] \\
    \hat{\varepsilon}_{jk}(\textbf{x}) & = \exp[-i \zeta_{m} x_m] \left[\left(\textbf{H}_{jk}^{S, \varepsilon}(\textbf{x}) + \omega^2 \left[ \textbf{H}_{jk}^{F, \varepsilon}(\textbf{x}) + \textbf{M}_{jk}^{\varepsilon}(\textbf{x}) \textbf{P}_{U} \right] \right) \textbf{U} + \textbf{S}_{jk}^{\varepsilon}(\textbf{x}) \textbf{W} \right]
\end{aligned}
    \label{eq:ds_pos_dep}
\end{equation}
where the subscripts $j$ and $jk$ only identify the displacement component $u_j$ and strain component $\varepsilon_{jk}$ associated with the respective coefficient matrices, which do not indicate their individual matrix elements. Note that the response vector $\textbf{U}$ consists of the complete boundary displacements, interior nodal displacements, and two eigen-fields, while the other vector $\textbf{W}$ refers to the complete boundary traction. For a given microscopic boundary value problem, the response vectors are independent of the spatial coordinates of the post-processing points. Hence, the de-phased averaging operation can be conducted merely on the spatially dependent coefficient matrices. Specifically, let $N_p$ denote the number of sampling (post-processing) points; the de-phased average displacement and strain can be written as, 

\begin{equation}
    \begin{aligned}
    \langle u_j \rangle & = \left\{ \overline{\bm{H}}^S_{j} + \omega^2 \left[ \overline{\bm{H}}^F_{j} + \overline{\bm{M}}_{j} \textbf{P}_U \right] \right\} \textbf{U} + \overline{\bm{S}}_j \textbf{W}  \\
    \langle \varepsilon_{jk} \rangle & =  \left\{ \overline{\bm{H}}^{S,\varepsilon}_{jk} + \omega^2 \left[ \overline{\bm{H}}^{F, \varepsilon}_{jk} + \overline{\bm{M}}^{\varepsilon}_{jk} \textbf{P}_U \right] \right\} \textbf{U} + \overline{\bm{S}}^{\varepsilon}_{jk} \textbf{W}
    \end{aligned}
    \label{eq:ds_avg}
\end{equation}
where the symbol $\overline{(.)}$ denotes the de-phased average of coefficient matrices. If the weight for each sampling point is the same, the $\overline{\bm{H}}^S_{j}$ and $\overline{\bm{M}}_{j}$ can be expressed as below, followed by $\overline{\bm{H}}^F_{j}, \overline{\bm{S}}_{j}, \overline{\bm{H}}^{S,\varepsilon}_{jk}, \overline{\bm{H}}^{F, \varepsilon}_{jk}$ $, \overline{\bm{S}}^{\varepsilon}_{jk}$, and $\overline{\bm{M}}^\varepsilon_{jk}$, 

\begin{equation}
    \overline{\bm{H}}^S_{j} = \frac{1}{N_p} \sum_{p = 1}^{N_p} \left\{ \exp[-i \zeta_m x^p_m] \bm{H}^S_{j}(\textbf{x}^p) \right\}, \quad \overline{\bm{M}}_{j} = \frac{1}{N_p} \sum_{p = 1}^{N_p} \left\{ \exp[-i \zeta_m x^p_m] \bm{M}_{j}(\textbf{x}^p) \right\}
\end{equation}
where $\textbf{x}^p$ represents the sampling point. Based on Eqs. (\ref{eq:form_global}) and (\ref{eq:coef_matrix}), the response vectors in Eq. (\ref{eq:ds_pos_dep}) can be further assembled into a global response vector, which includes the complete boundary responses, nodal interpolation displacements, and two eigen-fields, 

\begin{equation}
    \bm{\mathcal{X}} = \begin{bmatrix} \bm{u}^{BC}  & \bm{u}^{N} & \bm{t}^{BC} & \bm{f}^* & \bm{\varepsilon}^* \end{bmatrix}^T
    \label{eq:svec}
\end{equation}
Here, $\bm{u}^{BC}$ and $\bm{t}^{BC}$ refer to the complete boundary displacements and tractions, and they include the prescribed and solved (originally unknown) ones, which differ from the definitions of $\bm{u}^{BC, k}, \bm{u}^{B C, n}, \bm{t}^{BC, k}, \bm{t}^{BC, n}$ in Section \ref{sec:ibem_eigen}. Moreover, $\bm{u}^{N}$ refers to nodal displacements of interior interpolation points. Now, the averaged coefficient matrices can be further assembled into coefficient matrices according to the sequence of the response components in $\bm{\mathcal{X}}$. Specifically, the coefficient matrices associated with the boundary displacements, boundary tractions, interior nodal displacements, and two eigen-fields are arranged into their corresponding column blocks. Therefore, the de-phased average displacement and strain can be expressed as the products of the assembled coefficient matrices and the response vector, which yields Eq. (\ref{eq:ds_avg_flc}) in the main text. 

The assembled coefficient matrices can be expressed in terms of blocks in Eq. (\ref{eq:coef_matrix}) as,

\begin{equation}
    \begin{aligned}
    \bm{\mathcal{Y}}_{j}(\textbf{x}) & = \exp[-i\zeta_m x_m] \begin{bmatrix} \bm{H}_{j}^{S, B}(\textbf{x}) + \omega^2 \bm{M}_{j}^{B}(\textbf{x}) & \omega^2 \bm{M}^N_j(\textbf{x}) & \bm{S}_j(\textbf{x}) & \omega^2 \bm{H}_{j}^F(\textbf{x}) & \bm{H}_{j}^{S, \varepsilon^*}(\textbf{x}) \end{bmatrix} \\
    \bm{\mathcal{Z}}_{jk}(\textbf{x}) & = \exp[-i\zeta_m x_m] \begin{bmatrix} \bm{H}_{jk}^{S, \varepsilon, B}(\textbf{x}) + \omega^2 \bm{M}_{jk}^{B, \varepsilon}(\textbf{x}) & \omega^2 \bm{M}^{N, \varepsilon}_{jk}(\textbf{x}) & \bm{S}^{\varepsilon}_{jk}(\textbf{x}) & \omega^2 \bm{H}_{jk}^{F, \varepsilon}(\textbf{x}) & \bm{H}_{jk}^{S, \varepsilon, \varepsilon^*}(\textbf{x}) \end{bmatrix} \\
    \overline{\bm{\mathcal{Y}}}_j & = \begin{bmatrix} \overline{\bm{H}}_{j}^{S, B}+ \omega^2 \overline{\bm{M}}_{j}^{B} & \omega^2 \overline{\bm{M}}^N_j & \overline{\bm{S}}_j & \omega^2 \overline{\bm{H}}^F_{j} & \overline{\bm{H}}_{j}^{S, \varepsilon^*} \end{bmatrix} \\
    \overline{\bm{\mathcal{Z}}}_{jk}&= \begin{bmatrix} \overline{\bm{H}}_{jk}^{S, \varepsilon, B}+ \omega^2 \overline{\bm{M}}_{jk}^{B, \varepsilon} & \omega^2 \overline{\bm{M}}^{N,\varepsilon}_{jk} & \overline{\bm{S}}^{\varepsilon}_{jk} & \omega^2 \overline{\bm{H}}^{F,\varepsilon}_{jk} & \overline{\bm{H}}_{jk}^{S,\varepsilon, \varepsilon^*} \end{bmatrix}
    \end{aligned}
    \label{eq:assem_coef}
\end{equation}
where superscripts $B$ and $N$ distinguish the coefficient blocks associated with boundary and interior nodal displacements; superscript $\varepsilon^*$ refers to the contribution coefficients with the eigenstrain. Similarly to Eq. (\ref{eq:coef_matrix}), the eigen-body-force coefficients are assigned to the coefficient matrix $\bm{H}^F$. The dual-reciprocity coefficient matrices are further partitioned into $\bm{M}^{B}$ and $\bm{M}^N$ according to the corresponding displacement degrees of freedom. The strain-related coefficient matrices are constructed using the same partitioning procedure. Although $\overline{\bm{\mathcal{Z}}}_{jk}$ provides the evaluation of the de-phased average strain, its construction is not required, since the averaged strain is determined by the averaged displacement through the Bloch kinematic relation established in Eq. (\ref{eq:strain_lin}).

\section{One-dimensional elastodynamic laminate: exact homogenization method and present homogenization scheme}
\label{sec:1D_case}

\begin{figure}
    \centering
    \includegraphics[width=0.3\linewidth]{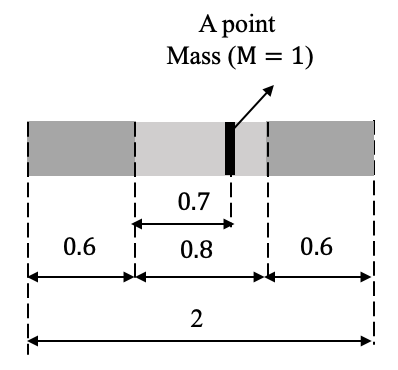}
    \caption{Schematic plot of a 1D laminate composite composed of two material phases. The unit cell has a normalized length of 2, with $x \in [-1, 1]$, and the Bloch wavenumber is $\zeta = 2$. The light and dark gray phases occupy $0.8$ and $1.2$ normalized lengths, and a point (normalized) mass $ M=1$ is located at $0.3$.}
    \label{fig:1D_problem}
\end{figure}

This appendix compares effective properties extracted by three independent methods: (i) the exact homogenization method with residual fields \cite{Willis2009, Willis2012_MOM}, which serves as the analytical reference; (ii) the residual-strain-driven EIM-based homogenization method \cite{Wu2026_mecmat}; and (iii) the present homogenization framework implemented with the DR-iBEM algorithm. Specifically, this appendix considers the exact case study in \cite{Willis2012_MOM}. As Fig. \ref{fig:1D_problem} shows, a 1D bimaterial unit cell with normalized length $2$ consists of two different materials and a point mass $M$. In particular, the light and dark material phases have the lengths $0.8$ and $1.2$, respectively. Based on \cite{Willis2012_MOM}, the material properties are: (a) the light gray phase: $C_1 = 0.05 - 0.01i$, $\rho_1 = 0.5$; and (b) the dark gray phase: $C_{2} = 1 - 0.1i$, $\rho_2 = 0.5$, respectively, while the point mass $M = 2 L \rho_1 = 1$. The normalized frequency is defined as $\overline{\omega} = \omega / \sqrt{\text{Re} (E_2) / \rho_2}$, and the Bloch wavenumber $\zeta = 2$.

In the case study, we select the light gray phase as the comparison medium, and the dark gray region is evenly discretized into $120$ sub-line elements with uniform eigen-fields, which are eigenstrain and eigen-body-force, respectively. The point mass can be simulated by a concentrated eigen-body-force. Because the mass densities are identical in two material phases, the corresponding equivalent condition is not applied. Hence, the total degrees of freedom are $120 + 1 = 121$. The de-phased average of displacement and strain are evaluated using $2,000$ uniformly distributed sampling points.

\begin{figure}
    \centering
    \includegraphics[width=1\linewidth]{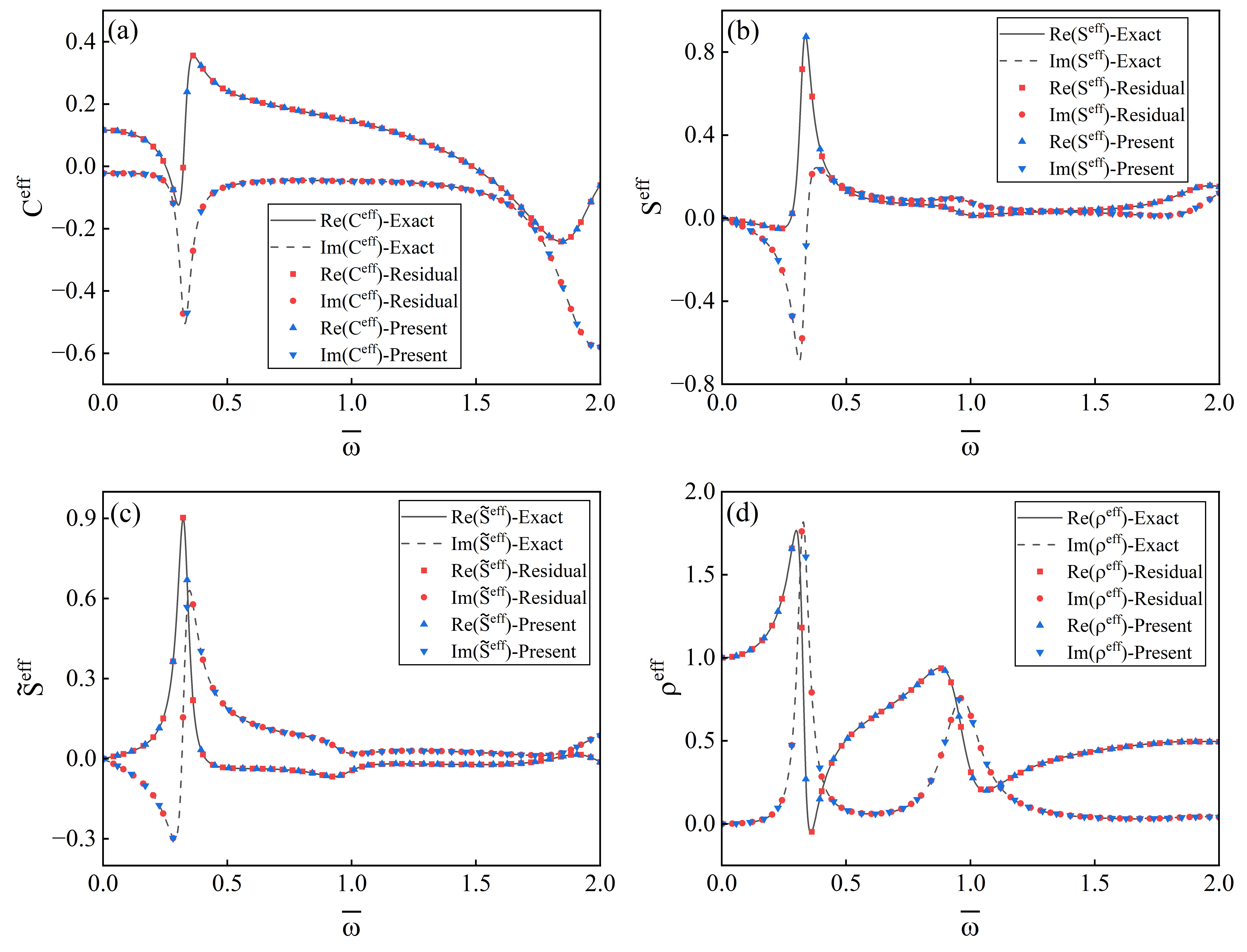}
    \caption{Comparison and variation of the effective properties of the laminated composite: (a) $C^\text{eff}$, (b) $S^\text{eff}$, (c) $\tilde{S}^\text{eff}$, and (d) $\rho^\text{eff}$. The normalized frequency $\overline{\omega} = L \omega / \sqrt{\text{Re} (E_2) / \rho_2} \in [0, 2]$, and the Bloch wavenumber $\zeta = 2$. The labels ``exact'', ``residual'', and ``present'' refer to Willis' exact homogenization method \cite{Willis2012_MOM}, the residual-strain-driven EIM-based homogenization framework \cite{Wu2026_mecmat}, and the present homogenization framework.}
    \label{fig:1D_case}
\end{figure}

Figs. \ref{fig:1D_case} (a-d) plot the variation of effective properties with the normalized frequency $\overline{\omega} \in [0, 2]$. Specifically, the labels ``exact'', ``residual'', and ``present'' refer to the exact homogenization method, the residual-strain-driven EIM-based homogenization framework, and the present homogenization framework adopted in the paper. Based on comparisons of the effective elastic modulus, the two coupling terms, and the mass density, the three independent methods agree well. In particular, even when the normalized frequency $\overline{\omega} \approx 0.3$, only very minor discrepancies appear at the pronounced values. Therefore, this agreement indicates that the present homogenization framework is reliable, can reproduce the results using the analytical formulation, and yields unique extracted effective properties. As discussed in Section \ref{sec:proof}, it shows that the theoretical equivalence between the present homogenization framework and the conventional residual-source-driven case. Therefore, good agreement is expected. However, such agreement in 1D numerical examples does not necessarily support the theoretical equivalence in 2D cases; readers should refer to Section \ref{sec:proof} for details.

\section{Detailed cross-validation of effective constitutive components near and at Bloch resonant frequencies}
\label{sec:effec_resonance}

This appendix provides detailed numerical comparisons of the effective constitutive properties discussed in the main text and includes the resonant frequency obtained using the Fourier-series-based formulation with frequency sweeping. The effective constitutive properties are evaluated using three numerical approaches: the proposed DR-iBEM homogenization method, the Fourier-series-based homogenization method, and the FEM with residual fields, denoted by ``DR-iBEM'', ``Fourier'', and ``FEM'', respectively. 

\subsection{\texorpdfstring{Effective constitutive properties near the first resonant frequency for $\bm{\zeta}=(0,10)$}{}}

As Table \ref{tab:freq_cmp} indicates, the first constitutive pole frequency is located near the first resonant frequency. Therefore, pronounced variations of effective constitutive properties are expected within this frequency neighborhood. To compare the effective constitutive responses at comparable distance to the Bloch resonant frequencies, the evaluation frequencies are selected slightly (1 Hz) below the respective resonant frequencies predicted by three numerical methods. 

For the Fourier-series-based homogenization method, the resonant frequencies can be identified by solving a nonlinear eigenvalue problem. In practice, the first Bloch resonant frequency predicted by the DR-iBEM is used as an initial estimate, and a frequency-sweeping test of $2$ Hz is performed with the interval $0.1$ Hz. For a large global linear system, the ratio of the minimum to maximum singular value magnitudes of the coefficient matrix is used to judge its singularity. As the frequency approaches the resonant frequency, this ratio approaches zero. Specifically, for frequencies ranging from $1178.2$ Hz to $1178.6$ Hz, the corresponding ratios are $0.057$, $0.026$, $0.001$, $0.041$, and $0.075$, respectively. Since the minimum ratio occurs at $1178.4$ Hz, the first resonant frequency predicted by the Fourier-series-based method is approximately $1178.4$ Hz.  

\begin{table*}[htbp]
\centering
\caption{Comparison of the effective Willis constitutive properties obtained by DR-iBEM, Fourier, and FEM for $\bm{\zeta}=(0,10)$ near the first resonant frequency. The excitation frequencies are $1$ Hz below their respective first resonant frequencies, which are $1176.598$, $1177.4$, $1176.671$, Hz for DR-iBEM, Fourier, FEM, respectively. Numerically negligible terms are omitted for clarity.}
\label{tab:0_10}
\small
\setlength{\tabcolsep}{5pt}
\renewcommand{\arraystretch}{0.6}

\resizebox{\textwidth}{!}{
\begin{tabular}{ccccc}
\toprule
\multicolumn{5}{c}{\textbf{DR-iBEM}} \\
\addlinespace[3pt]
\multicolumn{3}{c}{
$\textbf{C}^{\text{eff}}$ (GPa)} & 
\multicolumn{2}{c}{
$\textbf{S}^{\text{eff}}$ ($10^6$ kg/(m$^2$s))} \\
\cmidrule(lr){1-3}\cmidrule(lr){4-5}
$113.257$ & $26.357+0.022i$ & $-0.099-11.351i$ & $-0.187-21.867i$ & $0.317$ \\
$26.365-0.023i$ & $102.784$ & $0.047+0.840i$ & $0.088+2.183i$ & $-0.625$ \\
$-0.095+11.172i$ & $0.045-0.821i$ & $19.747$ & $-35.245$ & $-0.690i$ \\
\addlinespace[6pt]
\multicolumn{3}{c}{
$\tilde{\textbf{S}}^{\text{eff}}$ ($10^6$ kg/(m$^2$s))} &
\multicolumn{2}{c}{
$\bm{\rho}^{\text{eff}}$ ($10^3$ kg/m$^3$)} \\
\cmidrule(lr){1-3}\cmidrule(lr){4-5}
$0.181-21.873i$ & $-0.087+2.177i$ & $35.800$ & $70.089$ & $1.245i$ \\
$-0.317$ & $0.629$ & $-0.703i$ & $-1.250i$ & $4.033$ \\

\midrule
\multicolumn{5}{c}{\textbf{Fourier}} \\
\addlinespace[3pt]
\multicolumn{3}{c}{
$\textbf{C}^{\text{eff}}$ (GPa)}
&
\multicolumn{2}{c}{
$\textbf{S}^{\text{eff}}$ ($10^6$ kg/(m$^2$s))} \\
\cmidrule(lr){1-3}\cmidrule(lr){4-5}
$113.134$ & $26.405+0.022i$ & $-0.097-11.130i$ & $-0.185-21.889i$ & $0.296$ \\
$26.405-0.022i$ & $102.807$ & $0.045+0.866i$ & $0.087+2.287i$ & $-0.638$ \\
$-0.097+11.130i$ & $0.045-0.866i$ & $19.978$ & $-35.512$ & $-0.663i$ \\
\addlinespace[6pt]
\multicolumn{3}{c}{
$\tilde{\textbf{S}}^{\text{eff}}$ ($10^6$ kg/(m$^2$s))}
&
\multicolumn{2}{c}{
$\bm{\rho}^{\text{eff}}$ ($10^3$ kg/m$^3$)} \\
\cmidrule(lr){1-3}\cmidrule(lr){4-5}
$0.185-21.889i$ & $-0.087+2.287i$ & $35.512$ & $70.903$ & $1.198i$ \\
$-0.296$ & $0.638$ & $-0.663i$ & $-1.198i$ & $4.030$ \\

\midrule
\multicolumn{5}{c}{\textbf{FEM}} \\
\addlinespace[3pt]
\multicolumn{3}{c}{
$\textbf{C}^{\text{eff}}$ (GPa)}
&
\multicolumn{2}{c}{
$\textbf{S}^{\text{eff}}$ ($10^6$ kg/(m$^2$s))} \\
\cmidrule(lr){1-3}\cmidrule(lr){4-5}
$113.767$ & $26.448$ & $-11.367i$ & $-21.311i$ & $0.309$ \\
$26.448$ & $103.031$ & $1.004i$ & $2.503i$ & $-0.623$ \\
$11.367i$ & $-1.004i$ & $19.202$ & $-35.098$ & $-0.695i$ \\
\addlinespace[6pt]
\multicolumn{3}{c}{
$\tilde{\textbf{S}}^{\text{eff}}$ ($10^6$ kg/(m$^2$s))}
&
\multicolumn{2}{c}{
$\bm{\rho}^{\text{eff}}$ ($10^3$ kg/m$^3$)} \\
\cmidrule(lr){1-3}\cmidrule(lr){4-5}
$-21.315i$ & $2.504i$ & $35.112$ & $66.293$ & $1.189i$ \\
$-0.307$ & $0.646$ & $-0.695i$ & $-1.188i$ & $4.031$ \\
\bottomrule
\end{tabular}
}
\end{table*}

Table \ref{tab:0_10} lists the effective properties obtained by the three methods. For clarity, small numerical terms are omitted (less than $10^{-4}$). Overall, the three methods exhibit good agreement in the effective mass density, Willis cross-coupling tensors, and stiffness components, despite the pronounced variations in certain effective constitutive components.

\subsection{\texorpdfstring{Effective constitutive properties at the first resonant frequency for $\bm{\zeta}=(3,3)$}{}}

Unlike the case of $\bm{\zeta}=(0,10)$, the first Bloch resonant frequency ($1892.274$ Hz) and the first constitutive pole frequency ($2035.498$ Hz) for $\bm{\zeta}=(3,3)$ are substantially separated. Hence, the effective constitutive properties can be evaluated directly at the first Bloch resonant frequency predicted by the DR-iBEM. As shown in Table \ref{tab:willis_3_3}, all effective constitutive components remain finite, and good agreement is observed among the three independent numerical methods. Beyond the good agreement among the three independent numerical methods, the results imply that the existence of a Bloch eigenmode does not necessarily lead to a singularity of the effective constitutive properties. 

\begin{table*}[htbp]
\centering
\caption{Comparison of the effective properties obtained by DR-iBEM, Fourier, and FEM for $\bm{\zeta} = (3,3)$ at the first resonant frequency $1892.274$ Hz. Numerically negligible terms are omitted for clarity.}
\label{tab:willis_3_3}
\small
\setlength{\tabcolsep}{5pt}
\renewcommand{\arraystretch}{0.8}

\resizebox{\textwidth}{!}{
\begin{tabular}{ccccc}
\toprule
\multicolumn{5}{c}{\textbf{DR-iBEM}} \\
\addlinespace[3pt]
\multicolumn{3}{c}{
$\textbf{C}^{\text{eff}}$ (GPa)}
&
\multicolumn{2}{c}{
$\textbf{S}^{\text{eff}}$ ($10^6$ kg/(m$^2$s))} \\
\cmidrule(lr){1-3}\cmidrule(lr){4-5}
$103.270$ & $31.345+1.632i$ & $0.387+0.228i$ & $-2.052-0.962i$ & $-1.065-0.822i$ \\
$31.336-1.645i$ & $98.940$ & $1.192-0.554i$ & $1.504-0.125i$ & $2.250+0.263i$ \\
$0.392-0.231i$ & $1.201+0.556i$ & $39.891$ & $0.050-0.032i$ & $-0.112-0.318i$ \\
\addlinespace[6pt]
\multicolumn{3}{c}{
$\tilde{\textbf{S}}^{\text{eff}}$ ($10^6$ kg/(m$^2$s))}
&
\multicolumn{2}{c}{
$\bm{\rho}^{\text{eff}}$ ($10^3$ kg/m$^3$)} \\
\cmidrule(lr){1-3}\cmidrule(lr){4-5}
$2.044 - 0.968i$ & $-1.508 - 0.123i$ & $-0.051 - 0.032i$ & $4.463$ & $0.365+0.087i$ \\
$1.072 - 0.826i$ & $-2.268 + 0.260i$ & $0.122 - 0.315i$ & $0.365-0.087i$ & $4.865+0.004i$ \\

\midrule
\multicolumn{5}{c}{\textbf{Fourier}} \\
\addlinespace[3pt]
\multicolumn{3}{c}{
$\textbf{C}^{\text{eff}}$ (GPa)}
&
\multicolumn{2}{c}{
$\textbf{S}^{\text{eff}}$ ($10^6$ kg/(m$^2$s))} \\
\cmidrule(lr){1-3}\cmidrule(lr){4-5}
$103.189$ & $31.309 + 1.618i$ & $0.364 + 0.231i$ & $-2.049-0.966i$ & $-1.080-0.820i$ \\
$31.309-1.618i$ & $98.872$ & $1.178-0.556i$ & $1.506-0.122i$ & $2.255+0.262i$ \\
$0.364-0.231i$ & $1.178+0.556i$ & $39.844$ & $0.045-0.033i$ & $-0.126-0.319i$ \\
\addlinespace[6pt]
\multicolumn{3}{c}{
$\tilde{\textbf{S}}^{\text{eff}}$ ($10^6$ kg/(m$^2$s))}
&
\multicolumn{2}{c}{
$\bm{\rho}^{\text{eff}}$ ($10^3$ kg/m$^3$)} \\
\cmidrule(lr){1-3}\cmidrule(lr){4-5}
$2.049 - 0.966i$ & $-1.506 - 0.122i$ & $-0.045 - 0.033i$ & $4.468$ & $0.370 + 0.087i$ \\
$1.080 - 0.820i$ & $-2.255 + 0.262i$ & $0.126 - 0.319i$ & $0.370 - 0.087i$ & $4.869$ \\

\midrule
\multicolumn{5}{c}{\textbf{FEM}} \\
\addlinespace[3pt]
\multicolumn{3}{c}{
$\textbf{C}^{\text{eff}}$ (GPa)}
&
\multicolumn{2}{c}{
$\textbf{S}^{\text{eff}}$ ($10^6$ kg/(m$^2$s))} \\
\cmidrule(lr){1-3}\cmidrule(lr){4-5}
$103.473$ & $31.303 + 1.630i$ & $0.330 + 0.241i$ & $-2.034 - 0.965i$ & $-1.074 - 0.818i$ \\
$31.303 - 1.630i$ & $99.040$ & $1.181 - 0.572i$ & $1.511 - 0.128i$ & $2.259 + 0.258i$ \\
$0.330 - 0.241i$ & $1.181 + 0.572i$ & $39.900$ & $0.041 - 0.025i$ & $-0.127 - 0.310i$ \\
\addlinespace[6pt]
\multicolumn{3}{c}{
$\tilde{\textbf{S}}^{\text{eff}}$ ($10^6$ kg/(m$^2$s))}
&
\multicolumn{2}{c}{
$\bm{\rho}^{\text{eff}}$ ($10^3$ kg/m$^3$)} \\
\cmidrule(lr){1-3}\cmidrule(lr){4-5}
$2.034 - 0.965i$ & $-1.511 - 0.128i$ & $-0.041 - 0.025i$ & $4.453$ & $0.356 + 0.086i$ \\
$1.074 - 0.818i$ & $-2.259 + 0.258i$ & $0.127 - 0.310i$
& $0.356 - 0.086i$ & $4.845$ \\
\bottomrule
\end{tabular}
}
\end{table*}

\subsection{\texorpdfstring{Condition number of the mapping matrix $\bm{\mathcal{R}}$}{}}

The above observations are further supported by calculating the condition numbers of the coefficient matrix $\bm{\mathcal{R}}$. For $\bm{\zeta} = (0, 10)$, the first Bloch eigenmode exhibits a very small macroscopic de-phased average displacement. The condition numbers of $\bm{\mathcal{R}}$ at $1176.598$, $1177.098$, $1177.598$ (resonant frequency), $1178.098$, $1178.598$, $1187.598$ Hz, which are $1.30 \times 10^7$, $2.64 \times 10^7$, $1.08 \times 10^8$, $2.45 \times 10^7$, $1.27 \times 10^7$, and $1.34 \times 10^6$, respectively. The large condition numbers in this frequency range are consistent with the first constitutive pole frequency ($1177.642$ Hz). In contrast, for $\bm{\zeta} = (3,3)$, the condition number of $\bm{\mathcal{R}}$ at the first resonant frequency ($1892.274$ Hz) is $1.95\times10^5$, which is approximately $550$ times smaller than that for $\bm{\zeta} = (0,10)$ at its corresponding resonant frequency. 



\clearpage

\section*{Supplemental Materials}

\setcounter{section}{0}
\setcounter{subsection}{0}
\setcounter{equation}{0}
\setcounter{figure}{0}
\setcounter{table}{0}

\newcommand{\maeqref}[1]{Eq.~(\ref{#1}) of the Main Text}
\newcommand{\mafigref}[1]{Fig.~\ref{#1} of the Main Text}
\newcommand{\matabref}[1]{Table~\ref{#1} of the Main Text}
\newcommand{\masecref}[1]{Section~\ref{#1} of the Main Text}

\renewcommand{\thesection}{S\arabic{section}}
\renewcommand{\theequation}{S\arabic{equation}}
\renewcommand{\thefigure}{S\arabic{figure}}
\renewcommand{\thetable}{S\arabic{table}}

\section{Numerical verification of the DR-iBEM against finite element analysis}
\label{sec:verify_FEM}

\begin{figure}
    \centering
    \includegraphics[width=0.7\linewidth]{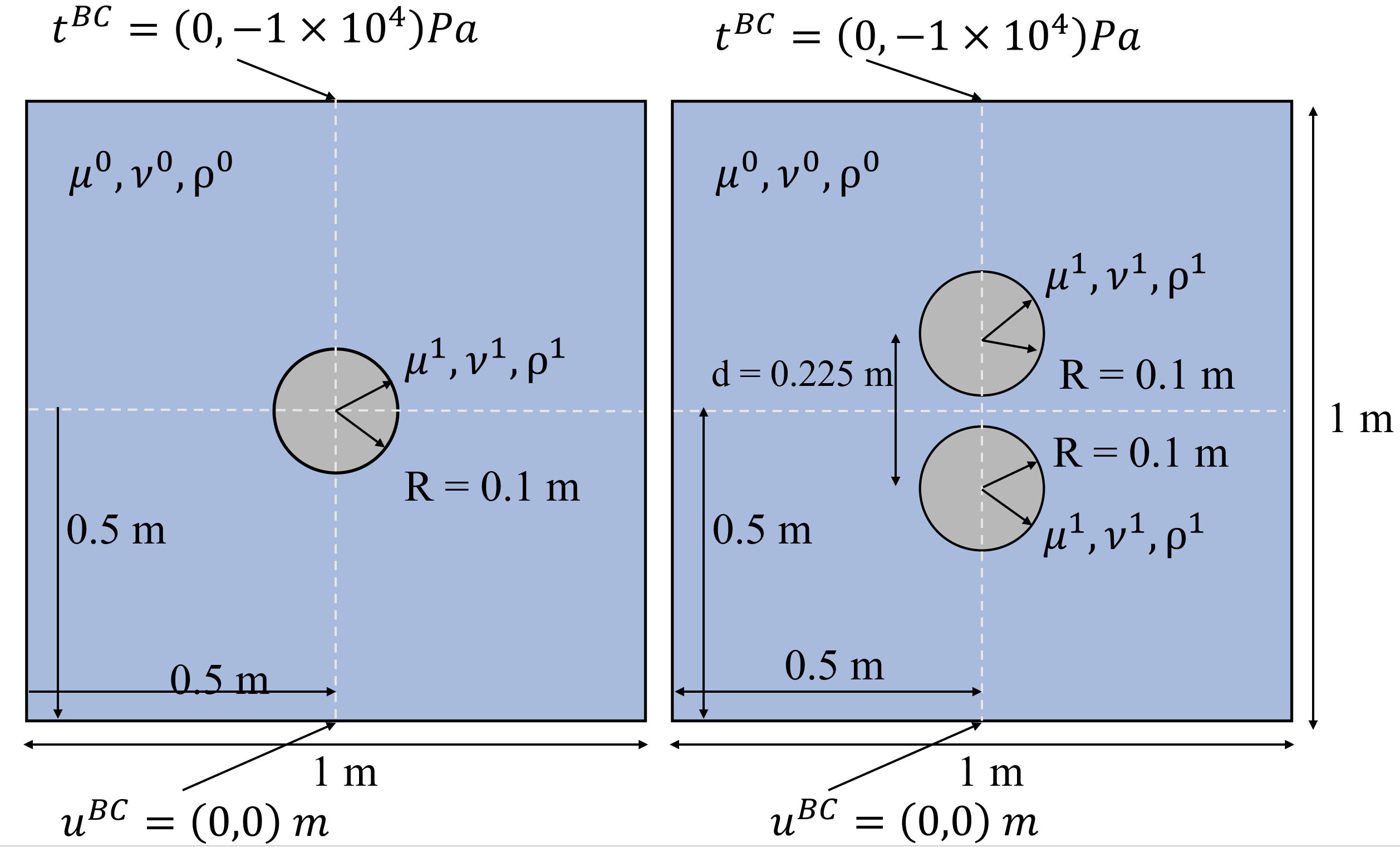}
    \caption{The geometric and boundary conditions for the numerical validation of the DR-iBEM are specified as follows. A square specimen with length $1$ m is subjected to the harmonic pressure load $10^4$ Pa on the top line, and the displacements of the bottom line is constrained, while its lateral lines are free of tractions. Two configurations of inhomogeneities are considered: (a) a circular inhomogeneity with radius $0.1$ m is located at the center of the specimen; and (b) two circular inhomogeneities with radii $0.1$ m are aligned along the vertical axis with center-to-center distance $0.225$ m. The excitation frequency $\omega = 2000 \pi$ rad/s with the plane-strain assumption. }
    \label{fig:Circular example}
\end{figure}

This appendix section provides numerical verification of the DR-iBEM algorithm by comparing the local elastic fields against those predicted by the finite element analysis. For the purpose of reproduction, the finite element analysis was performed in the commercial software ANSYS using the harmonic analysis module with full analysis. As Fig. \ref{fig:Circular example} (a-b) shows, a square specimen with length $1$ m is subjected to the harmonic pressure load $10^4$ Pa on the top line, and the displacements of the bottom line are constrained, while its lateral lines are free of tractions. Two configurations of inhomogeneities are considered: (a) a circular inhomogeneity with radius $0.1$ m is located at the center of the specimen; and (b) two circular inhomogeneities with radii $0.1$ m are aligned along the vertical axis with center-to-center distance $0.225$ m. The excitation frequency is $2000 \pi$ rad/s with the plane-strain assumption. The material properties are specified as follows, the shear moduli and Poisson's ratios are $\mu^0 = 30$ GPa, $\mu^1 = 20$ GPa, $\nu^0 = \nu^1 = 0.2$, and the mass densities are $\rho^0 = 2500 $ kg / m$^{3}$, $\rho^1 = 1500 $ kg / m$^{3}$ for the matrix and inhomogeneities, respectively.  

\subsection{Case studies of circular inhomogeneities}

For the finite element analysis, the single inhomogeneity case utilizes $9,583$ nodes, $3,148$ elements, $0.538$ GB RAM, and $3$ s, while the double inhomogeneity case uses $10,346$ nodes, $3,421$ elements, $0.54$ GB RAM, and $4$ s. For the DR-iBEM, because the inhomogeneities are simulated by eigen-fields, the boundary mesh remains the same for both cases, which uses $164$ boundary nodes, $80$ discontinuous quadratic boundary elements. In addition, the DR-iBEM employs $16$ uniformly distributed interior interpolation points with the parameter $\varsigma = 0.15$ in \maeqref{eq:disp_approx}. The DR-iBEM occupies $0.029, 0.03, 0.03$ GB RAM and takes $0.479, 0.535, 0.639$ s for eigen-fields approximated by uniform, linear, and quadratic order polynomials, respectively. while the double inhomogeneity case occupies $0.029, 0.03, 0.032$ GB RAM and takes $0.578, 0.584, 0.65$ s for eigen-fields approximated by uniform, linear, and quadratic order polynomials, respectively.

\begin{figure}
    \centering
    \includegraphics[width=1.0\linewidth]{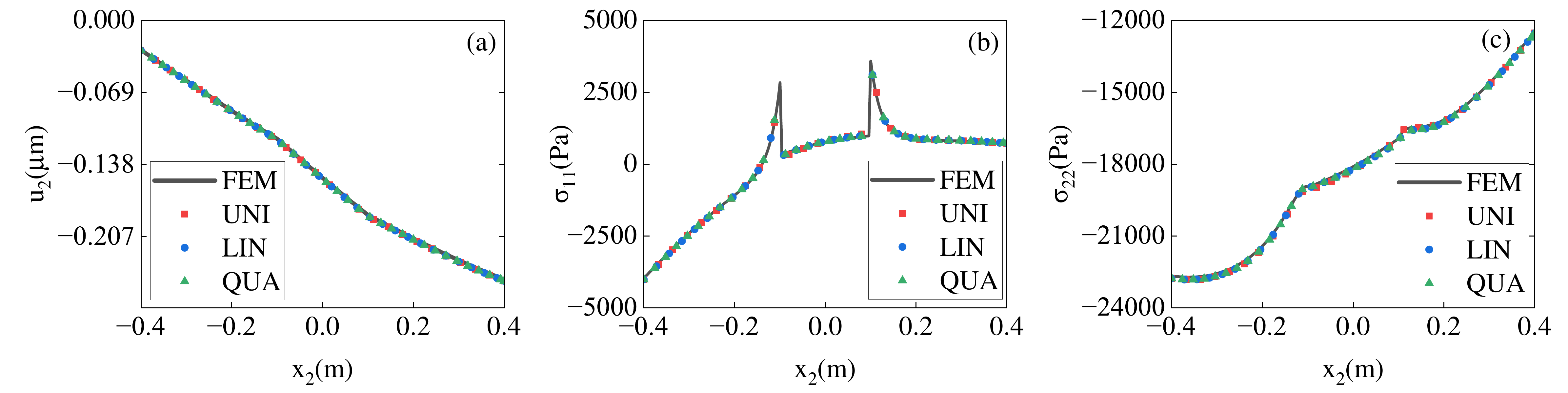}
    \caption{Variation and comparison of the local elastic fields induced by a single circular inhomogeneity with radius $0.1$ m located at the center of the square specimen. The observing points are along the vertical symmetric line $x_{2} \in [-0.4, 0.4]$ m, (a) displacement $u_{2}$; (b) stress $\sigma_{11}$; and (c) stress $\sigma_{22}$. The labels ``UNI'', ``LIN'', and ``QUA'' refer to uniform, linear, and quadratic eigen-field approximations, respectively.}
    \label{fig:single_cir}
\end{figure}

Fig. \ref{fig:single_cir} plots the variation of displacement and stresses along the vertical symmetric line $x_{2} \in [-0.4, 0.4]$ m. The labels ``UNI'', ``LIN'', and ``QUA'' refer to uniform, linear, and quadratic polynomial-form eigen-field approximations, respectively. As shown in Fig. \ref{fig:single_cir} (a), the displacement component $u_{2}$ decreases continuously along the $x_{2}$ direction, and its slope exhibits noticeable changes in the interval $x_{2} = \pm 0.1$ m, which indicates the influence of smaller stiffness. All three interpolation schemes agree well with the FEM results. In contrast to the smooth distribution of the displacement field, the normal stresses shown in Fig. \ref{fig:single_cir} (b) and Fig. \ref{fig:single_cir} (c) exhibit pronounced peaks at $x_{2} = \pm 0.1$ m. The pronounced peaks and stress discontinuity are caused by discontinuous stiffness, and similar phenomena have also been explained in elastostatics \cite{Wu2021_jam_polygonal}. The normal stress $\sigma_{22}$ in Fig. \ref{fig:single_cir} (c) remains compressive and varies more smoothly due to the continuity conditions of tractions.

The DR-iBEM results closely reproduce the FEM stress distributions, with relatively minor discrepancies near the interface between the inhomogeneity and the matrix. Note that the equivalent conditions in \maeqref{eq:consist_cond} are required to be satisfied at every point within the inhomogeneity, which explains that the approximation of eigen-fields with polynomials expanded at the inhomogeneity center may lead to discrepancies. Moreover, it should be emphasized that the uniform eigen-field assumption commonly adopted in classical elastostatic Eshelby's problem is generally no longer valid in elastodynamics. For elastostatic problems, Eshelby's tensor is constant for ellipsoidal inclusions, which implies that when the inhomogeneity is subjected to a uniform far-field load, the eigenstrain is uniform. However, two works \cite{Michelitsch2003, Wu2025_RSPA} show that Eshelby's tensors vary spatially within ellipsoidal inclusions, and a uniform stress field cannot hold for nonzero excitation frequencies. Therefore, spatially varying eigen-fields can more accurately describe local elastic responses.

\begin{figure}
    \centering
    \includegraphics[width=1.0\linewidth]{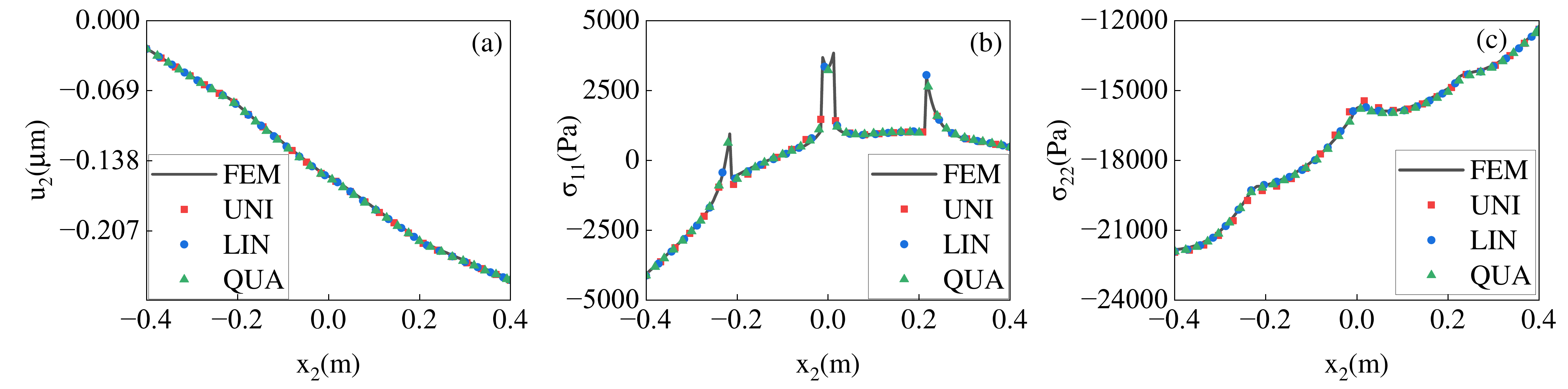}
    \caption{Variation and comparison of the local elastic fields induced by two circular inhomogeneities with radii $0.1$ m aligned along the vertical symmetric line of the square specimen. The observing points are along the vertical symmetric line $x_{2} \in [-0.4, 0.4]$ m, (a) displacement $u_{2}$; (b) stress $\sigma_{11}$; and (c) stress $\sigma_{22}$. The labels ``UNI'', ``LIN'', and ``QUA'' refer to uniform, linear, and quadratic eigen-field approximations, respectively.}
    \label{fig:two_cir}
\end{figure}

Fig. \ref{fig:two_cir} plots the variation of the displacement and two normal stresses along the vertical symmetric line $x_{2} \in [-0.4, 0.4]$ m, when two circular inhomogeneities are aligned with a center-to-center distance of $0.225$ m. As Fig. \ref{fig:two_cir} (a) shows, a similar pattern of displacement distribution can be observed, where noticeable changes in the displacement gradient occur across the material interfaces, which has been interpreted as stiffness contrast previously. In general, when two inhomogeneities are placed close together, strong interactions between them are expected, which can significantly disturb the local fields in the neighborhood. However, the displacement predicted by the finite element analysis and DR-iBEM using three-order polynomial-form eigen-fields agree well. 

In contrast, Figs. \ref{fig:two_cir} (b) and (c) indicate that greater discrepancies can be observed between the FEM results and DR-iBEM with uniform eigen-fields. As previously discussed in Fig. \ref{fig:single_cir} (b), even for a single circular inhomogeneity, the DR-iBEM with uniform eigen-fields has exhibited certain discrepancies near the interfaces between the inhomogeneity and the matrix. Under the equivalent conditions in \maeqref{eq:consist_cond}, the eigen-fields depend on the constitutive material contrasts. Hence, if the actual elastic fields show more pronounced spatial variation, greater discrepancies between the FEM and DR-iBEM using uniform eigen-fields can be expected. Thus, the normal stresses $\sigma_{11}$ predicted by the DR-iBEM using uniform eigen-fields and the FEM show noticeable differences at interfaces between the inhomogeneities and the matrix, while their distribution trends are similar. These discrepancies become less pronounced away from the inhomogeneities, as the influence of localized eigen-field approximation errors on the observed stresses is reduced through the integral representation. At the same time, the linear and quadratic eigen-fields significantly improve the accuracy of predicting the local stresses, while the higher-order polynomials have relatively limited effects on the displacement fields. Overall, these comparisons demonstrate that the DR-iBEM algorithm can capture the deformation and stress variations in particulate composites.

\subsection{Numerical validation using square-element discretization}

\begin{figure}
    \centering
    \includegraphics[width=0.7\linewidth]{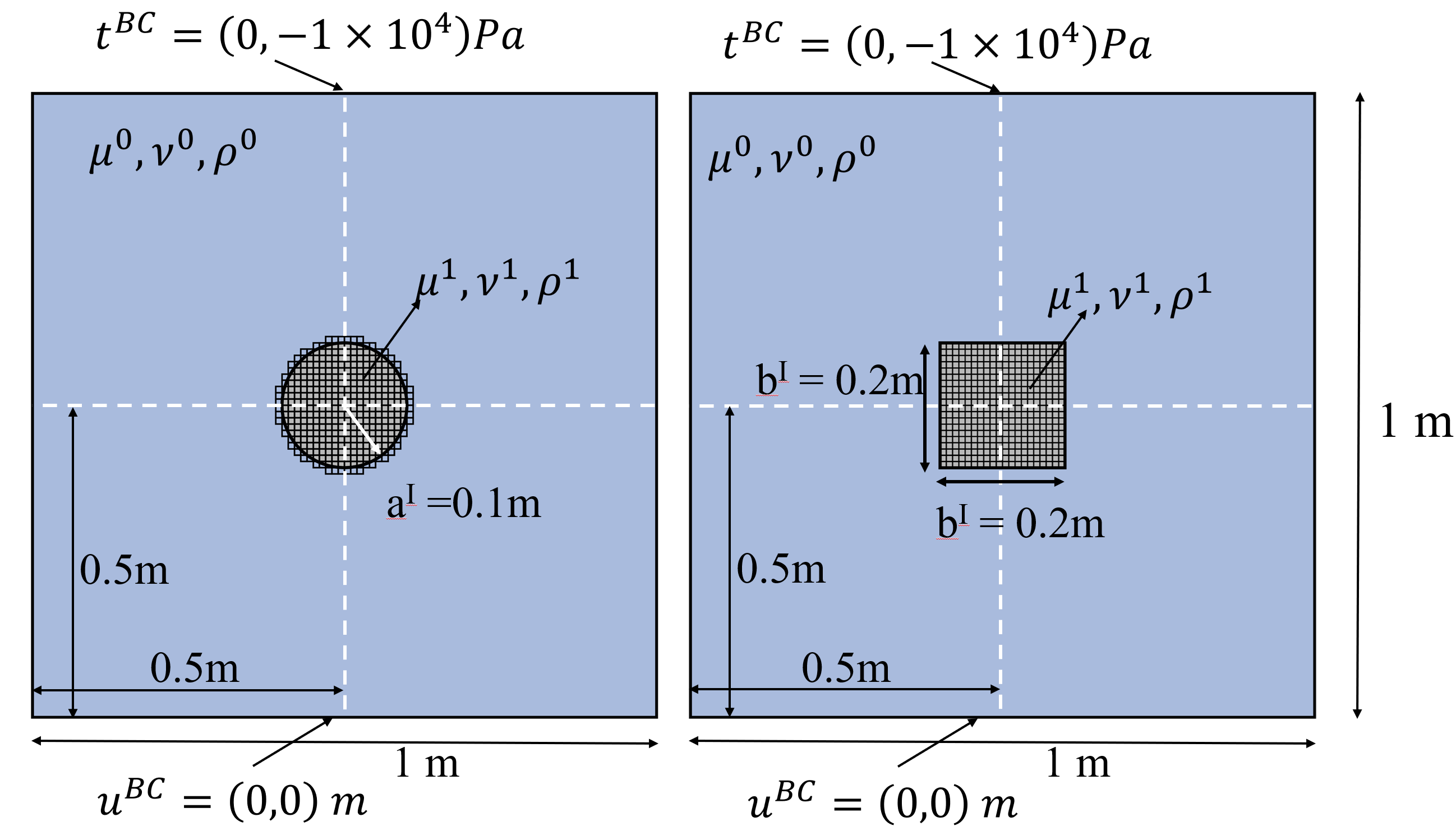}
    \caption{The boundary conditions and the excitation frequency of the specimen is retained from Fig. \ref{fig:Circular example}. Two configurations are considered: (a) A circular inhomogeneity with radius $0.1$ m; (b) a square inclusion with dimensions $0.2 \times 0.2$ m represented by square elements of different sizes $0.02, 0.01, 0.0057$ m. }
    \label{fig:Circular example-2}
\end{figure}

The previous subsection validates the DR-iBEM algorithm against the finite element analysis on circular inhomogeneities, and this subsection aims to provide further verification on its applicability in more general geometries. As previously mentioned in \masecref{sec:bvp}, the inhomogeneities can be discretized into multiple square sub-elements with uniform eigen-fields, and thus the spatial variation of the actual eigen-field can be approximated. As Fig. \ref{fig:Circular example-2} indicates, the boundary conditions and material properties of the specimen remain the same, and two configurations are considered: (a) the circular inhomogeneity with radius $0.1$ m is represented by multiple small square elements; and (b) the square inhomogeneity with length $0.2$ m is discretized into small square elements, and three mesh sizes $0.02, 0.01, 0.0057$ m are considered.  

For the finite element analysis, the circular inhomogeneity case utilizes $9,583$ nodes, $3,148$ elements, $0.538$ GB RAM, and $3$ s, while the square inhomogeneity case uses $7,701$ nodes, $2,500$ elements, $0.53$ GB RAM, and $2$ s. For the DR-iBEM, the boundary mesh and interior interpolation information are retained from the previous subsection. For the circular inhomogeneity case, the DR-iBEM takes $0.12, 0.52, 3.1$ GB RAM and $1.145, 6.558, 29.625$ s for element sizes $0.02, 0.01, 0.0057$, respectively. For the square inhomogeneity case, DR-iBEM uses $0.1, 0.52$, and $ 3.1$ GB RAM and $ 1.187$, $4.801$, and $ 38.596$ s for element sizes $ 0.02$, $0.01$, and $ 0.0057$, respectively. It can be observed that the proposed DR-iBEM exhibits lower computational time and memory consumption than FEM when relatively coarse square elements are employed. However, as the element size decreases, the computational cost of the DR-iBEM increases considerably and eventually exceeds that of FEM. This behavior is due to the increasing number of eigen-field degrees of freedom and the associated dense coefficient matrices. However, the square-element discretization offers a flexible approach for simulating inhomogeneities with different geometries.

\begin{figure}
    \centering
    \includegraphics[width=1.0\linewidth]{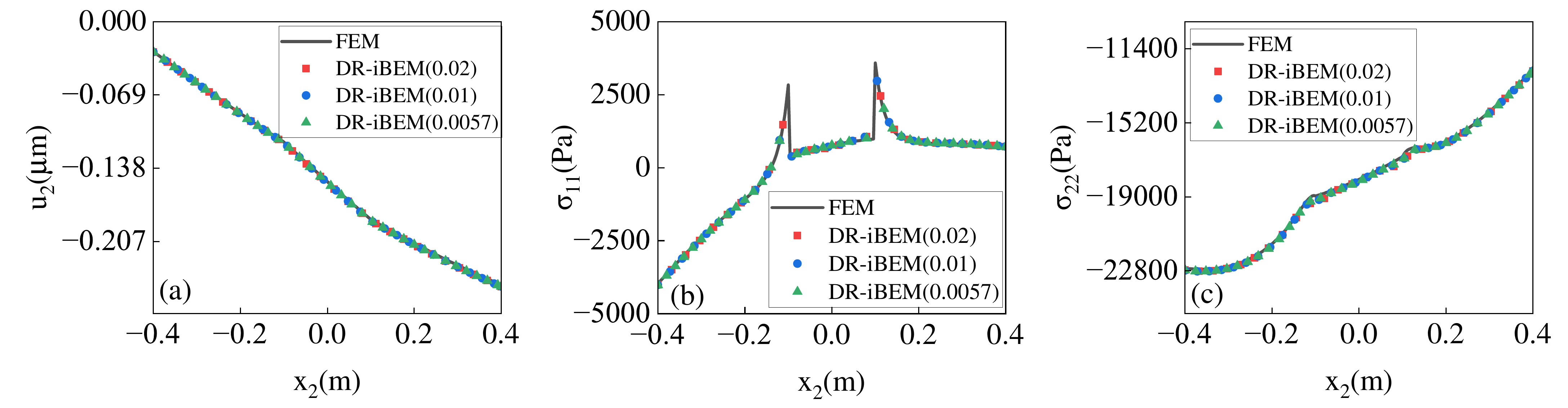}
    \caption{Comparison and variation of the elastic fields along the vertical symmetric line $x_{2} \in [-0.4, 0.4]$ m, (a) $u_{2}$, (b) $\sigma_{11}$, and (c) $\sigma_{22}$ induced by a circular inhomogeneity approximated by square elements using three element sizes $0.02, 0.01, 0.0057$ m.}
    \label{fig:single_cir_s}
\end{figure}

Fig. \ref{fig:single_cir_s} plots the variation of the local elastic fields along the vertical symmetry line $x_{2} \in [-0.4, 0.4]$ m, where the circular inhomogeneity is approximated using square elements of three different sizes. Note that the square elements provide an approximate representation of the circular geometry, resulting in geometric discrepancies along the interface between the inhomogeneity and the matrix, as illustrated in Fig. \ref{fig:Circular example-2}(a). These geometric discrepancies may introduce additional numerical errors, in particular along the boundary of the inhomogeneity. As shown in Fig. \ref{fig:single_cir_s}(a), the displacement distributions predicted by the DR-iBEM using all three element sizes exhibit excellent agreement with the reference FEM solution, indicating that the displacement field is relatively insensitive to the geometric approximation.
 
In general, reducing the element size improves both the geometric representation of the circular inhomogeneity and the spatial resolution of the eigen-fields, leading to more accurate predictions of the local elastic fields. This observation is further supported by the normal stress distributions $\sigma_{11}$ and $\sigma_{22}$ shown in Figs. \ref{fig:single_cir_s}(b) and (c), respectively. Specifically, although the DR-iBEM and FEM results agree well at most observation points, noticeable discrepancies appear at the interfaces between the inhomogeneity and the matrix. These discrepancies stem primarily from the geometric differences between the square-element approximation and the actual circular inhomogeneity, along with the limited resolution of the local eigen-fields. This is substantially different from the previous comparison in Fig. \ref{fig:single_cir}, in which the closed-form Eshelby's tensor for circular inhomogeneities is employed. Moreover, as the mesh is refined, results from element sizes of 0.01 m and 0.0057 m show improved agreement with the FEM solutions, though minor discrepancies remain near the interfaces. Overall, the results show that the proposed DR-iBEM can accurately predict local elastic fields using square-element discretization, with accuracy improving with mesh refinement.

\begin{figure}
    \centering
    \includegraphics[width=1.0\linewidth]{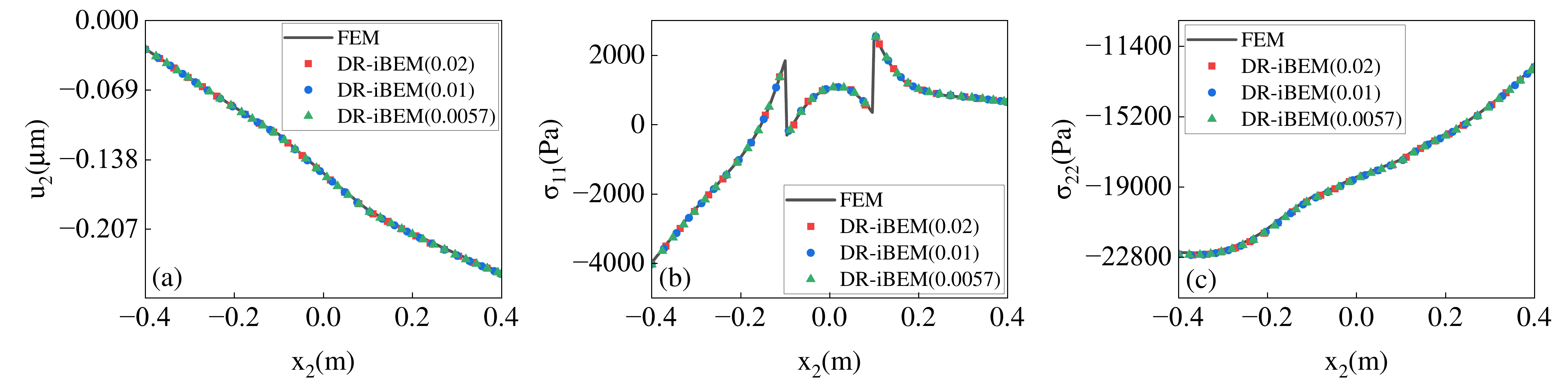}
    \caption{Comparison and variation of the elastic fields along the vertical symmetric line $x_{2} \in [-0.4, 0.4]$ m, (a) $u_{2}$, (b) $\sigma_{11}$, and (c) $\sigma_{22}$ induced by a square inhomogeneity represented by square elements using three element sizes $0.02, 0.01, 0.0057$ m.}
    \label{fig:single_squ}
\end{figure}

Fig. \ref{fig:single_squ} plots the variation of the local elastic fields along the vertical symmetry line $x_{2} \in [-0.4, 0.4]$ m, where the square inhomogeneity is discretized into square sub-elements. Unlike the previous case in Fig. \ref{fig:Circular example-2} (a), the square inhomogeneity can be exactly represented by sub-elements, and there are no inconsistent geometric features. As Fig. \ref{fig:single_squ} (a) shows, the displacement distributions predicted by the DR-iBEM using all three element sizes exhibit excellent agreement with the reference FEM solution, indicating that an element size of 0.02 m is sufficient to describe the displacement field accurately. Subsequently, Figs. \ref{fig:single_squ} (b) and (c) plot the variation of normal stresses, respectively. Because stresses depend on spatial gradients of displacement, they are generally more sensitive to local approximation errors than the displacement itself. In particular, although the displacement distribution appears nearly linear within the inhomogeneity along the observation line, the stress distributions show noticeable spatial variations, highlighting the importance of accurately resolving the local elastic fields. Comparing Figs. \ref{fig:single_squ}(b) and (c) with Figs. \ref{fig:single_cir_s}(b) and (c), it is evident that the stress distributions are significantly influenced by the geometry of the inhomogeneity. Since the local stress variations induced by the square inhomogeneity can be accurately reproduced by the DR-iBEM even with an element size of 0.02 m, the discrepancies observed in Figs. \ref{fig:single_cir_s}(b) and (c) are likely to be associated with the geometric approximation errors. In addition, when the element size is reduced, the DR-iBEM results gradually converge to FEM predictions.

Finally, it should be emphasized that the square inhomogeneities contain sharp corners, and the local stress may become singular. Because the observation path does not pass through these corners, the above comparisons for the square inhomogeneity only examine the regular stresses. In addition, the subsequent homogenization procedure relies on spatially averaged local fields rather than exact pointwise stresses at the corners. Hence, this comparison provides meaningful validation of the DR-iBEM for dynamic homogenization analysis. 

\section{The Fourier-series-based homogenization method using eigenstrain and eigen-body-force, and theoretical equivalence}
\label{sec:fourier_der}

\subsection{Fourier representation of fluctuation elastodynamic fields}
The derivation process follows directly \cite{Srivastava2011} with two different polarization fields. It should be noted that the expressions for the third-order Fourier tensors $\Theta_{pij}$ and $\Psi_{ijp}$ in Eqs. (A 3) and (A 5) of \cite{Srivastava2011} contain an extra factor of $1/2$. The derivation shows that the factor should be $-\omega$ instead of $-\omega / 2$. Because the derivation process is similar, only necessary steps are included herein. Based on the de-phased definition in \maeqref{eq:disp_decom}, the de-phased constitutive relations can be expressed through displacement and two eigen-fields, 

\begin{equation}
    \hat{\sigma}_{ij}(\textbf{x}) = C^C_{ijkl} \left(i \zeta_l + \frac{\partial}{\partial x_l} \right) \hat{u}_{k}(\textbf{x}) - C^C_{ijkl}\hat{\varepsilon}_{kl}^*(\textbf{x}), \quad \hat{p}_i(\textbf{x}) = -i \omega \rho^C \hat{u}_i + i \omega \hat{f}_i^* 
    \label{eq:dep_cons}
\end{equation}
which differs from Eq. (2.5) in \cite{Srivastava2011} because eigenstrain and eigen-body-force are used instead of eigenstress and eigenvelocity. Because the composite specimen is periodic and under Bloch boundary conditions, the elastodynamic fields can be written in terms of Fourier series, such as the displacement, 

\begin{equation}
\begin{aligned}
    & \hat{u}_i(\textbf{x}) = \langle u_i \rangle + \hat{u}_i^p(\textbf{x}) = \breve{u}_i(\textbf{0}) + \sum_{\bm{\eta} \neq \textbf{0}} \breve{u}_i(\bm{\eta}) \exp[i \bm{\eta} \cdot \textbf{x}] \\
    & \breve{u}_i(\bm{\eta}) = \frac{1}{A_{\mathcal{D}}} \int_{\mathcal{D}} \exp[-i \bm{\eta} \cdot \textbf{x}] \hat{u}_i (\textbf{x}) \thinspace d\textbf{x}, \quad \bm{\eta} = \left( \frac{2 \pi m_1}{L_1}, \frac{2 \pi m_2}{L_2} \right), \quad m_1, m_2 \in \mathbb{Z}
\end{aligned}
    \label{eq:fourier_series}
\end{equation}
where the accent $\breve{(.)}$ denotes the Fourier coefficient; the de-phased average displacement $\langle u_i \rangle = \breve{u}_i(\textbf{0})$, when the Fourier reciprocal-lattice vector is nil, which corresponds to the zero Fourier mode. Substituting Eq. (\ref{eq:dep_cons}) into the governing equation in \maeqref{eq:motion_harmonic} provides, 

\begin{equation}
    C^C_{ijkl} \left( i \zeta_j + \frac{\partial}{\partial x_j} \right) \left( i \zeta_l + \frac{\partial}{\partial x_l} \right) \hat{u}_{k}(\textbf{x}) + \rho^C \omega^2 \hat{u}_i(\textbf{x}) = \omega^2 \hat{f}_{i}^*(\textbf{x}) + C^C_{ijkl} \left( i \zeta_j + \frac{\partial}{\partial x_j} \right) \hat{\varepsilon}_{kl}^*(\textbf{x})
    \label{eq:elastic_fluc}
\end{equation}
Subsequently, the fluctuation part can be expressed in terms of Fourier series as Eq. (\ref{eq:fourier_series}), therefore, the left-hand side of Eq. (\ref{eq:elastic_fluc}) can be further expressed as, 

\begin{small}
\begin{equation}
    \begin{split}
     C^C_{ijkl} \left( i \zeta_j + \frac{\partial}{\partial x_j} \right) \left( i \zeta_l + \frac{\partial}{\partial x_l} \right) \hat{u}_{k}(\textbf{x}) + \rho^C \omega^2 \hat{u}_i(\textbf{x})  
     = \sum_{\bm{\eta}} \left[ \rho^C \omega^2 \delta_{ik} - C^C_{ijkl} (\zeta_j + \eta_j) (\zeta_l + \eta_l) \right] \breve{u}_k(\bm{\eta}) \exp[i \bm{\eta} \cdot \textbf{x}]
    \end{split}
    \label{eq:elastic_fluc_sim}
\end{equation}
\end{small}
and the right-hand side of Eq. (\ref{eq:elastic_fluc}) can be written as, 

\begin{equation}
    \omega^2 \hat{f}_{i}^*(\textbf{x}) + C^C_{ijkl} \left( i \zeta_j + \frac{\partial}{\partial x_j} \right) \hat{\varepsilon}_{kl}^*(\textbf{x}) = \sum_{\bm{\eta}} \left[ \omega^2 \breve{f}_{i}^*(\bm{\eta}) + i C^C_{ijkl} (\zeta_j + \eta_j) \breve{\varepsilon}^*_{kl} (\bm{\eta}) \right] \exp[i \bm{\eta} \cdot \textbf{x}]
    \label{eq:elastic_fluc_sim_2}
\end{equation}
where the de-phased eigen-body-force $\hat{f}_{i}^*(\textbf{x}) = \sum_{\bm{\eta}} \breve{f}_i^*(\bm{\eta}) \exp[i \bm{\eta} \cdot \textbf{x}]$ and de-phased eigenstrain $\hat{\varepsilon}_{kl}^*(\textbf{x}) = \sum_{\bm{\eta}} \breve{\varepsilon}_{kl}^*(\bm{\eta}) \exp[i \bm{\eta} \cdot \textbf{x}]$ are expressed in terms of Fourier series. Equating Eqs. (\ref{eq:elastic_fluc_sim}) and (\ref{eq:elastic_fluc_sim_2}) at each reciprocal-lattice vector gives, 

\begin{equation}
    \left[ \rho^C \omega^2 \delta_{ik} - C^C_{ijkl} (\zeta_j + \eta_j) (\zeta_l + \eta_l) \right] \breve{u}_k(\bm{\eta}) = \omega^2 \breve{f}_{i}^*(\bm{\eta}) + i C^C_{ijkl} (\zeta_j + \eta_j) \breve{\varepsilon}^*_{kl} (\bm{\eta})
    \label{eq:fluc_eqn}
\end{equation}

Hence, the fluctuation part of de-phased displacement and strain can be defined in a similar form as Eq. (2.16) in \cite{Srivastava2011}. Formally, the de-phased displacement and strain can be expressed as follows, 

\begin{equation}
\begin{aligned}
    \hat{u}_i(\textbf{x}) = \langle u_i \rangle + \sum_{\bm{\eta} \neq \textbf{0}} \left[ \mathcal{F}_{im}(\bm{\zeta}, \bm{\eta}) \breve{f}_{m}^*(\bm{\eta}) + \mathcal{M}_{imn}(\bm{\zeta}, \bm{\eta}) \breve{\varepsilon}^*_{mn}(\bm{\eta}) \right] \exp[i \bm{\eta} \cdot \textbf{x}] \\
    \hat{\varepsilon}_{ij}(\textbf{x}) =\langle \varepsilon_{ij} \rangle + \sum_{\bm{\eta} \neq \textbf{0}} \left[ \mathcal{N}_{ijm}(\bm{\zeta}, \bm{\eta}) \breve{f}_{m}^*(\bm{\eta}) + \mathcal{T}_{ijmn}(\bm{\zeta}, \bm{\eta}) \breve{\varepsilon}_{mn}^*(\bm{\eta}) \right] \exp[i \bm{\eta} \cdot \textbf{x}]
\end{aligned}
    \label{eq:fluc_ds}
\end{equation}
Let $\mathcal{D}_{ik}(\bm{\zeta}, \bm{\eta}) = \rho^C \omega^2 \delta_{ik} - C^C_{ijkl} (\zeta_j + \eta_j) (\zeta_l + \eta_l)$, the Fourier series operator can be defined as,

\begin{equation}
    \begin{aligned}
    \mathcal{F}_{im}(\bm{\zeta}, \bm{\eta}) & = \omega^2 \left(\mathcal{D}_{mi}(\bm{\zeta}, \bm{\eta}) \right)^{-1},  \quad \mathcal{M}_{imn}(\bm{\zeta}, \bm{\eta}) = i \left(\mathcal{D}_{ki}(\bm{\zeta}, \bm{\eta}) \right)^{-1} C^C_{ktmn} (\zeta_t + \eta_t) \\
    \mathcal{N}_{ijm}(\bm{\zeta}, \bm{\eta}) & = \frac{i}{2} \left[ \mathcal{F}_{im} (\zeta_j + \eta_j) + \mathcal{F}_{jm}(\zeta_i + \eta_i) \right],  \quad \mathcal{T}_{ijmn}(\bm{\zeta}, \bm{\eta}) = \frac{i}{2} \left[ \mathcal{M}_{imn} (\zeta_j + \eta_j) + \mathcal{M}_{jmn}(\zeta_i + \eta_i) \right]
    \end{aligned}
    \label{eq:four_tensors}
\end{equation}

\subsection{The eigen-field response matrix}
This appendix subsection utilizes the previously derived de-phased fluctuation local fields and establishes the relation between the eigen-fields and macroscopic elastodynamic inputs, namely the eigen-field response matrix. Once the eigen-field response matrix is acquired, the effective constitutive properties can be determined using the macroscopic (averaged) relations in \maeqref{eq:avg_cons}. The unit-cell inhomogeneities are partitioned into $N_I$ subdomains, within which the de-phased eigen-fields are approximated as piecewise constant. Unlike the piecewise uniform approximation in physical space adopted in the DR-iBEM formulation, the present approximation is applied to the de-phased eigen-fields. 

The subdomain spatial averages of fluctuation displacement and strain can be obtained by averaging Eq. (\ref{eq:fluc_ds}) over the corresponding subdomain $\Omega^I$, 

\begin{equation}
    \begin{aligned}
    \hat{u}_i^{p, I} & = \frac{1}{A_{\Omega^I}} \int_{\Omega^I} \hat{u}^p_{i} \thinspace d\textbf{x} = \sum_{\bm{\eta} \neq \textbf{0}} g^I(\bm{\eta}) \left[ \mathcal{F}_{im}(\bm{\zeta}, \bm{\eta}) \breve{f}_{m}^*(\bm{\eta}) + \mathcal{M}_{imn}(\bm{\zeta}, \bm{\eta}) \breve{\varepsilon}^*_{mn}(\bm{\eta}) \right] \\ 
    \hat{\varepsilon}_{ij}^{p, I} & = \frac{1}{A_{\Omega^I}} \int_{\Omega^I} \hat{\varepsilon}_{ij}^p \thinspace d\textbf{x} = \sum_{\bm{\eta} \neq \textbf{0}} g^I(\bm{\eta}) \left[ \mathcal{N}_{ijm}(\bm{\zeta}, \bm{\eta}) \breve{f}_{m}^*(\bm{\eta}) + \mathcal{T}_{ijmn}(\bm{\zeta}, \bm{\eta}) \breve{\varepsilon}_{mn}^*(\bm{\eta}) \right]
    \end{aligned}
    \label{eq:fluctuation_part}
\end{equation}
where $\hat{u}_i^{p, I}$ and $\hat{\varepsilon}_{ij}^{p, I}$ refer to spatial average of the fluctuation part of the de-phased displacement and strain over the $I^\text{th}$ subdomain; $g^{I}(\bm{\eta}) = \frac{1}{A_{\Omega^I}} \int_{\Omega^I} \exp[i \bm{\eta} \cdot \textbf{x}] \thinspace d\textbf{x}$ \cite{Srivastava2011}. The de-phased eigen-fields are expressed in terms of Fourier series, 

\begin{equation}
    \begin{aligned}
    \breve{f}_i^*(\bm{\eta}) & = \frac{1}{A_{\mathcal{D}}} \int_{\mathcal{D}} \hat{f}_i^*(\textbf{x}) \exp[-i \bm{\eta} \cdot \textbf{x}] \thinspace d\textbf{x} = \sum_{I=1}^{N_I} \frac{A_{\Omega^I}}{A_{\mathcal{D}}} g^I(-\bm{\eta}) \hat{f}^{I*}_{i} \\
    \breve{\varepsilon}_{ij}^*(\bm{\eta}) & = \frac{1}{A_{\mathcal{D}}} \int_{\mathcal{D}} \hat{\varepsilon}_{ij}^*(\textbf{x}) \exp[-i \bm{\eta} \cdot \textbf{x}] \thinspace d\textbf{x} = \sum_{I=1}^{N_I} \frac{A_{\Omega^I}}{A_{\mathcal{D}}} g^I(-\bm{\eta}) \hat{\varepsilon}^{I*}_{ij}
    \end{aligned}
    \label{eq:fourier_eigen}
\end{equation}
in which $\hat{f}_i^{I*}$ and $\hat{\varepsilon}_{ij}^{I*}$ are de-phased eigen-body-force and eigenstrain of the $I^\text{th}$ subdomain, respectively. Substituting Eq. (\ref{eq:fourier_eigen}) into Eq. (\ref{eq:fluctuation_part}), the spatial average of the fluctuating displacement and strain can be expressed in terms of de-phased eigen-fields over all subdomains, 

\begin{equation}
\begin{aligned}
    \hat{u}_{i}^{p, I} = \sum_{\bm{\eta} \neq 0} \left[ g^{I}(\bm{\eta}) \mathcal{F}_{im}(\bm{\zeta}, \bm{\eta}) \sum_{J=1}^{N_I} \left[ \frac{A_{\Omega^J}}{A_{\mathcal{D}}} g^{J}(-\bm{\eta}) \hat{f}_{m}^{J*} \right] + g^{I}(\bm{\eta}) \mathcal{M}_{imn}(\bm{\zeta}, \bm{\eta}) \sum_{J=1}^{N_I} \left[ \frac{A_{\Omega^J}}{A_{\mathcal{D}}} g^{J}(-\bm{\eta}) \hat{\varepsilon}_{mn}^{J*} \right] \right] \\
    \hat{\varepsilon}_{ij}^{p, I} = \sum_{\bm{\eta} \neq 0} \left[ g^{I}(\bm{\eta}) \mathcal{N}_{ijm}(\bm{\zeta}, \bm{\eta}) \sum_{J=1}^{N_I} \left[ \frac{A_{\Omega^J}}{A_{\mathcal{D}}}g^{J}(-\bm{\eta}) \hat{f}_{m}^{J*} \right] + g^{I}(\bm{\eta}) \mathcal{T}_{ijmn}(\bm{\zeta}, \bm{\eta}) \sum_{J=1}^{N_I} \left[ \frac{A_{\Omega^J}}{A_{\mathcal{D}}}g^{J}(-\bm{\eta}) \hat{\varepsilon}_{mn}^{J*} \right] \right]
\end{aligned}
    \label{eq:fluctuate_final}
\end{equation}

When piecewise constant eigen-fields are applied, the elastodynamic local fields can be inversely expressed by eigen-fields using the equivalent conditions in Eqs. (\ref{eq:consist_cond}) and (\ref{eq:ds_eigen_fluc}) of the Main Text as, 

\begin{small}
\begin{equation}
\begin{aligned}
    \langle u_i \rangle & = (\Delta \rho_{ij}^I)^{-1} \hat{f}_j^{I*} - \sum_{\bm{\eta} \neq 0} \left[ g^{I}(\bm{\eta}) \mathcal{F}_{im}(\bm{\zeta}, \bm{\eta}) \sum_{J=1}^{N_I} \left[ \frac{A_{\Omega^J}}{A_{\mathcal{D}}} g^{J}(-\bm{\eta}) \hat{f}_{m}^{J*} \right] + g^{I}(\bm{\eta}) \mathcal{M}_{imn}(\bm{\zeta}, \bm{\eta}) \sum_{J=1}^{N_I} \left[ \frac{A_{\Omega^J}}{A_{\mathcal{D}}} g^{J}(-\bm{\eta}) \hat{\varepsilon}_{mn}^{J*} \right] \right] \\
    \langle \varepsilon_{ij} \rangle & = (\Delta C^I_{ijkl})^{-1} C^C_{klmn} \hat{\varepsilon}_{mn}^{I*} - \sum_{\bm{\eta} \neq 0} \left[ g^{I}(\bm{\eta}) \mathcal{N}_{ijm}(\bm{\zeta}, \bm{\eta}) \sum_{J=1}^{N_I} \left[ \frac{A_{\Omega^J}}{A_{\mathcal{D}}}g^{J}(-\bm{\eta}) \hat{f}_{m}^{J*} \right] + g^{I}(\bm{\eta}) \mathcal{T}_{ijmn}(\bm{\zeta}, \bm{\eta}) \sum_{J=1}^{N_I} \left[ \frac{A_{\Omega^J}}{A_{\mathcal{D}}}g^{J}(-\bm{\eta}) \hat{\varepsilon}_{mn}^{J*} \right] \right]
\end{aligned}
    \label{eq:loc_inverse}
\end{equation}
\end{small}
where Eq. (\ref{eq:loc_inverse}) is constructed within the $I^\text{th}$ subdomain and relates the macroscopic elastodynamic inputs to the eigen-fields. Repeating this process and assembling the equations over all subdomains yields a global linear system from which the eigen-field response operator can be determined. Subsequently, the linear mapping from macroscopic inputs and de-phased average eigen-fields can be established through averaging such relations over the entire specimen. For clarity, the matrix construction is summarized below.

\begin{equation}
    \underbrace{\begin{bmatrix} \bm{\Delta} \bm{\rho} - \bm{\mathcal{F}}(\bm{\zeta}) & - \bm{\mathcal{M}}(\bm{\zeta}) \\ - \bm{\mathcal{N}}(\bm{\zeta}) & \bm{\Delta} \bm{C} - \bm{\mathcal{T}}(\bm{\zeta}) \end{bmatrix}}_{\bm{\mathcal{J}}_{\text{eig}}(\bm{\zeta})} \underbrace{\begin{bmatrix} \hat{\bm{f}}^* \\ \hat{\bm{\varepsilon}}^* \end{bmatrix}}_{\bm{\mathcal{X}}_{\text{eig}}} = \underbrace{\begin{bmatrix} \begin{bmatrix} \textbf{I}^{(2)} \\ \vdots \\ \textbf{I}^{(2)} \end{bmatrix} & \textbf{0}^{(2 N_I) \times 3} \\ \textbf{0}^{(3 N_I) \times 2} & \begin{bmatrix} \textbf{I}^{(3)} \\ \vdots \\ \textbf{I}^{(3)} \end{bmatrix} \end{bmatrix}}_{\bm{\mathcal{I}}_{\text{eig}}} \underbrace{\begin{bmatrix} \langle u_1 \rangle \\ \langle u_2 \rangle \\ \langle \varepsilon_{11} \rangle \\ \langle \varepsilon_{22} \rangle \\ \langle \varepsilon_{12} \rangle \end{bmatrix}}_{\hat{\textbf{U}}}
    \label{eq:glo_fourier}
\end{equation}
where $\bm{\mathcal{J}}_{\text{eig}}$ denotes the global coefficient matrix based on equivalent conditions, which is constructed within each subdomain; $\bm{\mathcal{X}}_{\text{eig}}$ is the vector collecting de-phased eigen-fields over each subdomain. Specifically, $\hat{\bm{f}}^* = \begin{bmatrix} \hat{f}_i^{1*} & \cdots & \hat{f}_i^{N_I*} \end{bmatrix}^T$ and $\hat{\bm{\varepsilon}}^* = \begin{bmatrix} \hat{\varepsilon}_{ij}^{1*} & \cdots & \hat{\varepsilon}_{ij}^{N_I*} \end{bmatrix}^T$ are the vectors of two eigen-fields. The two diagonal material contrasts matrices are denoted as $ \bm{\Delta} \bm{\rho} = \text{diag} \begin{bmatrix} (\Delta \bm{\rho}^1)^{-1} & \cdots & (\Delta \bm{\rho}^{N_I})^{-1} \end{bmatrix}$ and $\bm{\Delta C} = \text{diag} \begin{bmatrix} (\Delta \bm{C}^1)^{-1}:\bm{C}^C & \cdots & (\Delta \bm{C}^{N_I})^{-1}:\bm{C}^C \end{bmatrix}$. Multiplying both sides with the inverse coefficient matrix $\bm{\mathcal{J}}_\text{eig}^{-1}$, the eigen-field response operator can be determined formally, 

\begin{equation}
    \bm{\mathcal{X}}_{\text{eig}} = \bm{\mathcal{J}}_{\text{eig}}^{-1} \bm{\mathcal{I}}_{\text{eig}} \hat{\textbf{U}} 
    \label{eq:eigen_response}
\end{equation}
in which $\bm{\mathcal{J}}_{\text{eig}}^{-1} \bm{\mathcal{I}}_{\text{eig}}$ is the eigen-field response operator that relates macroscopic elastodynamic inputs to eigen-fields. It should be emphasized that, without residual fields, the de-phased average displacements and strains are constrained by the Bloch kinematic relations. Hence, Eq. (\ref{eq:eigen_response}) represents a formal extension to five independent macroscopic inputs, instead of five independent physical Bloch states. Subsequently, following a similar procedure in Eqs. (\ref{eq:lin_map}) - (\ref{eq:effec_detail}) of the Main Text, the effective constitutive operator can be determined. 

\subsection{Fourier-series-based homogenization and theoretical equivalence}
\label{sec:Fourier_proof}

The Fourier-series-based homogenization approach for elastodynamics was developed by Nemat-Nasser and colleagues \cite{NematNasser2011, Srivastava2011} based on the polarization method. In particular, the authors utilized eigenstress and eigenvelocity to simulate material mismatches in compliance and mass density, respectively. It should be emphasized that the present study does not aim to introduce a new Fourier-based homogenization method. Still, the pioneering works provide the theoretical foundation for examining the equivalence between the proposed homogenization and the conventional residual-source-driven formulation. To clarify this connection, this paper derives the Fourier coefficient operators using eigen-body-force and eigenstrain instead of the original eigenstress and eigenvelocity fields.  Spatially uniform de-phased auxiliary residual fields are introduced to allow the averaged displacement and mechanical strain to be treated as independent macroscopic variables, and the resulting effective constitutive relations are compared with those without residual fields.  

Srivastava and Nemat-Nasser \cite{Srivastava2011} stated in the introduction that ``Our method (which uses a comparison medium) directly yields these `unique' parameters'', which implies that the extracted properties should be consistent with the generalized Willis framework. Although their formulation directly evaluates these coefficients, to the best of our knowledge, they did not explicitly prove or demonstrate equivalence between the resulting constitutive operator and the independently driven residual-field formulation. 

The elastodynamic quantities in \maeqref{eq:elastic_fluc_re} can be decomposed into the averaged and fluctuation parts, which can be further expressed in terms of Fourier series, as indicated in Eq. (\ref{eq:fourier_series}). Accordingly, both sides of \maeqref{eq:elastic_fluc_re} are expanded in Fourier series. Specifically, the expansion of the left-hand side of \maeqref{eq:elastic_fluc_re} shows, 

\begin{small}
\begin{equation}
    \begin{split}
     C^C_{ijkl} \left( i \zeta_j + \frac{\partial}{\partial x_j} \right) \left( i \zeta_l + \frac{\partial}{\partial x_l} \right) \hat{u}_{k}(\textbf{x}) + \rho^C \omega^2 \hat{u}_i(\textbf{x})  
     = \sum_{\bm{\eta}} \left[ \rho^C \omega^2 \delta_{ik} - C^C_{ijkl} (\zeta_j + \eta_j) (\zeta_l + \eta_l) \right] \breve{u}_k(\bm{\eta}) \exp[i \bm{\eta} \cdot \textbf{x}]
    \end{split}
    \label{eq:elastic_fluc_sim_re}
\end{equation}
\end{small}
which is identical to Eq. (\ref{eq:elastic_fluc_sim}) without the residual fields; and the symbol $\breve{(.)}$ refers to quantities expressed in the Fourier series, such as $\hat{u}_i(\textbf{x}) = \sum_{\bm{\eta}} \breve{u}_i(\bm{\eta}) \exp[i \bm{\eta} \cdot \textbf{x}]$. Following a similar procedure, the expansion of the right-hand side of \maeqref{eq:elastic_fluc_re} becomes, 

\begin{equation}
\begin{split}
    \omega^2 \hat{f}_{i}^*(\textbf{x}) + C^C_{ijkl} \left( i \zeta_j + \frac{\partial}{\partial x_j} \right) \hat{\varepsilon}_{kl}^*(\textbf{x})+ i\zeta_j C_{ijkl}^{C}\hat{\varepsilon}_{kl}^{R} - \hat{f}_i^0 & = \sum_{\bm{\eta}} \Big\{ \left[ \omega^2 \breve{f}_{i}^*(\bm{\eta}) + i C^C_{ijkl} (\zeta_j + \eta_j) \breve{\varepsilon}^*_{kl} (\bm{\eta}) \right] \\ 
    & \quad + \delta(\bm{\eta}, \textbf{0}) \left[ i \zeta_j C^C_{ijkl} \hat{\varepsilon}^R_{kl} - \hat{f}^0_{i} \right] \Big\} \exp[i \bm{\eta} \cdot \textbf{x}]
\end{split}
    \label{eq:elastic_fluc_sim_re_2}
\end{equation}
where $\delta(\bm{\eta}, \textbf{0}) = 1$ for $\bm{\eta} = \textbf{0}$, otherwise, it is zero. Comparing Eq. (\ref{eq:elastic_fluc_sim_2}) to Eq. (\ref{eq:elastic_fluc_sim_re_2}), the difference lies in the auxiliary sources. When $\bm{\eta} \neq \textbf{0}$, the last term (residual fields) vanishes for fluctuation part, and this feature arises from the spatially uniform de-phased residual fields. Hence, Eq. (\ref{eq:elastic_fluc_sim_re_2}) recovers Eq. (\ref{eq:elastic_fluc_sim_2}) for nonzero reciprocal-lattice vectors. In addition, because Eq. (\ref{eq:elastic_fluc_sim_re}) is identical to Eq. (\ref{eq:elastic_fluc_sim}), the equivalence of fluctuation part shows that the fluctuation Fourier coefficient operators remain the same as Eq. (\ref{eq:four_tensors}). 

Consequently, based on Eq. (\ref{eq:fluc_ds}), the de-phased displacement and mechanical strain (subtracting the residual strain) can be incorporated into the Fourier series as, 

\begin{equation}
\begin{aligned}
    \hat{u}_i(\textbf{x}) = \langle u_i \rangle + \sum_{\bm{\eta} \neq \textbf{0}} \left[ \mathcal{F}_{im}(\bm{\zeta}, \bm{\eta}) \breve{f}_{m}^*(\bm{\eta}) + \mathcal{M}_{imn}(\bm{\zeta}, \bm{\eta}) \breve{\varepsilon}^*_{mn}(\bm{\eta}) \right] \exp[i \bm{\eta} \cdot \textbf{x}] \\
    \hat{\varepsilon}_{ij}(\textbf{x}) - \hat{\varepsilon}_{ij}^R(\textbf{x}) =\langle \varepsilon_{ij} - \varepsilon_{ij}^R \rangle + \sum_{\bm{\eta} \neq \textbf{0}} \left[ \mathcal{N}_{ijm}(\bm{\zeta}, \bm{\eta}) \breve{f}_{m}^*(\bm{\eta}) + \mathcal{T}_{ijmn}(\bm{\zeta}, \bm{\eta}) \breve{\varepsilon}_{mn}^*(\bm{\eta}) \right] \exp[i \bm{\eta} \cdot \textbf{x}]
\end{aligned}
    \label{eq:fluc_ds_re}
\end{equation}
where the variable $\hat{\varepsilon}_{ij}$ is replaced with $\hat{\varepsilon}_{ij} - \hat{\varepsilon}_{ij}^R$. Here, since $\hat{\varepsilon}_{ij}^R$ is constant over the unit cell, its de-phased average is $\hat{\varepsilon}_{ij}^R = \langle \varepsilon_{ij}^R \rangle$ and the fluctuation part $\hat{\varepsilon}_{ij}^{R, p} = 0$. Hence, the de-phased average of the mechanical strain $\langle \varepsilon_{ij} - \varepsilon_{ij}^R \rangle = \langle \varepsilon_{ij} \rangle - \hat{\varepsilon}_{ij}^R$. Based on Eq. (\ref{eq:fluctuate_final}), the spatial average of the fluctuating de-phased displacement and mechanical strain over the $I^\text{th}$ subdomain can be expressed as, 

\begin{equation}
\begin{aligned}
    \hat{u}_{i}^{p, I} = \sum_{\bm{\eta} \neq 0} \left[ g^{I}(\bm{\eta}) \mathcal{F}_{im}(\bm{\zeta}, \bm{\eta}) \sum_{J=1}^{N_I} \left[ \frac{A_{\Omega^J}}{A_{\mathcal{D}}} g^{J}(-\bm{\eta}) \hat{f}_{m}^{J*} \right] + g^{I}(\bm{\eta}) \mathcal{M}_{imn}(\bm{\zeta}, \bm{\eta}) \sum_{J=1}^{N_I} \left[ \frac{A_{\Omega^J}}{A_{\mathcal{D}}} g^{J}(-\bm{\eta}) \hat{\varepsilon}_{mn}^{J*} \right] \right] \\
    \hat{\varepsilon}_{ij}^{p, I} - \underbrace{\hat{\varepsilon}_{ij}^{R, p}}_{0} = \sum_{\bm{\eta} \neq 0} \left[ g^{I}(\bm{\eta}) \mathcal{N}_{ijm}(\bm{\zeta}, \bm{\eta}) \sum_{J=1}^{N_I} \left[ \frac{A_{\Omega^J}}{A_{\mathcal{D}}}g^{J}(-\bm{\eta}) \hat{f}_{m}^{J*} \right] + g^{I}(\bm{\eta}) \mathcal{T}_{ijmn}(\bm{\zeta}, \bm{\eta}) \sum_{J=1}^{N_I} \left[ \frac{A_{\Omega^J}}{A_{\mathcal{D}}}g^{J}(-\bm{\eta}) \hat{\varepsilon}_{mn}^{J*} \right] \right]
\end{aligned}
    \label{eq:fluctuate_final_re}
\end{equation}
where $\hat{\varepsilon}_{ij}^{R, p} = 0$ and thus its spatial average over the $I^\text{th}$ subdomain is zero. When piecewise constant eigen-fields are applied, the elastodynamic local fields can be inversely expressed by eigen-fields using the equivalent conditions. However, it should be emphasized that the introduction of residual strains modifies the equivalent conditions in \maeqref{eq:consist_cond} as, 

\begin{equation}
\begin{aligned}
    \hat{f}^{I*}_i & = (\Delta \rho_{ij}^I) \left[ \langle u_j \rangle + \hat{u}_j^{p, I} \right]
    \\ \hat{\varepsilon}_{ij}^{I*} & = (C^C_{ijkl})^{-1} (\Delta C^I_{klmn}) \left[ \langle \varepsilon_{mn} \rangle + \hat{\varepsilon}_{mn}^{p, I} - \hat{\varepsilon}_{mn}^{R} \right] = (C^C_{ijkl})^{-1} (\Delta C^I_{klmn}) \left[ \langle \varepsilon_{mn} - \varepsilon_{mn}^R \rangle + (\hat{\varepsilon}_{mn}^{p, I} - \hat{\varepsilon}_{mn}^{R, p}) \right]
    \end{aligned}
\end{equation}
Following the same procedure in Eq. (\ref{eq:loc_inverse}) and modifying the equivalent conditions for eigenstrain as above, the de-phased average displacement and mechanical strain can be expressed as,

\begin{equation}
\begin{aligned}
    \langle u_i \rangle & = (\Delta \rho_{ij}^I)^{-1} \hat{f}_j^{I*} - \sum_{\bm{\eta} \neq 0} \Bigg[ g^{I}(\bm{\eta}) \mathcal{F}_{im}(\bm{\zeta}, \bm{\eta}) \sum_{J=1}^{N_I} \left[ \frac{A_{\Omega^J}}{A_{\mathcal{D}}} g^{J}(-\bm{\eta}) \hat{f}_{m}^{J*} \right] \\
    & \qquad \quad + g^{I}(\bm{\eta}) \mathcal{M}_{imn}(\bm{\zeta}, \bm{\eta}) \sum_{J=1}^{N_I} \left[ \frac{A_{\Omega^J}}{A_{\mathcal{D}}} g^{J}(-\bm{\eta}) \hat{\varepsilon}_{mn}^{J*} \right] \Bigg] \\
    \langle \varepsilon_{ij} - \varepsilon_{ij}^R \rangle & = (\Delta C^I_{ijkl})^{-1} C^C_{klmn} \hat{\varepsilon}_{mn}^{I*} - \sum_{\bm{\eta} \neq 0} \Bigg[ g^{I}(\bm{\eta}) \mathcal{N}_{ijm}(\bm{\zeta}, \bm{\eta}) \sum_{J=1}^{N_I} \left[ \frac{A_{\Omega^J}}{A_{\mathcal{D}}}g^{J}(-\bm{\eta}) \hat{f}_{m}^{J*} \right] \\
    & \qquad \quad+ g^{I}(\bm{\eta}) \mathcal{T}_{ijmn}(\bm{\zeta}, \bm{\eta}) \sum_{J=1}^{N_I} \left[ \frac{A_{\Omega^J}}{A_{\mathcal{D}}}g^{J}(-\bm{\eta}) \hat{\varepsilon}_{mn}^{J*} \right] \Bigg]
\end{aligned}
    \label{eq:loc_inverse_re}
\end{equation}

Note that the two approaches (with or without residual fields) share the same fluctuation Fourier coefficients, the complete global linear system with residual fields can be constructed in the same manner as that of the case without residual fields. For clarity, the global system is demonstrated below for comparison, 

\begin{equation}
    \underbrace{\begin{bmatrix} \bm{\Delta} \bm{\rho} - \bm{\mathcal{F}}(\bm{\zeta}) & - \bm{\mathcal{M}}(\bm{\zeta}) \\ - \bm{\mathcal{N}}(\bm{\zeta}) & \bm{\Delta} \bm{C} - \bm{\mathcal{T}}(\bm{\zeta}) \end{bmatrix}}_{\bm{\mathcal{J}}_{\text{eig}}(\bm{\zeta})} \underbrace{\begin{bmatrix} \hat{\bm{f}}^* \\ \hat{\bm{\varepsilon}}^* \end{bmatrix}}_{\bm{\mathcal{X}}_{\text{eig}}} = \underbrace{\begin{bmatrix} \begin{bmatrix} \textbf{I}^{(2)} \\ \vdots \\ \textbf{I}^{(2)} \end{bmatrix} & \textbf{0}^{(2 N_I) \times 3} \\ \textbf{0}^{(3 N_I) \times 2} & \begin{bmatrix} \textbf{I}^{(3)} \\ \vdots \\ \textbf{I}^{(3)} \end{bmatrix} \end{bmatrix}}_{\bm{\mathcal{I}}_{\text{eig}}} \underbrace{\begin{bmatrix} \langle u_1 \rangle \\ \langle u_2 \rangle \\ \langle \varepsilon_{11} - \varepsilon_{11}^R \rangle \\ \langle \varepsilon_{22}- \varepsilon_{22}^R \rangle \\ \langle \varepsilon_{12} - \varepsilon_{12}^R \rangle \end{bmatrix}}_{\hat{\textbf{U}}'}
    \label{eq:glo_fourier_re}
\end{equation}
which relates the two eigen-fields within each subdomain and the generalized macroscopic elastodynamic inputs, $\hat{\textbf{U}}'$. It should be emphasized that the macroscopic inputs
here are de-phased average displacement and mechanical strain, which are different from the case without residual fields. Solving Eq. (\ref{eq:glo_fourier_re}) and Eq. (\ref{eq:glo_fourier}), the eigen-fields can be expressed in terms of macroscopic inputs as, 

\begin{equation}
\begin{aligned}
    {\bm{\mathcal{X}}}_\text{eig} & = (\bm{\mathcal{J}}_\text{eig} (\bm{\zeta}))^{-1} \bm{\mathcal{I}}_\text{eig} \hat{\textbf{U}}, \quad \text{without residual fields} \\
    {\bm{\mathcal{X}}}_\text{eig} & = (\bm{\mathcal{J}}_\text{eig} (\bm{\zeta}))^{-1} \bm{\mathcal{I}}_\text{eig} \hat{\textbf{U}}', \quad \text{with residual fields}
\end{aligned}
    \label{eq:cmp_eig}
\end{equation}

Note that the two formulations in Eq. (\ref{eq:cmp_eig}) share the same eigen-field response operator $(\bm{\mathcal{J}}_\text{eig} (\bm{\zeta}))^{-1} \bm{\mathcal{I}}_\text{eig}$, and the only difference lies in the definition of the macroscopic inputs. It should be emphasized that the equivalence of eigen-field response operator does not indicate the equivalence of eigen-fields, because they are related to different macroscopic inputs. However, it shows that they share the same linear mappings from the macroscopic inputs to the eigen-fields. Hence, the generalized eigen-field response operator, $(\bm{\mathcal{J}}_\text{eig} (\bm{\zeta}))^{-1} \bm{\mathcal{I}}_\text{eig}$, remains well-defined, even when the averaged strain and displacement are kinematically constrained under physical Bloch state without residual fields. It should be emphasized that the five components of $\hat{\textbf{U}}$ are treated as independent inputs in the construction, rather than as independently realizable quantities in a source-free Bloch state.

Consequently, the residual-source-driven formulation modifies the averaged constitutive relations in \maeqref{eq:avg_cons}, which yields the following expression, 

\begin{equation}
    \langle \sigma_{ij} \rangle = C^C_{ijkl} \langle \varepsilon_{kl} - \varepsilon_{kl}^R \rangle - C^C_{ijkl} \langle \varepsilon_{kl}^* \rangle, \quad \langle p_i \rangle = -i \omega \rho^C \langle u_i \rangle + i \omega \langle f_i^* \rangle
\end{equation}
Because the eigen-fields are determined by the same response operator in Eq. \eqref{eq:cmp_eig}, their de-phased averages are given by the same linear mappings of the corresponding macroscopic inputs. Moreover, \maeqref{eq:avg_cons} and the above equation have identical coefficient matrices when expressed in terms of $\hat{\textbf{U}}$ and $\hat{\textbf{U}}'$, respectively. Hence, the two formulations provide the same effective constitutive properties under the same comparison medium approximation. More explicitly, let $\bm{A}$ denote the area-weighted averaging matrix of the eigen-fields, the effective constitutive operator can be written as, 

\begin{equation}
    \mathcal{L}^\text{eff}(\bm{\zeta}, \omega) = \begin{bmatrix} - i\omega \rho^C \textbf{I}^{(2)} & \textbf{0} \\ \textbf{0} & \bm{C}^C   \end{bmatrix} + \begin{bmatrix} i \omega \textbf{I}^{(2)} & \textbf{0} \\ \textbf{0} & - \bm{C}^C \end{bmatrix} \bm{A} \bm{\mathcal{J}}_\text{eig}^{-1} \bm{\mathcal{I}}_\text{eig}
\end{equation}

Finally, when the reciprocal-lattice vector $\bm{\eta} = \textbf{0}$, the zero mode of \maeqref{eq:elastic_fluc_re} gives $i \zeta_j \langle \sigma_{ij} \rangle = -i \omega \langle p_i \rangle - \hat{f}^0_i$. This equation enforces the balance between the macroscopic elastodynamic responses and the body forces, which does not introduce an additional constitutive relation. Note that, in the residual-source-driven formulation, $\langle \varepsilon_{ij}-\varepsilon^R_{ij}\rangle=\frac{i}{2}(\zeta_i\langle u_j\rangle+\zeta_j\langle u_i\rangle)-\hat\varepsilon^R_{ij}$, the introduced residual strains allow the mechanical strain to be linearly independent from the de-phased average displacements. Therefore, the zero Fourier mode does not modify the effective constitutive relation, which is constructed from the fluctuation parts $\bm{\eta} \neq \textbf{0}$. In conclusion, although the macroscopic inputs differ in the two cases, the constitutive operator remains the same.

\section{Computational convergence and efficiency of the DR-iBEM and Fourier formulations in elastodynamic homogenization} \label{sec:comp_effc}

This appendix section provides the numerical convergence and computational efficiency results of the Fourier-series-based homogenization and DR-iBEM homogenization methods. The tests are performed at the zero Bloch wavenumber $\bm{\zeta} = (0, 0)$ with $f = 2000$ Hz, and all geometric settings and boundary conditions are retained from \masecref{sec:examples}. The numerical tests involve eight effective constitutive components, $\rho^\text{eff}_{11}$, $\rho^\text{eff}_{22}$, $\tilde{S}^\text{eff}_{111}$, $\tilde{S}^\text{eff}_{212}$, $C^\text{eff}_{1111}$, $C^\text{eff}_{2222}$, $C^\text{eff}_{1212}$ and $C^\text{eff}_{1122}$. For the DR-iBEM, the boundary mesh, interior interpolation points, and sampling points are the same, while the numerical convergence is examined with eigen-field discretization. For the Fourier-series-based homogenization method, both the convergence of eigen-field discretization and Fourier series truncation errors are verified. Specifically, the eigen-field are discretized over $N_I = 50, 200, 800$ uniform subdomains, and the Fourier series are truncated to $N_t = 21, 51, 101, 151, 201$, and $301$ terms in each spatial direction. Three finer eigen-field discretizations with $N_I = 1800, 3200, 5000$ are considered to assess the scalability of the DR-iBEM.

\subsection{Convergence of the Fourier-series formulation}

\begin{table}
  \centering
  \caption{Convergence of the effective constitutive components with respect
    to eigen-field discretization and Fourier-series truncation.
    The table lists the real parts of the effective density and stiffness
    components and the imaginary parts of the Willis coupling components.}
  \label{tab:conv-effective-properties}
  \small
  \setlength{\tabcolsep}{4pt}
  \begin{adjustbox}{max width=\linewidth}
    \begin{tabular}{@{}rrrrrrrrrr@{}}
      \toprule
      & & \multicolumn{2}{c}{$(10^3\,\mathrm{kg\,m^{-3}})$}
        & \multicolumn{2}{c}{$(10^5\,\mathrm{kg\,m^{-2}\,s^{-1}})$}
        & \multicolumn{4}{c}{$(10^9\,\mathrm{Pa})$} \\
      \cmidrule(lr){3-4}
      \cmidrule(lr){5-6}
      \cmidrule(lr){7-10}
      $N_I$ & $N_t$
        & $\mathrm{Re}(\rho^{\mathrm{eff}}_{11})$
        & $\mathrm{Re}(\rho^{\mathrm{eff}}_{22})$
        & $\mathrm{Im}(\tilde{S}^{\mathrm{eff}}_{111})$
        & $\mathrm{Im}(\tilde{S}^{\mathrm{eff}}_{212})$
        & $\mathrm{Re}(C^{\mathrm{eff}}_{1111})$
        & $\mathrm{Re}(C^{\mathrm{eff}}_{2222})$
        & $\mathrm{Re}(C^{\mathrm{eff}}_{1212})$
        & $\mathrm{Re}(C^{\mathrm{eff}}_{1122})$ \\
      \midrule
       50 &  21 & 4.411 & 4.155 & -8.281 & -2.771 & 112.774 & 102.770 & 36.213 & 24.441 \\
       50 &  51 & 4.410 & 4.155 & -8.502 & -2.778 & 113.483 & 103.142 & 36.219 & 24.360 \\
       50 & 101 & 4.409 & 4.155 & -8.583 & -2.780 & 113.755 & 103.312 & 36.221 & 24.318 \\
       50 & 151 & 4.409 & 4.155 & -8.612 & -2.781 & 113.850 & 103.373 & 36.222 & 24.302 \\
       50 & 201 & 4.409 & 4.155 & -8.627 & -2.781 & 113.899 & 103.404 & 36.222 & 24.294 \\
       50 & 301 & 4.409 & 4.155 & -8.642 & -2.782 & 113.949 & 103.436 & 36.222 & 24.285 \\
      \midrule
      200 &  21 & 4.402 & 4.152 & -8.386 & -2.765 & 112.978 & 102.914 & 36.202 & 24.454 \\
      200 &  51 & 4.401 & 4.152 & -8.545 & -2.771 & 113.549 & 103.223 & 36.209 & 24.343 \\
      200 & 101 & 4.400 & 4.152 & -8.634 & -2.774 & 113.836 & 103.404 & 36.211 & 24.284 \\
      200 & 151 & 4.399 & 4.152 & -8.668 & -2.775 & 113.941 & 103.473 & 36.212 & 24.261 \\
      200 & 201 & 4.399 & 4.152 & -8.686 & -2.776 & 113.996 & 103.509 & 36.212 & 24.248 \\
      200 & 301 & 4.399 & 4.152 & -8.704 & -2.776 & 114.053 & 103.548 & 36.213 & 24.234 \\
      \midrule
      800 &  21 & 4.398 & 4.151 & -8.501 & -2.766 & 113.233 & 103.118 & 36.201 & 24.423 \\
      800 &  51 & 4.398 & 4.151 & -8.597 & -2.771 & 113.630 & 103.317 & 36.208 & 24.332 \\
      800 & 101 & 4.397 & 4.151 & -8.670 & -2.773 & 113.880 & 103.460 & 36.210 & 24.269 \\
      800 & 151 & 4.397 & 4.151 & -8.705 & -2.774 & 113.986 & 103.528 & 36.211 & 24.241 \\
      800 & 201 & 4.396 & 4.151 & -8.723 & -2.775 & 114.042 & 103.565 & 36.211 & 24.225 \\
      800 & 301 & 4.396 & 4.151 & -8.743 & -2.776 & 114.102 & 103.605 & 36.212 & 24.207 \\
      \bottomrule
    \end{tabular}
  \end{adjustbox}
\end{table}

Table \ref{tab:conv-effective-properties} demonstrates the numerical convergence of effective constitutive components for each pair of $N_I$ and $N_t$. The difference between a complex component $A$ and its reference value $A_{\text{ref}}$ is defined as $\epsilon(A) = 100\frac{|A-A_\text{ref}|}{|A_\text{ref}|} \%$. To assess Fourier truncation errors, the numerical results at $N_t = 301$ are selected as the reference for each fixed $N_I$. Table \ref{tab:conv-fourier-truncation-errors} shows that the differences decreases as more Fourier terms are retained.

\begin{table}
  \centering
  \caption{Relative Fourier truncation errors (\%) of the effective
    constitutive components with respect to the $N_t=301$ solution
    at each fixed $N_I$.}
  \label{tab:conv-fourier-truncation-errors}
  \setlength{\tabcolsep}{2.75pt}
  \begin{adjustbox}{max width=\linewidth}
    \begin{tabular}{@{}*{11}{r}@{}}
      \toprule
      $N_I$ & $N_t$
        & $\epsilon(\rho^{\text{eff}}_{11})$
        & $\epsilon(\rho^{\text{eff}}_{22})$
        & $\epsilon(\tilde{S}^{\text{eff}}_{111})$
        & $\epsilon(\tilde{S}^{\text{eff}}_{212})$
        & $\epsilon(C^{\text{eff}}_{1111})$
        & $\epsilon(C^{\text{eff}}_{2222})$
        & $\epsilon(C^{\text{eff}}_{1212})$
        & $\epsilon(C^{\text{eff}}_{1122})$
        & Max \\
      \midrule
       50 &  21 & 0.0506 & 0.0185 & 4.1748 & 0.3846 & 1.0312 & 0.6439 & 0.0246 & 0.6395 & 4.1748 \\
       50 &  51 & 0.0240 & 0.0094 & 1.6189 & 0.1492 & 0.4090 & 0.2842 & 0.0080 & 0.3072 & 1.6189 \\
       50 & 101 & 0.0098 & 0.0039 & 0.6785 & 0.0615 & 0.1703 & 0.1199 & 0.0030 & 0.1342 & 0.6785 \\
       50 & 151 & 0.0050 & 0.0019 & 0.3453 & 0.0313 & 0.0869 & 0.0609 & 0.0014 & 0.0692 & 0.3453 \\
       50 & 201 & 0.0025 & 0.0010 & 0.1743 & 0.0158 & 0.0439 & 0.0309 & 0.0008 & 0.0350 & 0.1743 \\
       50 & 301 & 0.0000 & 0.0000 & 0.0000 & 0.0000 & 0.0000 & 0.0000 & 0.0000 & 0.0000 & 0.0000 \\
      \midrule
      200 &  21 & 0.0577 & 0.0207 & 3.6527 & 0.4168 & 0.9425 & 0.6123 & 0.0298 & 0.9107 & 3.6527 \\
      200 &  51 & 0.0327 & 0.0116 & 1.8276 & 0.1837 & 0.4419 & 0.3139 & 0.0108 & 0.4494 & 1.8276 \\
      200 & 101 & 0.0139 & 0.0048 & 0.8033 & 0.0789 & 0.1903 & 0.1391 & 0.0044 & 0.2096 & 0.8033 \\
      200 & 151 & 0.0073 & 0.0024 & 0.4182 & 0.0407 & 0.0982 & 0.0724 & 0.0022 & 0.1114 & 0.4182 \\
      200 & 201 & 0.0036 & 0.0012 & 0.2138 & 0.0209 & 0.0500 & 0.0377 & 0.0011 & 0.0578 & 0.2138 \\
      200 & 301 & 0.0000 & 0.0000 & 0.0000 & 0.0000 & 0.0000 & 0.0000 & 0.0000 & 0.0000 & 0.0000 \\
      \midrule
      800 &  21 & 0.0496 & 0.0186 & 2.7764 & 0.3470 & 0.7616 & 0.4701 & 0.0293 & 0.8919 & 2.7764 \\
      800 &  51 & 0.0303 & 0.0101 & 1.6781 & 0.1740 & 0.4137 & 0.2780 & 0.0110 & 0.5172 & 1.6781 \\
      800 & 101 & 0.0157 & 0.0051 & 0.8357 & 0.0803 & 0.1946 & 0.1400 & 0.0050 & 0.2532 & 0.8357 \\
      800 & 151 & 0.0080 & 0.0027 & 0.4388 & 0.0422 & 0.1017 & 0.0743 & 0.0025 & 0.1396 & 0.4388 \\
      800 & 201 & 0.0043 & 0.0014 & 0.2307 & 0.0216 & 0.0526 & 0.0386 & 0.0014 & 0.0723 & 0.2307 \\
      800 & 301 & 0.0000 & 0.0000 & 0.0000 & 0.0000 & 0.0000 & 0.0000 & 0.0000 & 0.0000 & 0.0000 \\
      \bottomrule
    \end{tabular}
  \end{adjustbox}
\end{table}

\begin{table}
  \centering
  \caption{Relative discretization errors (\%) of the Fourier-series
    formulation at $N_t=201$ with respect to the reference solution
    obtained with $N_I=800$ and $N_t=301$.}
  \label{tab:conv-fourier-spatial-errors}
  \setlength{\tabcolsep}{2.75pt}
  \begin{adjustbox}{max width=\linewidth}
    \begin{tabular}{@{}*{10}{r}@{}}
      \toprule
      $N_I$
        & $\epsilon(\rho^{\text{eff}}_{11})$
        & $\epsilon(\rho^{\text{eff}}_{22})$
        & $\epsilon(\tilde{S}^{\text{eff}}_{111})$
        & $\epsilon(\tilde{S}^{\text{eff}}_{212})$
        & $\epsilon(C^{\text{eff}}_{1111})$
        & $\epsilon(C^{\text{eff}}_{2222})$
        & $\epsilon(C^{\text{eff}}_{1212})$
        & $\epsilon(C^{\text{eff}}_{1122})$
        & Max \\
      \midrule
       50 & 0.2823 & 0.0964 & 1.3357 & 0.2126 & 0.1779 & 0.1940 & 0.0276 & 0.3573 & 1.3357 \\
      200 & 0.0698 & 0.0217 & 0.6618 & 0.0007 & 0.0929 & 0.0927 & 0.0008 & 0.1669 & 0.6618 \\
      800 & 0.0043 & 0.0014 & 0.2307 & 0.0216 & 0.0526 & 0.0386 & 0.0014 & 0.0723 & 0.2307 \\
      \bottomrule
    \end{tabular}
  \end{adjustbox}
\end{table}

As shown in Table \ref{tab:conv-fourier-truncation-errors}, numerical convergence is evident as the Fourier truncation terms increase. For all three eigen-field discretizations, the maximum relative errors are below $0.231\%$ at $N_t = 201$, indicating that $201$ truncation terms provide sufficiently accurate predictions. Table \ref{tab:conv-fourier-spatial-errors} further shows that the maximum relative discretization error decreases to about $0.662\%$ at $N_I = 200$ and $N_t = 201$. It should be emphasized that the numbers ``0.0000'' indicate only ``zero'' error within the current valid-digit representation, not necessarily accurate results. The Willis cross-coupling component $\tilde{S}^\text{eff}_{111}$ is most sensitive to eigen-field discretization. These results support the choice of $N_I = 200$ and $N_t = 201$ in \masecref{sec:examples}. 

\subsection{Convergence and scalability of the DR-iBEM}

As shown in Tables \ref{tab:conv-dr-ibem-effective-properties} and \ref{tab:conv-errors-density-coupling}, the numerical convergence of the DR-iBEM homogenization method is evident as the eigen-field discretization becomes finer. The maximum relative discretization error decreases from approximately $1.02\%$ at $N_I = 50$ to $0.514 \%$ at $N_I = 200$, and it further reduces to $0.0354\%$ at $N_I = 3200$. Moreover, Table \ref{tab:conv-errors-stiffness} shows the close agreement between the Fourier and DR-iBEM formulations, and their maximum relative errors are below $2\%$ for all presented constitutive components. In particular, the maximum discrepancies for the effective mass density and stiffness components are below $0.2 \%$ and $0.58\%$, respectively. Hence, the choice of $N_I$ for eigen-field discretization in \masecref{sec:examples} is reasonable.

\begin{table}
  \centering
  \caption{Numerical convergence of the effective constitutive components
    obtained from the DR-iBEM formulation with respect to the eigen-field
    discretization. Only the dominant real parts of the effective density
    and stiffness components and the imaginary parts of the Willis
    cross-coupling components are listed.}
  \label{tab:conv-dr-ibem-effective-properties}
  \setlength{\tabcolsep}{4pt}
  \begin{adjustbox}{max width=\linewidth}
    \begin{tabular}{@{}*{9}{r}@{}}
      \toprule
      & \multicolumn{2}{c}{$(10^3\,\mathrm{kg\,m^{-3}})$}
      & \multicolumn{2}{c}{$(10^5\,\mathrm{kg\,m^{-2}\,s^{-1}})$}
      & \multicolumn{4}{c}{$(10^9\,\mathrm{Pa})$} \\
      \cmidrule(lr){2-3}
      \cmidrule(lr){4-5}
      \cmidrule(lr){6-9}
      $N_I$
        & $\text{Re}(\rho^{\text{eff}}_{11})$
        & $\text{Re}(\rho^{\text{eff}}_{22})$
        & $\text{Im}(\tilde{S}^{\text{eff}}_{111})$
        & $\text{Im}(\tilde{S}^{\text{eff}}_{212})$
        & $\text{Re}(C^{\text{eff}}_{1111})$
        & $\text{Re}(C^{\text{eff}}_{2222})$
        & $\text{Re}(C^{\text{eff}}_{1212})$
        & $\text{Re}(C^{\text{eff}}_{1122})$ \\
      \midrule
        50 & 4.410 & 4.156 & -8.593 & -2.734 & 114.357 & 103.550 & 36.227 & 24.347 \\
       200 & 4.393 & 4.148 & -8.593 & -2.726 & 114.600 & 103.753 & 36.216 & 24.203 \\
       800 & 4.388 & 4.145 & -8.620 & -2.725 & 114.705 & 103.850 & 36.214 & 24.134 \\
      1800 & 4.387 & 4.145 & -8.629 & -2.725 & 114.733 & 103.877 & 36.213 & 24.114 \\
      3200 & 4.387 & 4.145 & -8.635 & -2.725 & 114.746 & 103.889 & 36.213 & 24.105 \\
      5000 & 4.386 & 4.145 & -8.638 & -2.725 & 114.753 & 103.895 & 36.213 & 24.100 \\
      \bottomrule
    \end{tabular}
  \end{adjustbox}
\end{table}

\begin{table}
  \centering
  \caption{Relative eigen-field discretization errors (\%) of the DR-iBEM
    formulation with respect to the reference solution obtained with
    $N_I=5000$.}
  \label{tab:conv-errors-density-coupling}
  \setlength{\tabcolsep}{3pt}
  \begin{adjustbox}{max width=\linewidth}
    \begin{tabular}{@{}*{10}{r}@{}}
      \toprule
      $N_I$
        & $\epsilon(\rho^{\text{eff}}_{11})$
        & $\epsilon(\rho^{\text{eff}}_{22})$
        & $\epsilon(\tilde{S}^{\text{eff}}_{111})$
        & $\epsilon(\tilde{S}^{\text{eff}}_{212})$
        & $\epsilon(C^{\text{eff}}_{1111})$
        & $\epsilon(C^{\text{eff}}_{2222})$
        & $\epsilon(C^{\text{eff}}_{1212})$
        & $\epsilon(C^{\text{eff}}_{1122})$
        & Max \\
      \midrule
        50 & 0.5337 & 0.2601 & 0.5192 & 0.3557 & 0.3451 & 0.3321 & 0.0395 & 1.0249 & 1.0249 \\
       200 & 0.1439 & 0.0659 & 0.5137 & 0.0573 & 0.1333 & 0.1367 & 0.0091 & 0.4270 & 0.5137 \\
       800 & 0.0312 & 0.0145 & 0.2075 & 0.0051 & 0.0418 & 0.0433 & 0.0022 & 0.1402 & 0.2075 \\
      1800 & 0.0112 & 0.0048 & 0.0982 & 0.0026 & 0.0174 & 0.0173 & 0.0008 & 0.0573 & 0.0982 \\
      3200 & 0.0030 & 0.0014 & 0.0354 & 0.0007 & 0.0061 & 0.0058 & 0.0003 & 0.0203 & 0.0354 \\
      5000 & 0.0000 & 0.0000 & 0.0000 & 0.0000 & 0.0000 & 0.0000 & 0.0000 & 0.0000 & 0.0000 \\
      \bottomrule
    \end{tabular}
  \end{adjustbox}
\end{table}

\begin{table}
  \centering
  \caption{Relative differences (\%) between the Fourier-series formulation at $N_t=201$ and the DR-iBEM formulation at the same eigen-field discretization $N_I=50,200,800$. The DR-iBEM results are taken as the reference for normalization.}
  \label{tab:conv-errors-stiffness}
  \footnotesize
  \setlength{\tabcolsep}{3pt}
  \begin{adjustbox}{max width=\linewidth}
    \begin{tabular}{@{}*{10}{r}@{}}
      \toprule
      $N_I$
        & $\epsilon(\rho^{\text{eff}}_{11})$
        & $\epsilon(\rho^{\text{eff}}_{22})$
        & $\epsilon(\tilde{S}^{\text{eff}}_{111})$
        & $\epsilon(\tilde{S}^{\text{eff}}_{212})$
        & $\epsilon(C^{\text{eff}}_{1111})$
        & $\epsilon(C^{\text{eff}}_{2222})$
        & $\epsilon(C^{\text{eff}}_{1212})$
        & $\epsilon(C^{\text{eff}}_{1122})$
        & Max \\
      \midrule
        50 & 0.0272 & 0.0229 & 0.3938 & 1.7270 & 0.4005 & 0.1410 & 0.0144 & 0.2206 & 1.7270 \\
       200 & 0.1493 & 0.0964 & 1.0740 & 1.8147 & 0.5271 & 0.2352 & 0.0108 & 0.1830 & 1.8147 \\
       800 & 0.1965 & 0.1276 & 1.2011 & 1.8450 & 0.5780 & 0.2744 & 0.0061 & 0.3750 & 1.8450 \\
      \bottomrule
    \end{tabular}
  \end{adjustbox}
\end{table}

\subsection{Computational efficiency}

Table \ref{tab:conv-cost} compares the computational efficiency of the DR-iBEM and Fourier-series formulations, including the RAM usage and computational time. Note that the computational time may differ per workstation, as they are equipped with different CPUs and cooling devices. Specifically, the computation was conducted on a DELL T3680 workstation with an ``i9-14900K'' processor and DDR4 RAM. Although the DR-iBEM requires more memory than the present Fourier-series implementation due to its dense coefficient matrices, it offers substantial computational advantages for repeated frequency evaluations. Hence, the present formulation provides a trade-off between memory consumption and computational time, particularly for broadband homogenization and spectral analysis.


RAM usage is acceptable for workstations, as it uses $88.3$ GB for $5000$ subdomains. For instance, \masecref{sec:examples} utilized $N_I = 200$ and $N_t = 201$; the DR-iBEM is approximately $22$ times faster than the Fourier-series formulation for subsequent evaluations. This speedup is attributed to the reuse of coefficient matrices, which only require evaluating coefficients at the first calculation. In particular, for $N_I = 800$, the DR-iBEM speedup increases to approximately $56$ times. Moreover, the DR-iBEM formulation can be applied to large-number particle systems, and even $5000$ subdomains take only $1061.09$ s for each subsequent step. These results demonstrate the computational advantage of DR-iBEM for frequency-dependent homogenization, particularly when finer frequency sampling is required.

\begin{table}
\centering
\caption{Computational efficiency for the DR-iBEM and Fourier-series formulations with different eigen-field discretizations and Fourier truncation terms, including RAM usage and computational time.}
\label{tab:conv-cost}
\setlength{\tabcolsep}{4pt}
\begin{adjustbox}{max width=\linewidth}
\begin{tabular}{@{}rrrr@{\hspace{1.1em}}rrrr@{}}
\toprule
\multicolumn{4}{c}{DR-iBEM} & \multicolumn{4}{c}{Fourier series} \\
\cmidrule(lr){1-4}\cmidrule(lr){5-8}
$N_I$ & RAM (GB) & First (s) & Subsequent (s) & $N_I$ & $N_t$ & RAM (GB) & Time (s) \\
\midrule
50 & 4.3 & 19.43 & 3.633 & 50 & 21 & 0.033 & 0.092 \\
200 & 4.6 & 22.396 & 3.68 & 50 & 51 & 0.033 & 0.307 \\
800 & 6.6 & 37.845 & 17.288 & 50 & 101 & 0.033 & 1.015 \\
1800 & 16.1 & 127.33 & 86.407 & 50 & 151 & 0.033 & 2.104 \\
3200 & 40.3 & 438.474 & 364.658 & 50 & 201 & 0.033 & 3.759 \\
5000 & 88.3 & 1182.31 & 1061.09 & 50 & 301 & 0.033 & 7.912 \\
\addlinespace
 &  &  &  & 200 & 21 & 0.135 & 1.409 \\
 &  &  &  & 200 & 51 & 0.135 & 4.225 \\
 &  &  &  & 200 & 101 & 0.135 & 13.921 \\
 &  &  &  & 200 & 151 & 0.135 & 53.282 \\
 &  &  &  & 200 & 201 & 0.135 & 81.539 \\
 &  &  &  & 200 & 301 & 0.135 & 128.925 \\
\addlinespace
 &  &  &  & 800 & 21 & 0.546 & 47.168 \\
 &  &  &  & 800 & 51 & 0.546 & 86.423 \\
 &  &  &  & 800 & 101 & 0.546 & 226.418 \\
 &  &  &  & 800 & 151 & 0.546 & 463.586 \\
 &  &  &  & 800 & 201 & 0.546 & 962.313 \\
 &  &  &  & 800 & 301 & 0.546 & 1681.460 \\
\bottomrule
\end{tabular}
\end{adjustbox}
\par\smallskip
\end{table}


\section{\texorpdfstring{Effective constitutive properties of two cases with wavenumbers $\bm{\zeta} = (0,0)$ and $\bm{\zeta} = (0, 10)$}{}}

\subsection{\texorpdfstring{Long-wavelength homogenization limit $\bm{\zeta} = (0,0)$}{}}
\label{sec:case00}

\begin{figure}
    \centering
    \includegraphics[width=1.0\linewidth]{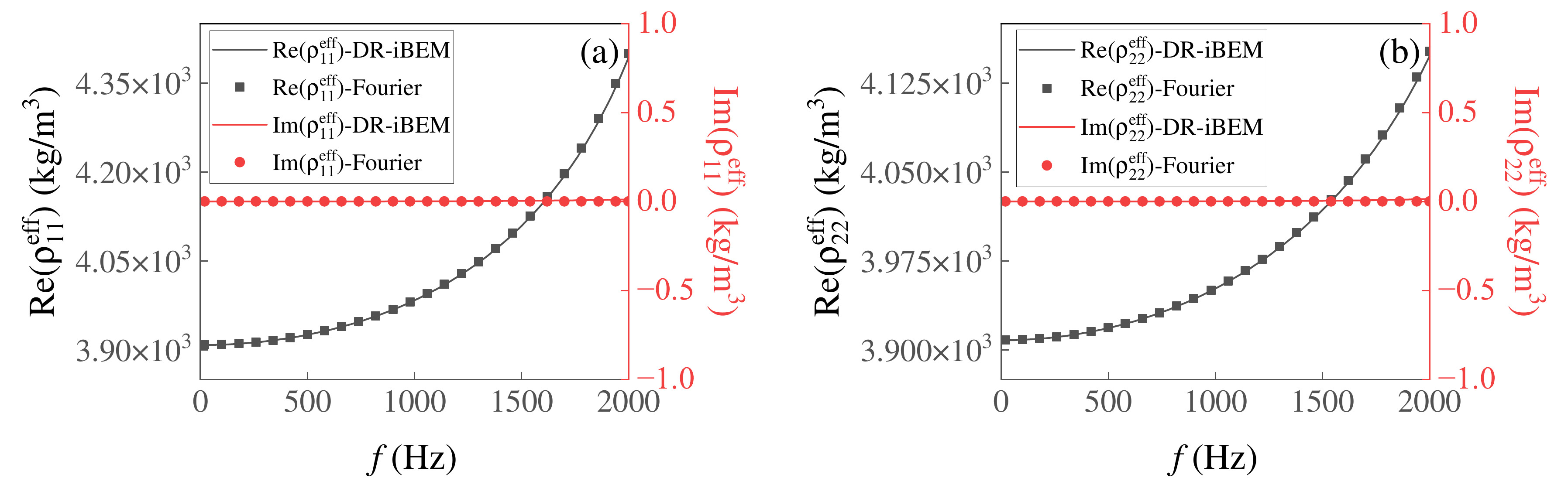}
    \caption{Comparison and variation of the effective mass density components between the DR-iBEM and Fourier-series-based homogenization method, (a) $\rho_{11}^\text{eff}$ and (b) $\rho_{22}^\text{eff}$. The frequency $f \in [0, 2000]$ Hz, and the Bloch wavenumber vector $\bm{\zeta} = (0, 0)$, namely the long-wavelength homogenization limit.}
    \label{fig:M3-032-R-00}
\end{figure}

Figs. \ref{fig:M3-032-R-00} (a-b) plot the frequency-dependent effective mass density components $\rho_{11}^\text{eff}$ and $\rho_{22}^\text{eff}$ evaluated by the DR-iBEM and Fourier-series-based homogenization methods in the long-wavelength limit, $\bm{\zeta} = (0, 0)$. The two independent numerical methods show excellent agreement in their predictions of effective properties over the entire frequency range $f \in [0, 2000]$ Hz. As Figs. \ref{fig:M3-032-R-00} (a-b) show, both $\rho_{11}^\text{eff}$ and $\rho_{22}^\text{eff}$ increase monotonically with frequency, while their slopes continue to increase at higher frequencies. In the low-frequency limit, the two diagonal components are approximately $3.90 \times 10^3$ kg/m$^{3}$, which is the static limit of mass density evaluated by the rule of mixtures. However, as the frequency increases, $\rho_{11}^\text{eff}$ increases considerably faster than $\rho_{22}^\text{eff}$, which reaches about $4.40 \times 10^3$ kg/m$^{3}$ and $4.15 \times 10^3$ kg/m$^{3}$, respectively, at $2, 000$ Hz. The anisotropic diagonal effective mass density components can be interpreted as arising from heterogeneous microstructure, even though mass density is a scalar for each phase. Moreover, the lossless constraint requires $\bm{\rho}^\text{eff} = (\bm{\rho}^\text{eff})^\dagger$; thus, the imaginary parts should be zero, consistent with the numerical results in Figs. \ref{fig:M3-032-R-00} (a-b).

\begin{figure}
    \centering
    \includegraphics[width=0.7\linewidth]{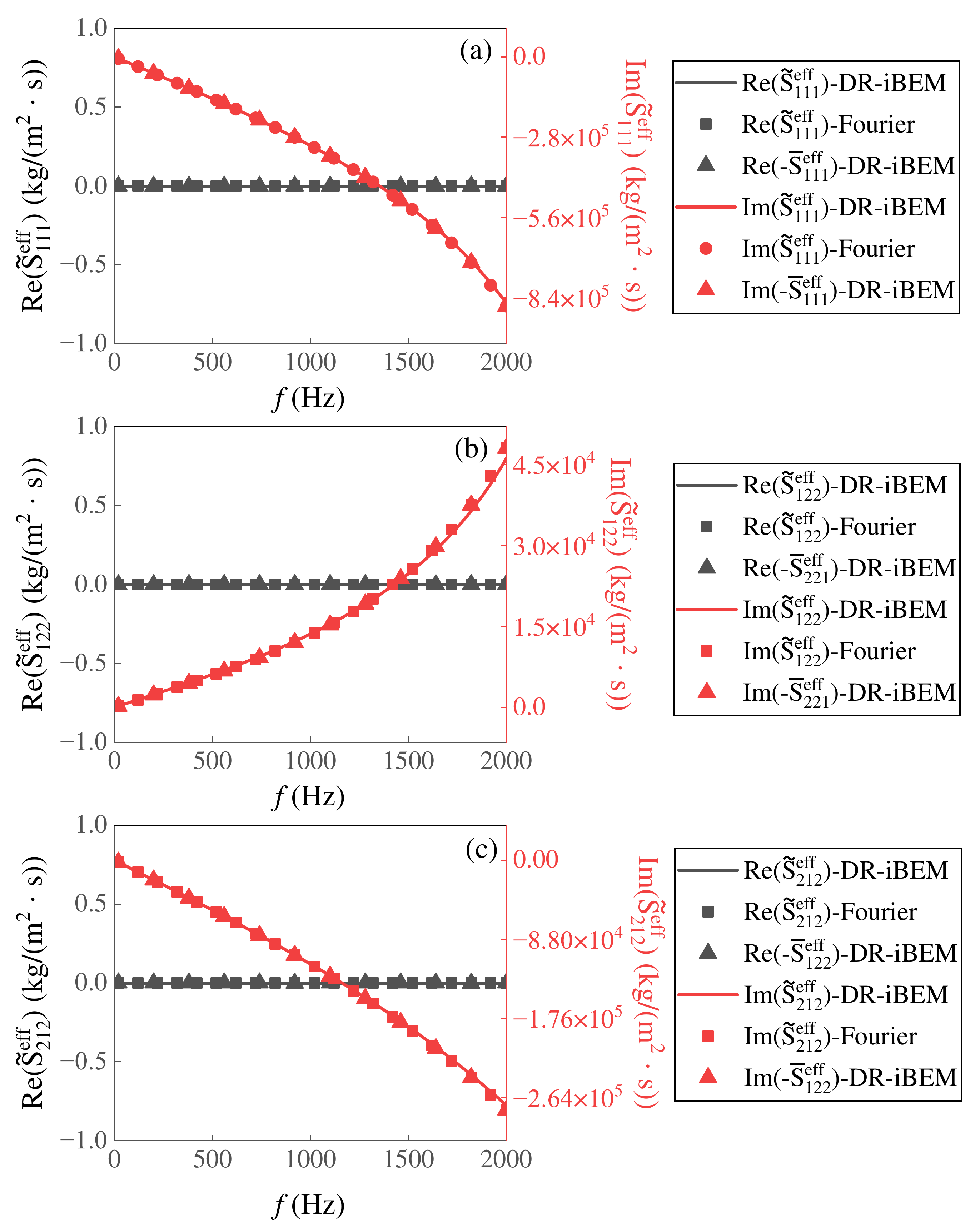}
    \caption{Comparison and variation of the effective cross-coupling components between the DR-iBEM and Fourier-series-based homogenization method, (a) $\tilde{S}^\text{eff}_{111}$, $-\overline{S}^\text{eff}_{111}$; (b) $\tilde{S}^\text{eff}_{122}$, $-\overline{S}^\text{eff}_{221}$; and (c) $\tilde{S}^\text{eff}_{212}$, $-\overline{S}^\text{eff}_{122}$. The frequency $f \in [0, 2000]$ Hz, and the Bloch wavenumber vector $\bm{\zeta} = (0, 0)$, namely the long-wavelength homogenization limit. 
    }
    \label{fig:M3-032-R_C-00}
\end{figure}

\begin{figure}
    \centering
    \includegraphics[width=1.0\linewidth]{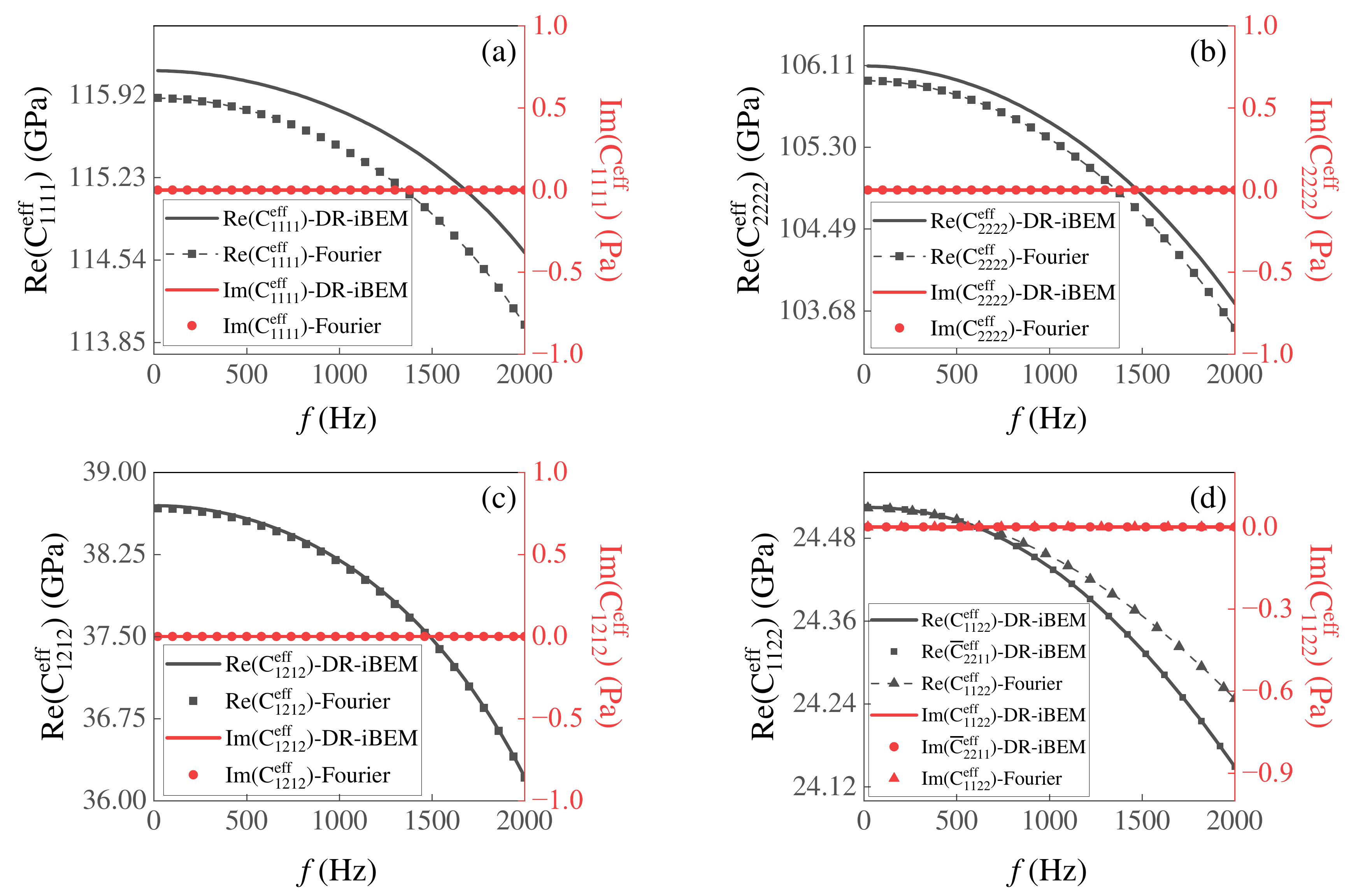}
    \caption{Comparison and variation of the effective stiffness components between the DR-iBEM and Fourier-series-based homogenization method, (a) $C_{1111}^\text{eff}$, (b) $C_{2222}^\text{eff}$, (c) $C_{1212}^\text{eff}$, and (d) $C^\text{eff}_{1122}$. The frequency $f \in [0, 2000]$ Hz, and the Bloch wavenumber vector $\bm{\zeta} = (0, 0)$, namely the long-wavelength homogenization limit.}
    \label{fig:M3-032-C-00}
\end{figure}

The frequency-dependent effective Willis cross-coupling components are presented in Fig. \ref{fig:M3-032-R_C-00}, which plots three components $\tilde{S}^\text{eff}_{111}$, $\tilde{S}^\text{eff}_{122}$, and $\tilde{S}^\text{eff}_{212}$. Unlike the effective mass density components in Figs. \ref{fig:M3-032-C-00} (a-b), the cross-coupling components are purely imaginary at zero Bloch wavenumber. The lossless constraint requires $\tilde{S}^\text{eff}_{ijk}(\omega, \bm{\zeta}) = -\overline{S}^\text{eff}_{jki}(\omega, \bm{\zeta})$, where the symbol $\overline{(.)}$ refers the conjugate of the quantity. Hence, $Re(\tilde{S}^\text{eff}_{ijk}) = -Re(S^\text{eff}_{jki})$ and $Im(\tilde{S}^\text{eff}_{ijk}) = Im(S^\text{eff}_{jki})$. Moreover, the opposite-wavenumber reciprocity relation further requires $\tilde{S}^\text{eff}_{ijk}(\omega, \bm{\zeta}) = S^\text{eff}_{jki}(\omega, -\bm{\zeta})$. Since the Bloch wavenumber vector $\bm{\zeta} = (0, 0)$, the reciprocity relation provides $Re(\tilde{S}_{ijk}^\text{eff}) = Re(S^\text{eff}_{jki}) = -Re(\tilde{S}^\text{eff}_{ijk}) = 0$ and $Im(\tilde{S}^\text{eff}_{ijk}) = Im(S^\text{eff}_{jki})$. Therefore, the purely imaginary cross-coupling components in Figs. \ref{fig:M3-032-R_C-00} (a-c) are consistent with the theoretical constraints on losslessness and reciprocity relations. The magnitudes of all three components increase monotonically, despite their signs and rates of variation differing. Specifically, at $f = 2,000$ Hz, their magnitudes are approximately $8.6 \times 10^5$, $4.8 \times 10^4$, and $2.7 \times 10^5$ kg/(m$^{2} \cdot$ s). The considerable differences among the three cross-coupling components demonstrate the anisotropic feature of the effective elastodynamic coupling induced by the heterogeneous microstructure. 

It should be emphasized that Willis cross-coupling components reduce to zero at the static limit $\omega \to 0$; however, they remain nonzero at finite frequencies even when the Bloch wavenumber vector is zero. This phenomenon reveals the important distinction between the zero-wavenumber (long-wavelength) limit and the quasi-static limit. In the former, the heterogeneous composite can still exhibit dynamic interactions between the microscopic displacement and strain fields, which cause the effective cross-coupling between macroscopic elastodynamic quantities. Consequently, setting the Bloch wavenumber vector to zero cannot recover the conventional uncoupled effective constitutive relations unless the excitation frequency reduces to zero. For the specific microstructure considered in \mafigref{fig:three_mat}, the nonzero Willis cross-coupling components only reflect the spatial asymmetry of the inhomogeneities distribution (microstructure) within the unit cell, instead of the zero Bloch wavenumber vector. Since Srivastava and Nemat-Nasser \cite{Srivastava2011} have theoretically proved the losslessness condition in the Fourier-series-based homogenization method, the comparison is only conducted on predictions by the DR-iBEM. Figs. \ref{fig:M3-032-R_C-00} (a-c) compares the cross-coupling components $\tilde{S}^\text{eff}_{ijk}$ to $-\overline{S^\text{eff}_{jki}}$. Their discrepancies are nearly indistinguishable and agree well with the respective Fourier-series-based solutions. These verifications provide independent numerical support for the losslessness relations.

Figs. \ref{fig:M3-032-C-00} (a-d) plot the variation of the frequency-dependent effective stiffness components, which are evaluated by the DR-iBEM and the Fourier-series-based homogenization method. In contrast to the increasing effective mass density components in Figs. \ref{fig:M3-032-R-00} (a-b), all the effective stiffness components presented exhibit a monotonic decrease with increasing frequency. This reduction in effective stiffness can be interpreted as dynamic elastic softening associated with the frequency-dependent microscopic fields. Among the four stiffness components, $C^\text{eff}_{1212}$ exhibits a particularly pronounced relative reduction, which decreases from approximately $38.7$ GPa in the quasi-static limit to $36.2$ GPa at the frequency $f = 2,000$ Hz. The obvious increase in the effective mass density and reduction of the effective stiffness indicate that both the inertial and elastic properties of the composite system have been modified by microscopic dynamic interactions, even in the absence of a nonzero Bloch wavenumber vector. 

Overall, good agreement can be observed between the effective stiffness components predicted by two independent homogenization methods. Note that the curves for $C_{1212}^\text{eff}$ in Fig. \ref{fig:M3-032-C-00} (c) exhibit particularly good agreement, as the discrepancies are almost indistinguishable. Although the differences between the predictions of $C_{1111}^\text{eff}$, $C_{2222}^\text{eff}$, and $C^\text{eff}_{1122}$ seem to be comparatively pronounced due to the vertical scales, they are small compared to the absolute magnitude of the respective stiffness components. For instance, the maximum errors between two methods on $C_{1111}^\text{eff}$, $C_{2222}^\text{eff}$, and $C_{1122}^\text{eff}$ are less than $0.5\%$, which indicates that the DR-iBEM and Fourier-series-based homogenization methods provide close predictions. Moreover, the imaginary parts of all stiffness components are also negligible compared to their real counterparts. Based on the numerical comparisons in Figs. \ref{fig:M3-032-R-00} - \ref{fig:M3-032-C-00}, the good agreement demonstrates that the present DR-iBEM homogenization framework can accurately capture the frequency-dependent effective elastodynamic constitutive properties in the long-wavelength limit. Beyond the quantitative agreement between the two methods, these effective properties satisfy the theoretical losslessness and reciprocity relations. Moreover, the simultaneous emergence of effective inertial anisotropy, dynamic effective stiffness softening, and nonzero Willis cross-coupling components shows the necessity of retaining the Willis effective elastodynamic constitutive relations at finite frequencies, even when the Bloch wavenumber vector is zero.

\subsection{\texorpdfstring{Bloch wavenumber vector $\bm{\zeta} = (0,10)$}{}} 
\label{sec:case010}
\begin{figure}
    \centering
    \includegraphics[width=1.0\linewidth]{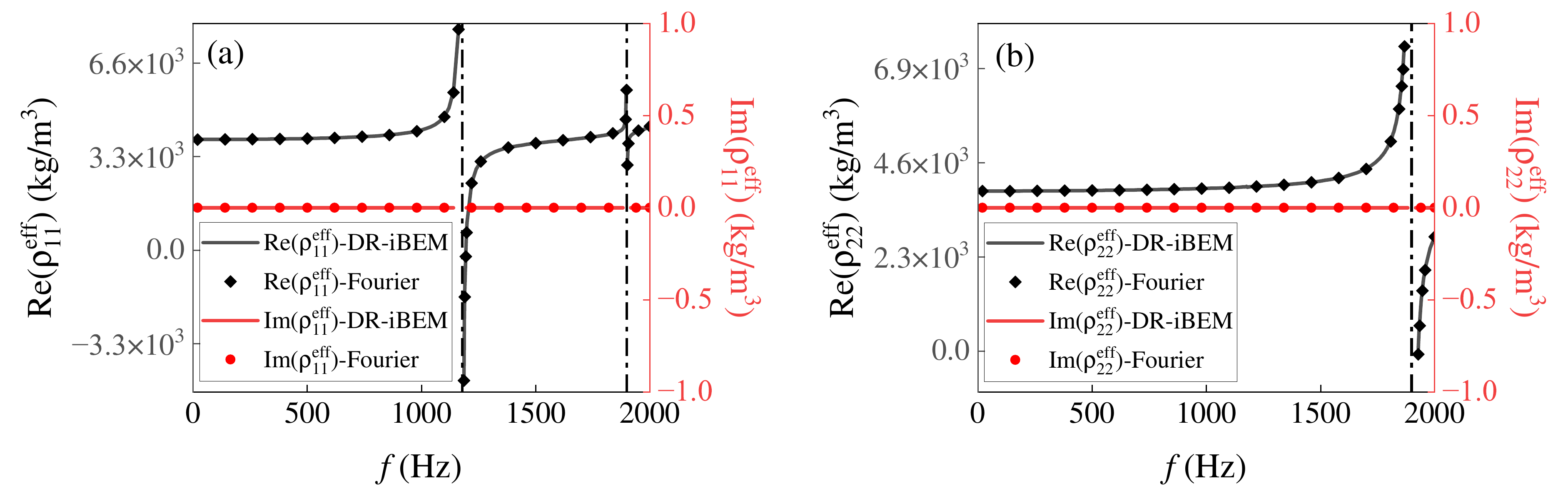}
    \caption{Comparison and variation of the effective mass density components between the DR-iBEM and Fourier-series-based homogenization method, (a) $\rho_{11}^\text{eff}$ and (b) $\rho_{22}^\text{eff}$. The frequency $f \in [0, 2000]$ Hz, and the Bloch wavenumber vector $\bm{\zeta} = (0, 10)$.}
    \label{fig:M3-032-R-010}
\end{figure}

\begin{figure}
    \centering
    \includegraphics[width=0.7\linewidth]{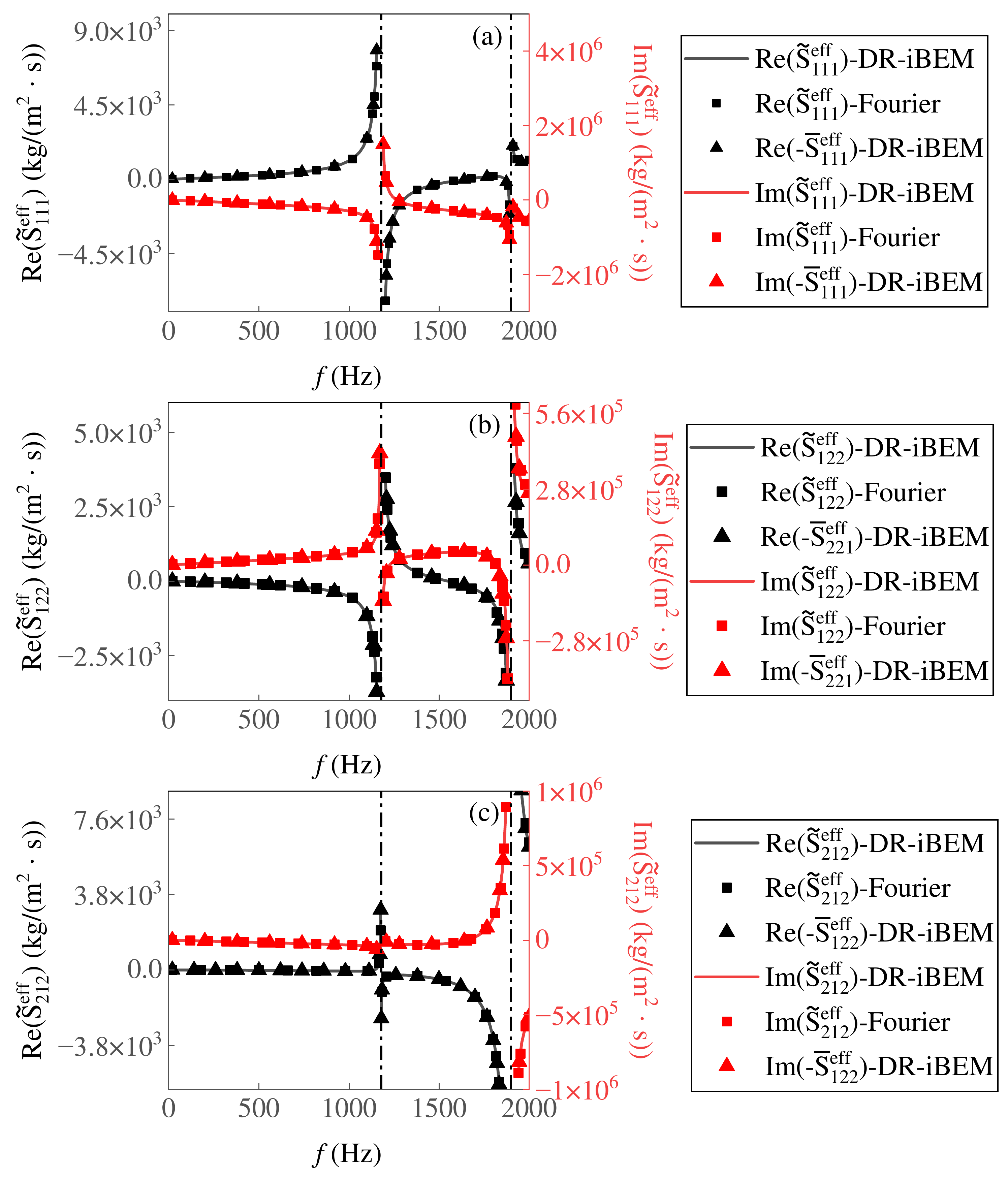}
    \caption{Comparison and variation of the effective cross-coupling components between the DR-iBEM and Fourier-series-based homogenization method, (a) $\tilde{S}^\text{eff}_{111}$, $-\overline{S}^\text{eff}_{111}$; (b) $\tilde{S}^\text{eff}_{122}$, $-\overline{S}^\text{eff}_{221}$; and (c) $\tilde{S}^\text{eff}_{212}$, $-\overline{S}^\text{eff}_{122}$. The frequency $f \in [0, 2000]$ Hz, and the Bloch wavenumber vector $\bm{\zeta} = (0, 10)$.}
    \label{fig:M3-032-R_C-010}
\end{figure}

\begin{figure}
    \centering
    \includegraphics[width=1.0\linewidth]{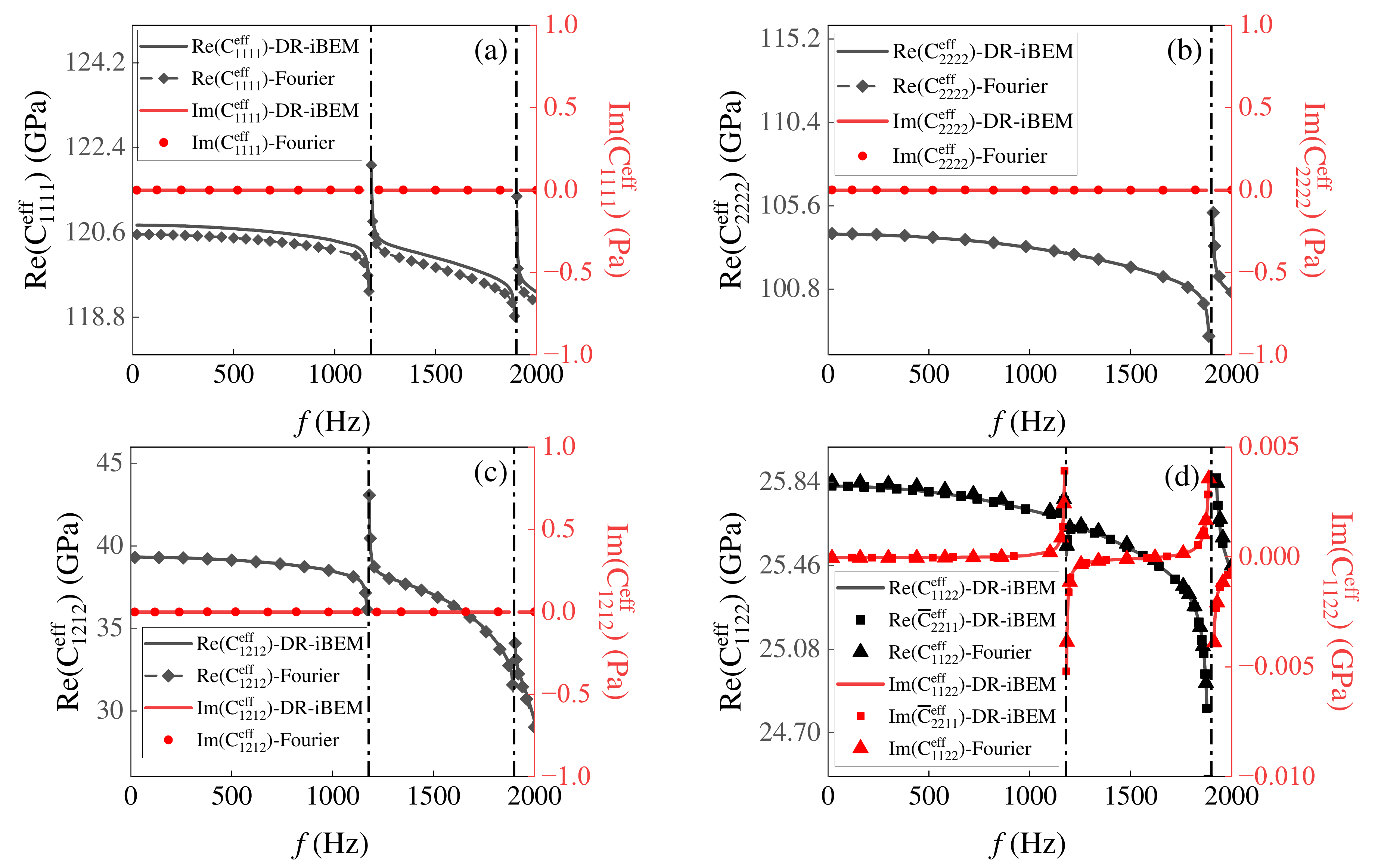}
    \caption{Comparison and variation of the effective stiffness components between the DR-iBEM and Fourier-series-based homogenization method, (a) $C_{1111}^\text{eff}$, (b) $C_{2222}^\text{eff}$, (c) $C_{1212}^\text{eff}$, and (d) $C^\text{eff}_{1122}$. The frequency $f \in [0, 2000]$ Hz, and the Bloch wavenumber vector $\bm{\zeta} = (0, 10)$.}
    \label{fig:M3-032-C-010}
\end{figure}

\begin{figure}
    \centering
    \includegraphics[width=0.7\linewidth]{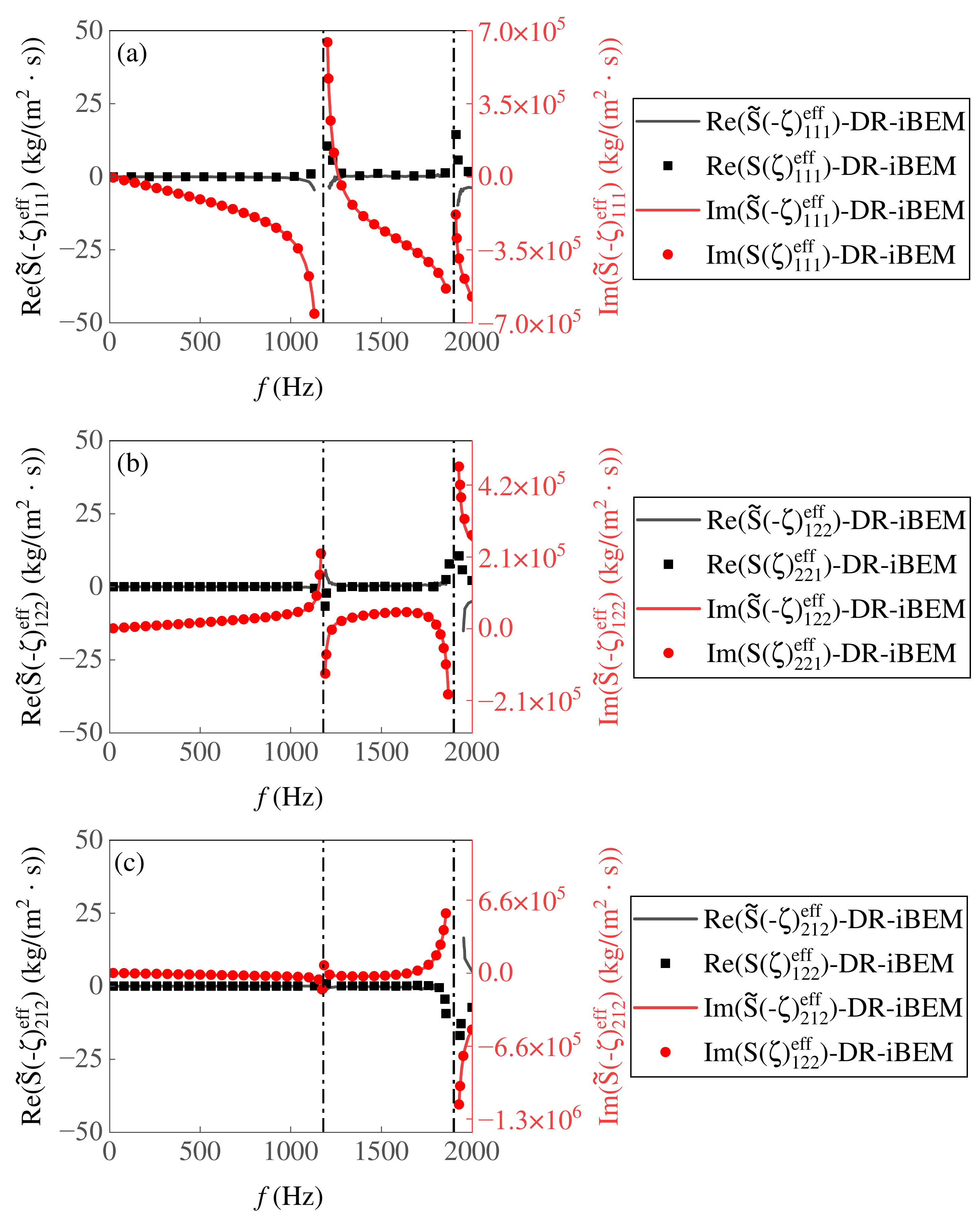}
    \caption{Comparison of the effective Willis cross-coupling components by the DR-iBEM at the wavenumbers $\bm{\zeta} = (0, 10)$ and $-\bm{\zeta} = (0, -10)$. The theoretical reciprocity relations are examined, (a) $\tilde{S}^\text{eff}_{111}(-\bm{\zeta})$, $S^\text{eff}_{111}(\bm{\zeta})$; (b) $\tilde{S}^\text{eff}_{122}(-\bm{\zeta})$, $S^\text{eff}_{221}(\bm{\zeta})$; and (c) $\tilde{S}^\text{eff}_{212}(-\bm{\zeta})$, $S^\text{eff}_{122}(\bm{\zeta})$. The frequency $f \in [0, 2000]$ Hz.}
    \label{fig:REC-R_C-010}
\end{figure}

This subsection considers the Bloch wavenumber vector $\bm{\zeta} = (0, 10)$, which has the same magnitude as in the previous subsection, but the wave propagates along the $x_{2}$ direction. Figs. \ref{fig:M3-032-R-010} - \ref{fig:REC-R_C-010} present the frequency-dependent effective properties and numerical validation of the theoretical requirement imposed by the losslessness and reciprocity relations. As discussed in the two preceding subsections, the effective constitutive relations are spatiotemporal nonlocal. Therefore, changing the direction of the Bloch wavenumber not only leads to variations and patterns in these components, but also changes the locations and component-wise manifestations of the constitutive poles and imposes additional restrictions on the real and imaginary parts of the effective constitutive components.

As Fig. \ref{fig:M3-032-R-010} (a) shows, the effective mass density component $\rho_{11}^\text{eff}$ exhibits pronounced variations within the frequency interval $f \in [1160, 1180]$ Hz, and a similar but weaker one occurs around $f = 1,900$ Hz. Compared to the same component in Figs. \ref{fig:M3-032-R-00} (a) and \ref{fig:M3-032-R-100} (a), $\rho_{11}^\text{eff}$ exhibits a smooth and monotonic variation at $\bm{\zeta} = (0, 0)$ and $\bm{\zeta} = (10, 0)$. In contrast, the other diagonal component $\rho_{22}^\text{eff}$ in Fig. \ref{fig:M3-032-R-010} (b) remains comparatively smooth even in the vicinity of the first constitutive pole frequency and exhibits a pronounced ``singular'' variation only near the second constitutive pole frequency. Except in the immediate neighborhoods of the pronounced constitutive pole frequencies, the predictions of the DR-iBEM and the Fourier-series-based homogenization methods agree well. As discussed in previous subsections, the theoretical requirements of losslessness and reciprocity require the diagonal components of the mass density to be real, which is consistent with the numerical results in Figs. \ref{fig:M3-032-R-010} (a-b), as their imaginary parts remain numerically negligible. 

Two pronounced variations (around poles) can be observed in $\rho_{11}^\text{eff}$, while only one is clearly visible in $\rho_{22}^\text{eff}$. This phenomenon raises a fundamental question about the effective constitutive tensors: whether the absence of an obvious singularity in a single effective component implies the mathematical absence of a pole, or whether it can only reflect a sufficiently small residue making the singularity undetectable in frequency-sampling results? A further question concerns whether these constitutive pole frequencies coincide with the Bloch eigenfrequencies of the actual composite specimen? The two questions are addressed in \masecref{sec:efc_resonant}.

Figs. \ref{fig:M3-032-R_C-010} (a-c) plot the variation of effective Willis cross-coupling components at $\bm{\zeta} = (0, 10)$, which include three primary components: $\tilde{S}^\text{eff}_{111}$, $\tilde{S}^\text{eff}_{122}$, and $\tilde{S}^\text{eff}_{212}$. Compared to cross-coupling components at $\bm{\zeta} = (10, 0)$ in Figs. \ref{fig:M3-032-R_C-100} (a-c) of the Main Text, the three coupling components at $\bm{\zeta} = (0, 10)$ are predominantly imaginary. Although the real parts of the three cross-coupling components are nonzero, as shown in Fig. \ref{fig:M3-032-R_C-010}, their magnitudes (except near the pole) are less than $10$ and numerically negligible compared to their imaginary counterparts. The imaginary parts of $\tilde{S}_{111}^\text{eff}$ and $\tilde{S}_{122}^\text{eff}$ vary strongly near both constitutive poles, and their signs reverse across the frequency neighborhood of the first pole. The pronounced variation of $\tilde{S}^\text{eff}_{212}$ is significantly weaker than $\tilde{S}{111}^\text{eff}$ and $\tilde{S}{122}^\text{eff}$ near the first pole frequency; however, it becomes much more pronounced near the second one. These phenomena further show that the exhibition of constitutive poles depends strongly on each effective cross-coupling component, suggesting their different residues.

The predominantly imaginary nature of these three cross-coupling components stems from the microstructure's special alignment, which is symmetric with respect to the $x_{1}$ axis in \mafigref{fig:three_mat}. For the Bloch wavenumber vector $\bm{\zeta} = (0, 10)$, the reflection transforms $\bm{\zeta}$ into $-\bm{\zeta}$ but keeps the three cross-coupling components the same, i.e., $\tilde{S}^\text{eff}_{ijk}(\bm{\zeta}) = \tilde{S}^\text{eff}_{ijk}(-\bm{\zeta})$. Using the parity relations imposed together by losslessness and reciprocity, it requires the cross-coupling components to satisfy $\tilde{S}^\text{eff}_{ijk}(\bm{\zeta}) = -\overline{[\tilde{S}_{ijk}(-\bm{\zeta})] }$, which leads to $\tilde{S}^\text{eff}_{ijk}(\bm{\zeta}) = -\overline{[\tilde{S}^\text{eff}_{ijk}(\bm{\zeta})]}$. Therefore, the real parts of these cross-coupling components must vanish, which agrees well with the numerical results in Figs. \ref{fig:M3-032-R_C-010} (a-c), although small numerical errors remain and are amplified near the constitutive pole frequencies. 

Figs. \ref{fig:M3-032-C-010} (a-d) plot the effective stiffness components $C^\text{eff}_{1111}$, $C^\text{eff}_{2222}$, $C^\text{eff}_{1212}$, and $C^\text{eff}_{1122}$, respectively. The DR-iBEM and Fourier-series-based homogenization methods give similar predictions for these stiffness components. Away from the neighborhoods of the two pronounced constitutive poles, the four effective stiffness components decrease with frequency. Among the four stiffness components, $C_{1212}^\text{eff}$ in Fig. \ref{fig:M3-032-C-010} (c) exhibits the most significant reduction, which decreases from approximately $39.2$ GPa in the quasi-static limit to $29.1$ GPa at $2,000$ Hz. Unlike the preceding numerical example at $\bm{\zeta} = (10, 0)$, in which pronounced variations occur in $C_{1212}^\text{eff}$ in Fig. \ref{fig:M3-032-C-100} (c) of the Main Text, the present results exhibit apparent ``singular'' features in both normal and shear stiffness components. Specifically, (i) pronounced variations are observed in $C_{1111}^\text{eff}$, $C_{1212}^\text{eff}$, and $C_{1122}^\text{eff}$ near the first constitutive pole frequency, while $C^\text{eff}_{2222}$ remains relatively smooth; (ii) pronounced variations are observed for all four stiffness components near the second constitutive pole frequency. These observations are similar to those for the effective mass density and cross-coupling tensors; these results imply that the direction of the Bloch wavenumber affects both the locations of the constitutive poles and the distribution of their associated residues among the effective constitutive components. Moreover, due to the reflection symmetry of the microstructure and theoretical constraints imposed by losslessness and reciprocity, the imaginary part of $C^\text{eff}_{1122}$ must vanish, which makes it a real-valued quantity. Except that there are some numerical residual errors near the second constitutive pole frequency, the imaginary part remains numerically negligible compared to its real counterpart. Finally, the close agreement between $C_{1122}^\text{eff}$ and $\overline{C}^\text{eff}_{2211}$ further confirms that the theoretical Hermitian major symmetry required by losslessness is satisfied. 

Figs. \ref{fig:REC-R_C-010} (a-c) further examines the theoretical reciprocity relations between the cross-coupling components at the opposite wavenumbers, namely $\bm{\zeta} = (0, 10)$ and $-\bm{\zeta} = (0, -10)$. Excellent agreement can be observed between the imaginary parts of the cross-coupling components. As previously mentioned, due to constraints by the microstructure's reflection symmetry, losslessness, and reciprocity relations, these cross-coupling components should be theoretically imaginary. Except in the immediate neighborhoods of the constitutive poles, the real parts of the cross-coupling terms remain numerically negligible, and their magnitudes are at least four orders of magnitude smaller than those of their imaginary counterparts. Together with the losslessness relation in Figs. \ref{fig:M3-032-R_C-010} (a-c) and the reciprocity relations in Figs. \ref{fig:REC-R_C-010} (a-c); these comparisons demonstrate the proposed DR-iBEM's ability to accurately reproduce the fundamental physical properties of the effective Willis constitutive tensors.

\section{Complete comparison of first five resonant frequencies and constitutive pole frequencies}
\label{sec:freq_cmp}

Table \ref{tab:freq_cmp_full} compares the first five Bloch resonant frequencies obtained by the DR-iBEM and FEM for the three prescribed wavenumber vectors. The results show that the two methods predict resonant frequencies that agree well. In particular, for $\bm{\zeta} = (10, 0)$, the related errors range from $0.004\%$ to $0.095\%$, while those for $\bm{\zeta} = (0, 10)$ range from $0.006\%$ to $0.123\%$. Even for the oblique propagation case $\bm{\zeta}$, the errors are below $0.1\%$. It should be emphasized that the good agreement is not restricted to propagation along the coordinate axes. The DR-iBEM accurately reproduces multiple resonant frequencies for both axial and oblique wavenumber vectors. Moreover, the maximum absolute discrepancy is approximately $3.915$ Hz, and the relative error is only $0.123\%$. These observations support the conclusion that the generalized eigenvalue problem constructed in Section \ref{sec:ibem_eigen} is successful and can provide a good estimate of resonant frequencies in heterogeneous periodic elastic media.

In addition to the FEM comparison, the constitutive pole frequencies presented do not coincide with the Bloch resonant frequencies of the actual composite. Specifically, for $\bm{\zeta} = (10, 0)$, the first five pole frequencies are close to the corresponding resonant frequencies, but noticeable differences can be observed. For instance, the first resonant frequency predicted by the DR-iBEM is $1273.959$ Hz, while the first constitutive pole frequency is $1279.262$ Hz. For $\bm{\zeta} = (0, 10)$, the first two constitutive pole frequencies are very close to the respective resonant frequencies, and their differences are $0.044$ and $0.511$ Hz, respectively. These numerical discrepancies between the resonant and pole frequencies support the conclusion that the two sets of frequencies are not necessarily equivalent. 

\begin{table}[htbp]
\centering
\caption{Comparison of the first five resonant frequencies and constitutive pole frequencies at three Bloch wavenumber vectors, $\bm{\zeta} = (10, 0)$, $(0, 10)$, and $(3, 3)$. The FEM solution serves as the reference for the error analysis of resonant frequencies.}
\label{tab:freq_cmp_full}
\begin{tabular}{cccccc}
\toprule
\multirow{2}{*}{Wavenumber $\bm{\zeta}$} 
& \multirow{2}{*}{Index} 
& \multicolumn{3}{c}{resonant frequency} 
& \multirow{2}{*}{\shortstack{Constitutive pole\\frequency (Hz)}} \\
\cmidrule(lr){3-5}
& & FEM (Hz) & DR-iBEM (Hz) & Error (\%) & \\
\midrule
\multirow{5}{*}{$(10,0)$}
& 1 & 1273.187 & 1273.959 & 0.061 & 1279.262 \\
& 2 & 1902.430 & 1902.507 & 0.004 & 1912.401 \\
& 3 & 2155.634 & 2155.469 & 0.008 & 2167.982 \\
& 4 & 3261.706 & 3259.872 & 0.056 & 3289.280 \\
& 5 & 3720.414 & 3716.872 & 0.095 & 3719.356  \\
\midrule
\multirow{5}{*}{$(0,10)$}
& 1 & 1177.671 & 1177.598 & 0.006 & 1177.642 \\
& 2 & 1897.939 & 1898.856 & 0.048 & 1898.345 \\
& 3 & 2215.094 & 2215.234 & 0.006 & 2250.849 \\
& 4 & 3171.587 & 3167.672 & 0.123 & 3182.233 \\
& 5 & 3527.055 & 3524.707 & 0.067 & 3546.455 \\
\midrule
\multirow{5}{*}{$(3,3)$}
& 1 & 1891.666 & 1892.274 & 0.032 & 2035.498 \\
& 2 & 2156.588 & 2155.544 & 0.048 & 2315.462 \\
& 3 & 2313.925 & 2311.961 & 0.085 & 2802.827 \\
& 4 & 2955.041 & 2952.242 & 0.095 & 3668.779 \\
& 5 & 3697.299 & 3695.170 & 0.058 & 3933.213 \\
\bottomrule
\end{tabular}
\end{table}

\FloatBarrier

\end{document}